\documentclass[twocolumn,twocolappendix]{aastex701}
\usepackage{amsmath}     
\usepackage{cancel}
\usepackage{wasysym} 
\usepackage[dvipsnames]{xcolor}
\usepackage{tikz}
\usepackage{graphicx}
\usepackage{amssymb}
\usepackage{epstopdf}
\usepackage{mathrsfs}
\usepackage{hyperref}
\usepackage{anyfontsize}
\usepackage{natbib}
\usepackage{color}
\usepackage{lipsum}
\usepackage{diagbox}

\shortauthors{Coughlin \& Bandopadhyay}
\shorttitle{Rapidly Rotating Stars}

\begin{document}

\title{On the Equilibrium and Stability of Rapidly and Uniformly Rotating Stars}

\author[0000-0003-3765-6401]{Eric R.~Coughlin}\email[show]{ecoughli@syr.edu}
\affiliation{Department of Physics, Syracuse University, Syracuse, NY 13210, USA}

\author[0000-0002-5116-844X]{Ananya Bandopadhyay}
\affiliation{Department of Physics, Syracuse University, Syracuse, NY 13210, USA}
\email{abandopa@syr.edu}

\begin{abstract}
We develop an ``adiabatic spin-up model'' (ASUM) to study the impact of rotation on main sequence stars. The ASUM assumes that fluid elements preserve their entropy upon being torqued to an angular velocity $\Omega$, and decomposes their Lagrangian displacement into spherically symmetric and aspherical responses. Each response possesses an equilibrium (i.e., time-steady) solution that does not depend on the means by which the star is torqued, and the spherically symmetric equilibrium state does not explicitly rely on the smallness of $\Omega/\Omega_{\star}$, where $\Omega_{\star} = \sqrt{GM_{\star}/R_{\star}^3}$ with $M_{\star}$ ($R_{\star}$) the stellar mass (irrotational stellar radius). We use this feature to show that there is a critical angular velocity, $\Omega_{\rm crit}$, above which solutions for the spherically symmetric response do not exist and that we identify as the maximum rotation rate of the star. We find $\Omega_{\rm crit}/\Omega_{\star} = 0.64+0.13\left(M_{\star}/M_{\odot}-0.3\right)$ for $0.3 \le M_{\star}/M_{\odot} \le 1.5$, and $\Omega_{\rm crit}/\Omega_{\star} = 0.80 \pm 0.02$ for all $M_{\star} > 1.5 M_{\odot}$, independent of stellar mass and age (up to at least $15 M_{\odot}$). We also show that high-mass stars ($\gtrsim 1 M_{\odot}$) satisfy $R_{\rm equator}/R_{\rm pole} \simeq 4/3$ at $\Omega_{\rm crit}$, where $R_{\rm equator}$ ($R_{\rm pole}$) is the equatorial (polar) radius. The ASUM-predicted $\Omega_{\rm crit}$ ($R_{\rm equator}/R_{\rm pole}$) is therefore substantially larger (smaller) than the Roche value of $\sim 0.54\, \Omega_{\star}$ ($1.5$). These results have numerous theoretical and observational implications, and we discuss those relevant to Be stars and repeating partial tidal disruption events. 
\end{abstract}

\keywords{\uat{Analytical mathematics}{38}; \uat{Be stars}{142}; \uat{Hydrodynamics}{1963}; \uat{Stellar rotation}{1629} \uat{Tidal disruption}{1696}}

\section{Introduction}
\label{sec:intro}
Rotation plays a crucial role in determining the equilibrium structure and evolution of stars. It can significantly modify stellar structure, as rapidly rotating stars can be highly oblate in comparison to their non-rotating counterparts (e.g., \citealp{vonZeipel24,chandrasekhar33,ostriker68,zahn92}). Rotation also modifies stellar eigenmodes, and in recent years asteroseismic observations with satellites such as the \emph{Microvariability} and \emph{Oscillations} of \emph{STars} mission (MOST; \citealp{walker03}), \emph{Convection, Rotation, and planetary Transits} (CoRoT; \citealp{baglin01}), \emph{Kepler} \citep{basri05} and the \emph{Transiting Exoplanet Survey Satellite} (TESS; \citealp{ricker15}) have revealed that stellar oscillation frequencies depend strongly on the rotation rate if a star is rotating sufficiently rapidly. 

There are several observational lines of evidence that support the existence of rapidly rotating stars, i.e., stars that have angular velocities $\Omega$ greater than several tens of percent $\Omega_\star$. Here $\Omega_\star\equiv \sqrt{GM_\star/R_{\star}^3}$, with $M_\star$ being the stellar mass and $R_{\star}$ the radius of the non-rotating counterpart. For example, spectral line broadening measurements for main-sequence A-type stars reveal projected rotational velocities as high as $100-150 \, \mathrm{km \, s}^{-1}$ \citep{royer06,zorec12}, and long-baseline interferometric measurements probe the high oblateness of the Be star Archenar ($R_{\rm eq}/R_{\rm pol} \gtrsim 1.30$; \citealp{domiciano03,carciofi08,domiciano14}). Be stars are among the most extreme examples of highly spinning stars (e.g., \citealt{rivinius13}). 

Interferometric observations of bright, rapidly rotating stars e.g., Regulus \citep{mcalister05}, Altair \citep{monnier07}, $\beta-$Cassiopeiae and $\alpha-$Leonis \citep{che11}, reveal that the surface shapes of these stars are broadly consistent with a Roche-like external potential, which is expected when the mass distribution is centrally concentrated and the rotation profile is uniform \citep{maeder09}. A population study based on the $4 \, \mathrm{yr}$ \emph{Kepler} lightcurves of $611$ $\gamma-$Dor stars \citep{Li20} also revealed that a significant fraction of intermediate-mass stars have nearly uniform rotation rates throughout their entire main-sequence evolution. In close binary star systems, tidal forces drive the component stars towards synchronization, and when the angular momentum transport timescale is short compared to the radiative diffusion timescale, this can generate a roughly uniform angular velocity profile. In a more extreme scenario, such as the tidal stripping of mass from a star during close encounters with a supermassive black hole (i.e., a partial tidal disruption event; pTDE; see, e.g., \citealt{guillochon13, coughlin19, miles20}; see also \citealt{mockler26} for an overview and additional references), hydrodynamical simulations show that the stellar core is spun up due to the tidal torque and exhibits rigid-body rotation at a significant fraction of its breakup angular velocity \citep{bandopadhyay24}.

While it is obviously not necessary, there is thus good observational and theoretical evidence to suggest that many stars rotate with nearly uniform angular velocity. Under the assumption of uniform angular velocity, \citet{chandrasekhar33} used a polytropic equation of state (a special case of a barotropic equation of state that sets $p = p(\rho)$, where $p$ is the pressure and $\rho$ is the density) to derive the equilibrium structure of a slowly rotating star, specifically by writing the solution as a power series in the angular velocity squared ($\Omega^2$). His approach thus expands the density profile about the non-rotating Lane-Emden solution and truncates it at first order in $\Omega^2$. The oblateness of the star is estimated as a function of $\Omega$ and the polytropic index, but since the expansion is truncated at first order in $\Omega^2$, it will not be accurate at high rotation rates relative to $\Omega_{\star}$. 

An alternate approach to solving the structure equations, known as the self-consistent field (SCF) method, was introduced by \citealp{ostriker68}. Assuming a barotopic equation of state $p=p(\rho)$ and uniform angular velocity $\Omega$, they showed that the momentum equations can be integrated to obtain an algebraic relation between the gravitational potential, the centrifugal potential, and the enthalpy ($H \equiv \int \limits_0^{p_{\rm c}} dp/\rho$), namely that their sum is constant over the entire star. Additionally, the gravitational potential $\Phi$ (which satisfies Poisson's equation) can be expanded in Legendre polynomials. Starting with an initial guess for the density, they showed that the gravitational potential can be obtained from the expansion using an iterative approach, subject to the constraint arising from the hydrostatic equilibrium condition. While the original implementation of the SCF method fails to converge for large angular velocities, \citet{hachisu86} amended this issue by inverting the problem, i.e., assuming a fixed form of the gravitational potential and using it to solve for the rotation rate $\Omega$.

Stellar evolution codes such as {\sc mesa} \citep{paxton11,paxton19} solve the structure equations for rotating stars using a third approach, originally proposed by \citet{kippenhahn70}. This method is based on the Roche approximation, which assumes that the gravitational potential $\Phi = - G M(r)/r$ (where $M(r)$ is the mass enclosed within a radius $r$), i.e., the mass interior to spherical radius $r$ is not distorted by the rotation. For rigid rotation, this statement implies that surfaces of constant pressure and equipotential surfaces coincide. The rotational distortion of the star is modeled independently, by introducing two correction factors that depend on the surface area of an equipotential surface, $S_{\rm p}$, and the volume-equivalent radius, $r_{\rm p}$ \citep{paxton19}. This method works well for small rotation rates and centrally concentrated stars, which can be accurately described with the Roche approximation, but becomes inaccurate for less centrally concentrated density profiles. It also fails when the star approaches high rotational velocities, when the substantial angular distortion in the density profile renders the mass profile similarly and non-ignorably dependent on angle. 

While the works discussed above represent significant progress in our understanding of the equilibrium structure of rotating stars, we are not aware of a general analytic prescription for estimating the new equilibrium structure attained by an arbitrary (i.e., non-barotropic) initially non-rotating stellar model as it is torqued to some fraction of its characteristic angular velocity\footnote{Note that $\Omega_{\star}$ is a firm upper limit to the breakup angular velocity of the star, as it is the rotation rate where the centrifugal and self-gravitational forces balance at the stellar equator under the assumption that the equatorial radius does not increase as a byproduct of the rotation.} $\Omega_\star \equiv \sqrt{GM_\star/R_{\star}^3}$ on a timescale that is short relative to its thermal time. Nor are we aware of an accurate and well-tested constraint on the maximum value of $\Omega \equiv \Omega_{\rm crit}$ that an initially non-spinning star can be torqued up to. A widely adopted and very simple limit for the maximum rotation rate is derived from the Roche model, which yields $\Omega_{\rm crit} = \sqrt{8/27}\,\Omega_{\star} \simeq 0.54\,\Omega_{\star}$ and a rotational flattening of $R_{\rm equator}/R_{\rm pole} = 1.5$, where $R_{\rm equator}$ and $R_{\rm pole}$ are the equatorial and polar stellar radii. However, the Roche model is known to be inaccurate -- especially for high-mass stars (see Section \ref{sec:universality} below). The classical ellipsoidal figures of equilibrium \citep{chandrasekhar87} place constraints on the maximum attainable angular velocity and corresponding rotational flattening, derived from an energy variational method. For example, the Maclaurin spheroid prescription, which assumes a constant density, axisymmetric, rigidly rotating configuration, predicts a maximum stable rotation rate $\Omega/\sqrt{2\pi G \rho} \approx 0.474$ and corresponding flattening $R_{\rm eq}/R_{\rm pol} = 2.551$. While the predicted rotational flattening is extreme, the Maclaurin sequence never reaches its maximum rotation rate, instead bifurcating into the Jacobi branch at a lower angular velocity $\Omega/\sqrt{2\pi G \rho} \approx 0.432$ (or $R_{\rm eq}/R_{\rm pol} = 1.705$). Beyond the bifurcation point, the Jacobi ellipsoid (a triaxial rigidly rotating configuration) has a lower energy, and is hence more stable. \cite{lai93} generalized the ellipsoidal prescriptions to compressible polytropes, using a variational method to constrain the maximum rotation rate under the ellipsoidal approximation, i.e., imposing a Lane-Emden-like density profile with constant density surfaces being self-similar ellipsoids. Using an energy extremization condition, they obtained a polytropic-index-dependent limit on the maximum rotation rate and a ``mass-shedding limit,'' at which a fluid element situated at the equator cannot be supported by gravity against the centrifugal force. However, the mass-shedding limit is sensitive to the boundary condition at the surface, and not accurately constrained by the ellipsoidal model. Additionally, the predictions for the maximum stable angular velocity obtained using the ellipsoidal prescriptions and generalizations thereof are small relative to the Roche model.

Here we develop a new methodology, which we refer to as an ``adiabatic spin-up model'' (ASUM), to address these aspects of stellar rotation. Specifically, we assume that a star is torqued to a given uniform angular velocity $\Omega$ and that it conserves its non-rotating Lagrangian entropy profile in the process (i.e., the star is adiabatically spun up). We provide the basic equations and some fundamental considerations in Section \ref{sec:basic}; we note that because the centrifugal barrier in the radial momentum equation can be decomposed as the sum of a spherically symmetric term and another that is proportional to $Y^{0}_{2}(\theta) = 1-3\cos^2\theta$, one can correspondingly write the time-dependent positions of the Lagrangian fluid elements in the star as the sum of a spherically symmetric component and an angle-dependent component that is $\propto Y^{0}_{2}$. In Section \ref{sec:spherical} we derive an equation of motion for the spherically symmetric component that does not explicitly rely on the smallness of $\Omega$ in relation to $\Omega_{\star}$. We go on to derive equilibria, being the time-averaged state, for the spherically symmetric component over a wide range of {\sc mesa}-generated main sequence stars, and we show that there is a maximum angular velocity that satisfies $\Omega_{\rm crit} \simeq 80\% \Omega_{\star}$ for high-mass ($\gtrsim 1 M_{\odot}$) stars -- independent of age and over several orders of magnitude in central stellar density -- above which there is no equilibrium. We identify this upper limit as the maximum angular velocity attainable by the star, above which it must lose mass (and reduce its radius) to attain a new equilibrium. We also derive the $\Omega$-dependent eigenmodes (Section \ref{sec:sphmodes}) that describe the spherically symmetric stellar oscillations, showing that the oscillation frequency declines and the mode power is increasingly concentrated near the stellar surface as the rotation rate increases, and we consider the stabilizing effects of differential rotation in Section \ref{sec:non-uniform}. 

We analyze the angle-dependent Lagrangian response in Section \ref{sec:perturbations}. Unlike the spherically symmetric component, a self-consistent equation of motion for the aspherical contribution can only be derived when written as a power series in $\Omega^2$, and could therefore become inaccurate in the limit that $\Omega \sim \Omega_{\star}$. Nonetheless, we show that at its maximum attainable angular velocity $\Omega_{\rm crit}$, the equilibrium aspherical distortion of the star contributes a $\lesssim 10\%$ effect, implying that its influence on the maximum angular velocity -- through nonlinear couplings of the $Y^{0}_{2}$ terms -- is at the 1\% level. The maximum angular velocity and corresponding maximum ratio of the equatorial to polar radii, which we derive to be $R_{\rm equator}/R_{\rm pole} \lesssim 1.3$, are therefore robust. To support the analytic calculations and these conclusions, in Section \ref{sec:hydro} we present the results of three-dimensional smoothed-particle hydrodynamics (SPH) simulations of rapidly rotating stars that replicate the model setup, finding overall and very good agreement with the model predictions. 

We discuss the implications of our results in Section \ref{sec:discussion}, including the generality of the findings in Section \ref{sec:universality}: while the time-dependent response of the star depends on the means by which the star is torqued to its final angular velocity, the equilibrium states do not. Furthermore, while the maximum angular velocity $\Omega_{\rm crit} \simeq 0.80\,\Omega_{\star}$ and ratio of equatorial to polar radii $R_{\rm equator}/R_{\rm pole} \simeq 1.3$ depend on entropy conservation from the non-rotating state, they are actualized for effectively every star with mass $M_{\star} \gtrsim 1 M_{\odot}$, from zero-age to terminal-age main sequence and across several orders of magnitude in central density and hydrogen fraction. We also discuss higher-order ($\propto \Omega^4$) corrections to the spherical state (Section \ref{sec:high-order}), and -- in Section \ref{sec:Be-stars} -- that rotation near the breakup values predicted here alongside differential rotation could yield the Be phenomenon, and nonlinear couplings of the rotationally modified stellar eigenmodes could do so as well. We also discuss the applicability of this model, alongside the adiabatic mass loss model in \citet{bandopadhyay25}, to repeating partial tidal disruption events in Section \ref{sec:repeating-TDEs}. 

We briefly summarize and conclude in Section \ref{sec:summary}.

\section{Basic considerations and equations}
\label{sec:basic}
The axially symmetric momentum equations in spherical coordinates $\{r, \theta, \phi\}$ for a star rotating with uniform azimuthal velocity $\Omega$ are 
\begin{equation}
      \frac{\partial^2 r}{\partial t^2} + \frac{1}{\rho}\frac{\partial p}{\partial r} = -\frac{\partial \Phi}{\partial r} + \Omega^2 r \sin^2 \theta, \label{eq:momentum1}
\end{equation}
\begin{equation}
       r^2\frac{\partial^2\theta}{\partial t^2}+ \frac{1}{\rho}\frac{\partial p}{\partial \theta} = -\frac{\partial \Phi}{\partial \theta} + \Omega^2 r^2 \sin \theta \cos \theta, \label{eq:momentum2}
\end{equation}
where $\rho$, $p$, and $\Phi$ are the density, pressure and gravitational potential respectively, $\partial/\partial t$ is the Lagrangian time derivative, and the gravitational potential satisfies Poisson's equation:
\begin{equation}
    \frac{1}{r^2}\frac{\partial}{\partial r}\left(r^2\frac{\partial\Phi}{\partial r}\right)+\frac{1}{r^2\sin\theta}\frac{\partial}{\partial \theta}\left(\sin\theta\frac{\partial\Phi}{\partial \theta}\right) = 4\pi G \rho. \label{eq:poisson}
\end{equation}
The standard perturbative approach \citep{chandrasekhar33} to solving the three preceding relations for the equilibrium state follows from imposing strict time independence, such that $\partial/\partial t \equiv 0$, and defining the background state as the non-rotating one, such that $\rho(r,\theta) = \rho_0(r)+\Omega^2\rho_1(r,\theta)$ and similarly for the other variables; the leading-order dependence as $\Omega^2$ follows both from the functional form of the equations and from symmetry considerations. One then inserts these definitions into Equations \eqref{eq:momentum1}, \eqref{eq:momentum2}, and \eqref{eq:poisson}, expands them to leading order in $\Omega^2$, and equates like-power terms to generate zeroth- and first-order relations for the various functions. The system is then solvable after one imposes an additional relationship between the pressure and density. 

This solution is formally an infinite series in $\Omega^2$, and while it is highly accurate at order $\Omega^2$ when $\Omega/\Omega_{\star} \ll 1$, it is obviously less so once this ratio is of the order tens of percent. To understand the rapidly rotating limit and address the maximum rotation rate of a star, $\Omega_{\rm crit}$, one would need to expand the solution to high order in $\Omega^2$, and even then (i.e., given this solution) it is not immediately clear how one would self-consistently define $\Omega_{\rm crit}$. For example, one could hope to associate $\Omega_{\rm crit}$ with a radius of convergence of the series, but precisely when (in $\Omega$) this limit is reached would be a function of $r$ (potentially making this definition ambiguous), and the number of terms required to accurately constrain its value could be inordinately large. 

To circumvent these issues we consider an alternative setup where a star is non-rotating for all $t<0$, and at this time the star is imparted some uniform angular velocity $\Omega$ over a timescale that is short relative to its thermal time. We also assume that there is not substantial shock-heating as a byproduct of the imposed rotation and (subsequent) stellar expansion, implying that the entropy of each fluid element is conserved as the star is torqued. We will primarily focus on the thought experiment in which the star is instantaneously spun up to $\Omega$, but letting $\Omega \rightarrow \Omega(t)$ is straightforward and, as we show below, the time dependence of $\Omega$ does not affect the equilibrium state about which the star oscillates. Because the star is forced to retain the same angular velocity at all radii, this process does not conserve specific angular momentum, as the expansion of the star would otherwise decrease the angular velocity of the fluid elements at large radii. Our motivation for considering only uniform $\Omega$ is that we are (eventually) looking for time-steady solutions characterized by uniform angular velocity, but -- aside from the observational motivation provided in the Introduction \ref{sec:intro} -- this could physically be achieved through efficient angular momentum transport via viscous-like processes (e.g., magnetically mediated turbulence); it is straightforward to allow the angular momentum to be conserved instead (see the discussion and examples in Section \ref{sec:non-uniform} below). 

Given this setup, we cannot (necessarily) ignore the time derivatives in the momentum equations, even though the constant angular velocity of the star equates to a time-steady externally supplied force for all $t > 0$, and it is also obviously time-steady -- and zero -- for all $t < 0$. We then note that the centrifugal term on the right-hand side of Equation \eqref{eq:momentum1} can be written
\begin{equation}
    \Omega^2r\sin^2\theta = \frac{2}{3}r\Omega^2+\frac{1}{3}\left(1-3\cos^2\theta\right)r\Omega^2, \label{eq:centrifugal}
\end{equation}
and thus manifestly separates into a spherically symmetric term, $2\Omega^2 r/3$, and a term that is proportional to $Y^{0}_2(\theta) = 1-3\cos^2\theta$. Additionally, the driving term that enters into the $\theta$-momentum equation \eqref{eq:momentum2} only arises from the non-spherically-symmetric nature of the centrifugal force, i.e., $\sin\theta\cos\theta \propto \partial Y^{0}_{2}/\partial \theta$.

These observations suggest that we can alternatively write the Lagrangian positions of the fluid elements as
\begin{equation}
\begin{split}
    &r(\Omega,r_0, \theta_0,t) = r_{\rm s}(\Omega,r_0,t)+r_1(\Omega, r_0,\theta_0,t), \\ 
    &\theta(\Omega,r_0,\theta_0,t) = \theta_0+\theta_1(\Omega, r_0,\theta_0,t),
\end{split} \label{pertsdef}
\end{equation}
such that it is {only} the angle-dependent terms that are assumed small and scale as $\propto \Omega^2$ to leading order (i.e., $r_1(\Omega,r_0,\theta_0,t) \propto \Omega^2 \tilde{r}_1(r_0,\theta_0,t)$, and similarly for $\theta_1$, but we simply maintain $r_1(\Omega,r_0,\theta_0,t)$ for ease of notation). That is, we do not immediately write the spherically symmetric state as $r_{\rm s}(\Omega_0,r_0,t) = r_0+\Omega^2 r_1(r_0,t)$, even though this decomposition is possible (as it must be) and we use this feature immediately below. In doing so and provided that we can uniquely isolate the spherically symmetric components in the fluid equations, the equation of motion for $r_{\rm s}(\Omega, r_0,t)$ need not rely on any approximations related to the smallness of $\Omega$.

Under this set of approximations, Lagrangian mass conservation yields the density:
\begin{multline}
\rho = \rho_0(r_0)\left(\frac{\partial r_{\rm s}}{\partial r_0}\right)^{-1}\left(\frac{r_{\rm s}}{r_{0}}\right)^{-2}  \\
\times\left(1-\frac{1}{r_0^2}\frac{\partial}{\partial r_0}\left[r_0^2 r_1\right]-\frac{1}{\sin\theta_0}\left[\sin\theta_0\theta_1\right]\right), \label{eq:density}
\end{multline}
while entropy conservation adopting an adiabatic index $\Gamma$ yields the pressure:
\begin{multline}
    p = p_0(r_0)\left(\frac{\partial r_{\rm s}}{\partial r_0}\right)^{-\Gamma}\left(\frac{r_{\rm s}}{r_{0}}\right)^{-2\Gamma} \\ 
    \times\left(1-\frac{\Gamma}{r_0^2}\frac{\partial}{\partial r_0}\left[r_0^2 r_1\right]-\frac{\Gamma}{\sin\theta_0}\left[\sin\theta_0\theta_1\right]\right). \label{eq:pressure}
\end{multline}
Note that we have already replaced $r_{\rm s}$ with $r_0$ in both of the terms proportional to subscript-1 quantities, as $r_{\rm s} = r_0$ to leading order in $\Omega$. We also have, again to the lowest order required for self-consistency, 
\begin{equation}
    \frac{\partial}{\partial r} = \frac{\partial r_0}{\partial r}\frac{\partial}{\partial r_0} = \left(\frac{\partial r}{\partial r_0}\right)^{-1}\frac{\partial}{\partial r_0},
\end{equation}
\begin{equation}
    \frac{\partial}{\partial \theta} = \frac{\partial}{\partial \theta_0}-\frac{\partial r_1}{\partial \theta_0}\frac{\partial}{\partial r_0}.
\end{equation}

In the next subsection we use the preceding relations to derive the equation of motion for the rotating and spherically symmetric state, and we derive explicit solutions for the ``equilibrium spherically symmetric state'' that is the time averaged one for a range of {\sc mesa}-generated stars. We show that there is a maximum rotation rate, $\Omega_{\rm crit}$, above which there are no equilibrium solutions and that we identify as the maximum angular velocity of the star; for stars with masses $M_{\star} \gtrsim 1 M_{\odot}$, this critical angular velocity is $\Omega_{\rm crit} \simeq 0.80 \Omega_{\star}$, where $\Omega_{\star} = \sqrt{GM_{\star}}/R_{\star}^{3/2}$ with $R_{\star}$ the non-rotating stellar radius. We additionally show that the time-dependent response of the star can be reconstructed with the eigenmodes of the equilibrium state, and those modes (and their frequencies) self-consistently depend on $\Omega$. 

The aspherical perturbations are analyzed in Section \ref{sec:perturbations}. We note that there will be additional spherically symmetric terms -- and thus modifications to the spherically symmetric state -- that arise from products of the aspherical perturbations; the self-consistency of this approach therefore relies on the smallness of those perturbations. We show explicitly (also in Section \ref{sec:perturbations}) that this is indeed the case for all $\Omega \le \Omega_{\rm crit}$, and that the nonlinear couplings of the perturbations constitutes a $\lesssim 1\%$ correction to the spherically symmetric state. The accuracy of the critical rotation rate and the aspherical corrections are verified against hydrodynamical simulations in Section \ref{sec:hydro}. 

\section{Spherically symmetric state}
\label{sec:spherical}
We anticipate expanding all of the angle-dependent corrections in spherical harmonics, and hence the radial momentum equation for the spherically symmetric Lagrangian displacement, $r_{\rm s}$, contains only the first term in Equation \eqref{eq:centrifugal}, as the second term will contribute to the equation of motion for the perturbations. Then combining the equations in Section \ref{sec:basic} (see also \citealt{bandopadhyay25}) yields the following equation for $r_{\rm s}$:
\begin{multline}
    \frac{\partial^2 r_{\rm s}}{\partial t^2}+\frac{1}{\rho_0}\left(\frac{r_{\rm s}}{r_{0}}\right)^2\frac{\partial}{\partial r_0}\left[p_0\left(\frac{\partial r_{\rm s}}{\partial r_0}\right)^{-\Gamma}\left(\frac{r_{\rm s}}{r_0}\right)^{-2\Gamma}\right] \\
    -\frac{2}{3}\Omega^2r_{\rm s} = -\frac{GM_0(r_0)}{r_{\rm s}^2}. \label{rseq0}
\end{multline}
Here
\begin{equation}
    M_0(r_0) = 4\pi \int \rho_0 r_0^2\,dr_0
\end{equation}
is the mass profile of the original star, the pressure profile of which also satisfies hydrostatic balance:
\begin{equation}
\frac{1}{\rho_0}\frac{\partial p_0}{\partial r_0} = -\frac{GM_0}{r_0^2}.
\end{equation}
We now non-dimensionalize the fluid variables by introducing the following definitions:
\begin{equation}
\begin{split}
    &r_{\rm s} = R_{\star}\xi_{\rm s}(\xi_0,\tau), \,\,\, r_0 = R_{\star}\xi_0, \,\,\, \rho_0 = \frac{M_{\star}}{4\pi R_{\star}^3}g_0(\xi_0), \\ 
    &p = \frac{GM_{\star}^2}{4\pi R_{\star}^4}h_0(\xi_0), \,\,\, M_0 = M_{\star} m_0(\xi_0), \,\,\, \omega=\frac{\Omega}{\Omega_{\star}}, \\ 
    & t = \frac{R_{\star}^{3/2}}{\sqrt{GM_{\star}}}\tau, \,\,\, \Omega_{\star} = \frac{\sqrt{GM_{\star}}}{R_{\star}^{3/2}}. \label{dimdefs}
    \end{split}
\end{equation}
Upon making these substitutions and using the hydrostatic balance condition for the original star, Equation \eqref{rseq0} becomes
\begin{multline}
    \frac{\partial^2\xi_{\rm s}}{\partial \tau^2}+\left(\frac{\xi_{\rm s}}{\xi_0}\right)^2\bigg(-\frac{m_0}{\xi_0^2}\left(\frac{\partial\xi_{\rm s}}{\partial \xi_0}\right)^{-\Gamma}\left(\frac{\xi_{\rm s}}{\xi_0}\right)^{-2\Gamma} \\ 
    +\frac{h_0}{g_0}\frac{\partial}{\partial \xi_0}\left[\left(\frac{\partial\xi_{\rm s}}{\partial \xi_0}\right)^{-\Gamma}\left(\frac{\xi_{\rm s}}{\xi_0}\right)^{-2\Gamma}\right]\bigg)-\frac{2}{3}\omega^2\xi_{\rm s} = -\frac{m_0}{\xi_{\rm s}^2}. \label{xiseq}
\end{multline}

\subsection{Equilibrium displacement}
\label{sec:equilibrium}
Subject to the initial conditions $\xi_{\rm s}(\tau = 0) = \xi_0$ and $\partial \xi_{\rm s}/\partial \tau (\tau = 0) = 0$, the Lagrangian radial displacement will evolve in a time-dependent way according to Equation \eqref{xiseq}. We are primarily interested in the equilibrium solution, which is the one about which the system oscillates\footnote{Note that this definition is consistent with the equilibrium state used in standard linear perturbation theory, being the static stellar profile.} and for which $\partial\xi_{\rm s}/\partial \tau = 0$. The equilibrium state, $\xi_{\rm eq}$, therefore satisfies
\begin{multline}
 -\frac{2}{3}\omega^2\xi_{\rm eq}+\left(\frac{\xi_{\rm eq}}{\xi_0}\right)^2\bigg(-\frac{m_0}{\xi_0^2}\left(\frac{\partial\xi_{\rm eq}}{\partial \xi_0}\right)^{-\Gamma}\left(\frac{\xi_{\rm eq}}{\xi_0}\right)^{-2\Gamma} \\ 
    +\frac{h_0}{g_0}\frac{\partial}{\partial \xi_0}\left[\left(\frac{\partial\xi_{\rm eq}}{\partial \xi_0}\right)^{-\Gamma}\left(\frac{\xi_{\rm eq}}{\xi_0}\right)^{-2\Gamma}\right]\bigg) = -\frac{m_0}{\xi_{\rm eq}^2}. \label{xieqeq}
\end{multline}
To numerically integrate this expression, we require that the displacement $\xi_{\rm eq}$ and its derivative be finite at the surface, at which we assume that the pressure, $h_0$, and the sound speed (squared), $\Gamma h_0/g_0$, approach zero. Then we can define $\xi_{\rm eq}(\xi_0 = 1) = \xi_{\star}$, and solving Equation \eqref{xieqeq} for the derivative at the surface (using $h_0/g_0 \rightarrow 0$ at $\xi_0 = 1$) yields
\begin{equation}
    \frac{\partial\xi_{\rm eq}}{\partial \xi_0}\bigg{|}_{\xi_0 = 1} 
    = \left(\frac{1}{\xi_{\star}^2}-\frac{2}{3}\omega^2\xi_{\star}\right)^{-\frac{1}{\Gamma}}\xi_{\star}^{\frac{2}{\Gamma}-2}. \label{spheqbc}
\end{equation}
Given some value of $\xi_{\star}$ and this additional boundary condition, we can integrate Equation \eqref{xieqeq} inward from the surface. The resulting solution generally will not satisfy $\xi_{\rm eq}(0) = 0$, which is the additional boundary condition that must be upheld for a realistic stellar interior, i.e., the central density should be neither zero nor infinite. We can then iterate on $\xi_{\star}$ until the inner boundary condition $\xi_{\rm eq}(0) \simeq 0$ is satisfied to a high degree of tolerance, which fixes the solution. The corresponding equilibrium solution for the density is then, from Equation \eqref{eq:density},
\begin{equation}
    \rho_{\rm eq}(\xi_0) = \rho_0(\xi_0)\left(\frac{\partial\xi_{\rm eq}}{\partial \xi_0}\right)^{-1}\left(\frac{\xi_{\rm eq}}{\xi_0}\right)^{-2},
\end{equation}
with an analogous expression for the equilibrium pressure profile that comes from Equation \eqref{eq:pressure}.

Before moving on to the time-dependent response and the application of these results to {\sc mesa}-generated stars, we note that the equilibrium solution manifestly satisfies 
\begin{equation}
    \xi_{\rm eq} \simeq \xi_0+\mathcal{O}\left[\omega^2\right]
\end{equation} 
in the limit that $\omega \ll 1$. The equation satisfied by the leading-order correction is not (very) relevant here, because we have not explicitly made the $\omega \ll 1$ approximation in deriving the equation, and hence this approximation is not necessary. Nonetheless, it demonstrates that we were justified in replacing $\xi_{\rm s}$ with $\xi_0$ when simplifying the expressions for the density and pressure that result from mass and entropy conservation in Section \ref{sec:basic}.

\subsection{Spherically symmetric eigenmodes}
\label{sec:sphmodes}
Given the equilibrium solution, the time-dependent response of the spherically symmetric Lagrangian displacement can be written
\begin{equation}
    \xi_{\rm s} = \xi_{\rm eq}(\xi_0)+\xi_{\rm p}(\tau,\xi_0),
\end{equation}
where we have suppressed the dependence on $\Omega$ for brevity. There is no loss of generality in writing the solution in this way, but upon inserting this representation in Equation \eqref{xiseq}, linearizing about $\xi_{\rm p}$, and taking the Laplace transform, where the Laplace transform of $\xi_{\rm p}$ is
\begin{equation}
    \tilde{\xi}_{\rm p}(\sigma,\xi_0) = \int_0^{\infty}\xi_{\rm p}(\tau,\xi_0)e^{-\sigma\tau}d\tau,
\end{equation}
we derive the following equation for $\tilde{\xi}_{\rm p}$:
\begin{equation}
    \mathcal{L}\left[\tilde{\xi}_{\rm p}\right] = \sigma\left(\xi_0-\xi_{\rm eq}\right), \label{lawe}
\end{equation}
where the right-hand side of this expression arises from the initial conditions (i.e., at $\tau = 0$) that $\xi_{\rm s} = \xi_0$ and $\partial\xi_{\rm s}/\partial \tau = 0$, and 
\begin{equation}
\begin{split}
&\mathcal{L}\left[\tilde{\xi}_{\rm p}\right] = \left(\sigma^2-\frac{2}{3}\omega^2\left(2\Gamma-1\right)-\left(4-2\Gamma\right)\frac{m_0}{\xi_{\rm eq}^3}\right)\tilde{\xi}_{\rm p} \\ 
&+\Gamma\left(-\frac{2}{3}\omega^2\xi_{\rm eq}+\frac{m_0}{\xi_{\rm eq}^2}\right)\left(\frac{\partial\xi_{\rm eq}}{\partial \xi_0}\right)^{-1}\frac{\partial\tilde{\xi}_{\rm p}}{\partial \xi_0} \\ 
&-\frac{\Gamma h_0}{g_0}\left(\frac{\xi_{\rm eq}}{\xi_0}\right)^{2-2\Gamma}\left(\frac{\partial\xi_{\rm eq}}{\partial \xi_0}\right)^{-\Gamma} \\ 
&\times \frac{\partial}{\partial \xi_0}\left[2\frac{\tilde{\xi}_{\rm p}}{\xi_{\rm eq}}+\left(\frac{\partial\xi_{\rm eq}}{\partial \xi_0}\right)^{-1}\frac{\partial\tilde{\xi}_{\rm p}}{\partial\xi_0}\right]. \label{perteqs}
\end{split}
\end{equation}
The detailed and time-dependent response of the star is determined by including the ``driving term'' for the perturbations on the right-hand side of Equation \eqref{lawe}. More interesting are the eigenmodes, which are the functions that we denote $\xi_{\rm p, n}$, are normalized to unity at the surface, and satisfy Equation \eqref{lawe} with the right-hand side equal to zero and -- similar to $\xi_{\rm eq}$ by requiring the $\xi_{\rm p}$ be expandable about the surface -- the boundary condition
\begin{multline}
    \frac{\partial\xi_{\rm p, n}}{\partial \xi_0}\bigg{|}_{\xi_0 = 1} = \xi_{\star}^{\frac{2}{\Gamma}-2}\left(\frac{1}{\xi_{\star}^2}-\frac{2}{3}{\omega^2}\xi_{\star}\right)^{-\frac{1}{\Gamma}-1} \\ 
    \times\frac{1}{\Gamma}\left(-\sigma_{\rm n}^2+\frac{2}{3}\omega^2\left(2\Gamma-1\right)+\left(4-2\Gamma\right)\frac{1}{\xi_{\star}^3}\right).
\end{multline}
The eigenvalues $\sigma_{\rm n}$ are determined by requiring that the eigenfunctions satisfy the third boundary condition $\xi_{\rm p, n}(0) = 0$.

Equation \eqref{lawe} reduces to the standard linear adiabatic wave equation (e.g., \citealt{hansen04}) when $\omega = 0$ and $\xi_{\rm eq} = \xi_0$. However, since we have not made the approximation that the rotation rate of the star is small\footnote{As noted above, with the caveat is that the nonlinear couplings of the aspherical perturbations are small, which they are (as shown in Section \ref{sec:perturbations} below).}, we need not restrict our solutions to this region of parameter space. Equation \eqref{lawe} (and Equation \ref{perteqs}) therefore describes the eigenmodes appropriate to spherically symmetric oscillations of a uniformly rotating star, such that the rotation rate modifies the eigenvalues (and eigenfunctions) in a way that is consistent with the analysis. 

\subsection{Results for {\sc mesa}-evolved stars}
\label{sec:mesa-app}
Stars on the main sequence with masses $\lesssim 20 M_{\odot}$ are primarily dominated by gas pressure and therefore satisfy $\Gamma \simeq 5/3$. We use this as the adiabatic index throughout this section and return to the influence of $\Gamma$ in Section \ref{sec:adindex}.

\begin{figure*}
\includegraphics[width=0.55\textwidth]{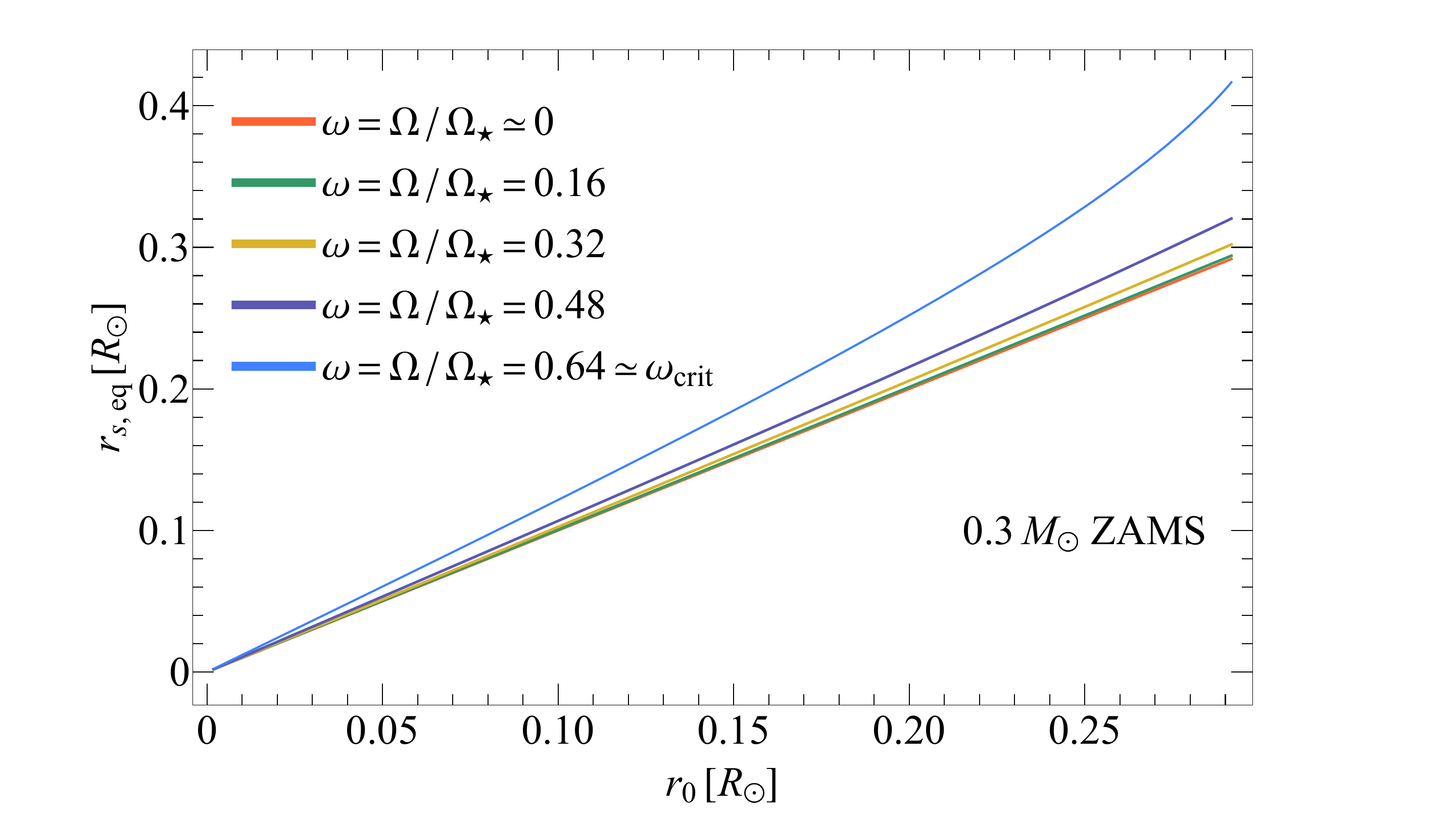} \hspace{-1.4cm}
    \includegraphics[width=0.55\textwidth]{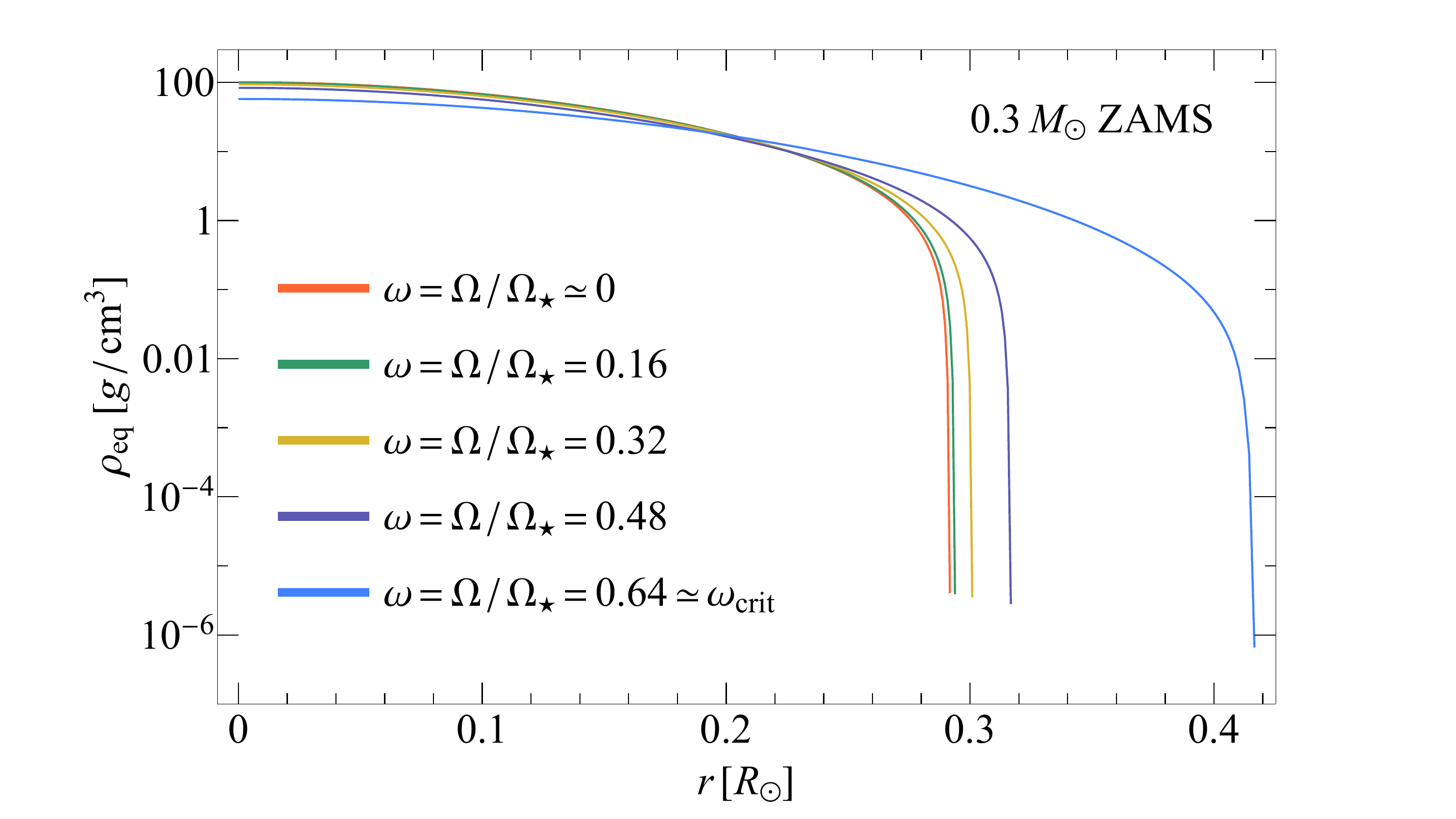}
    \hspace{-.2in}\includegraphics[width=0.55\textwidth]{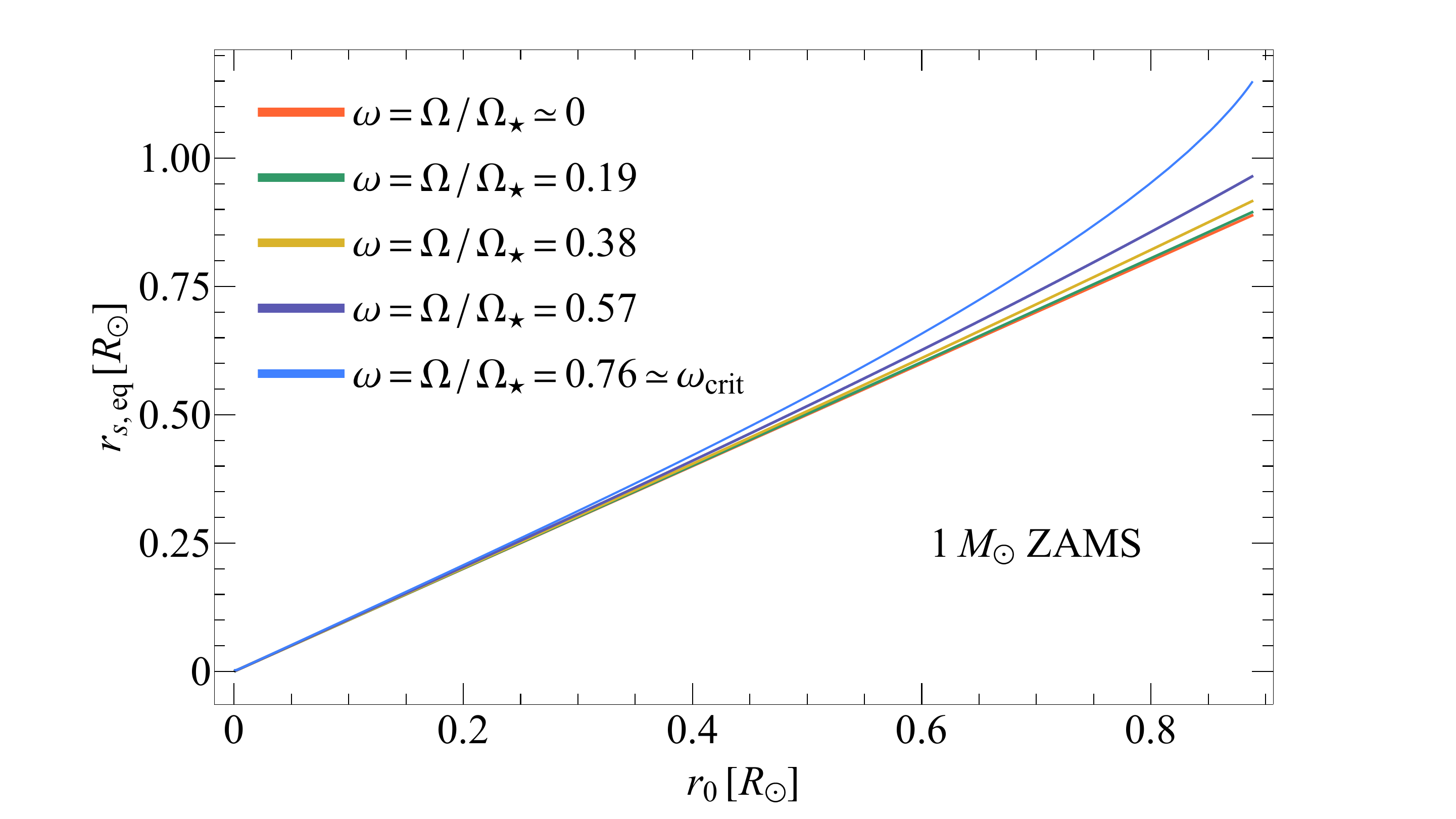} \hspace{-1.35cm}
    \includegraphics[width=0.55\textwidth]{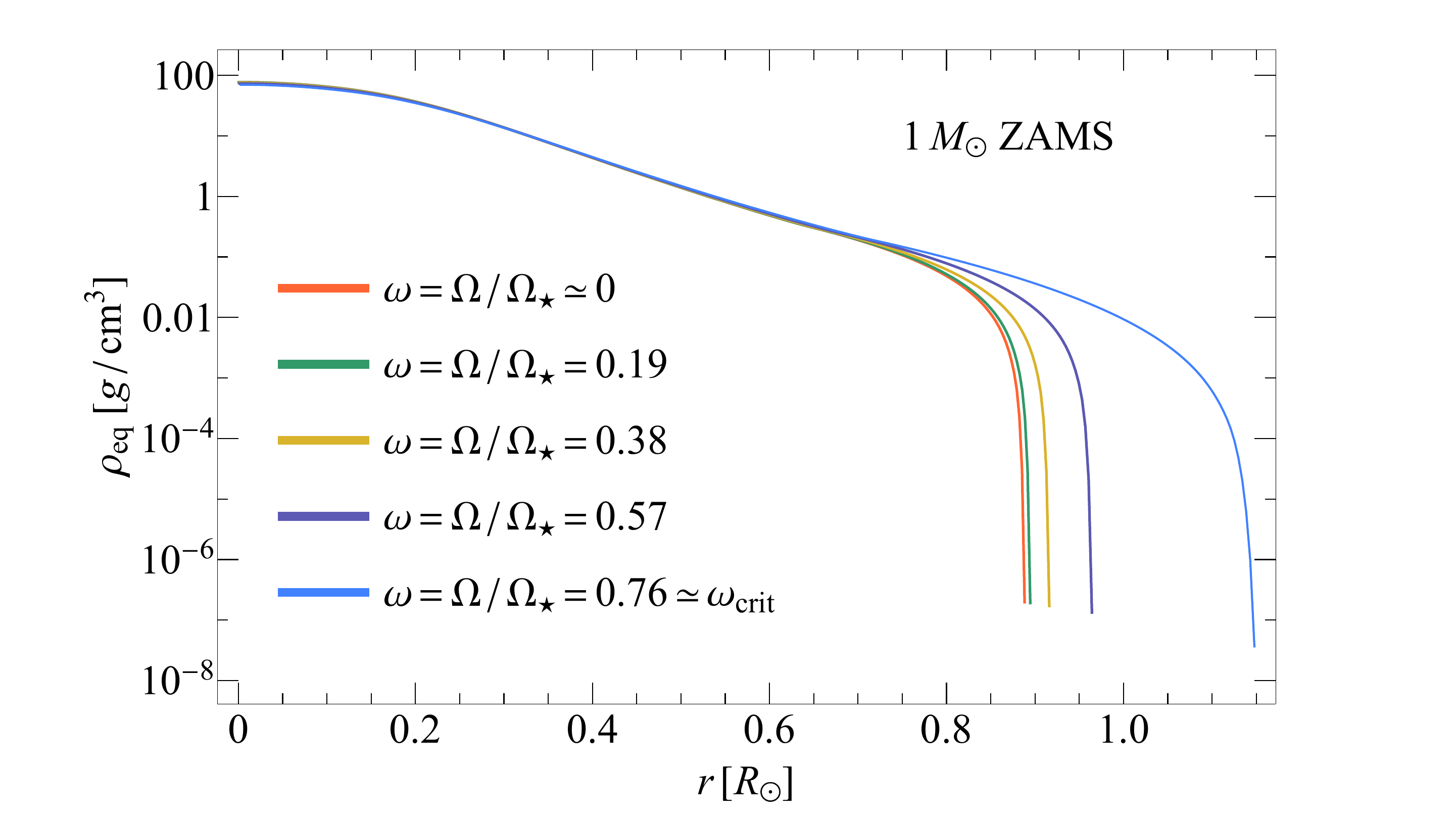}
     \includegraphics[width=0.55\textwidth]{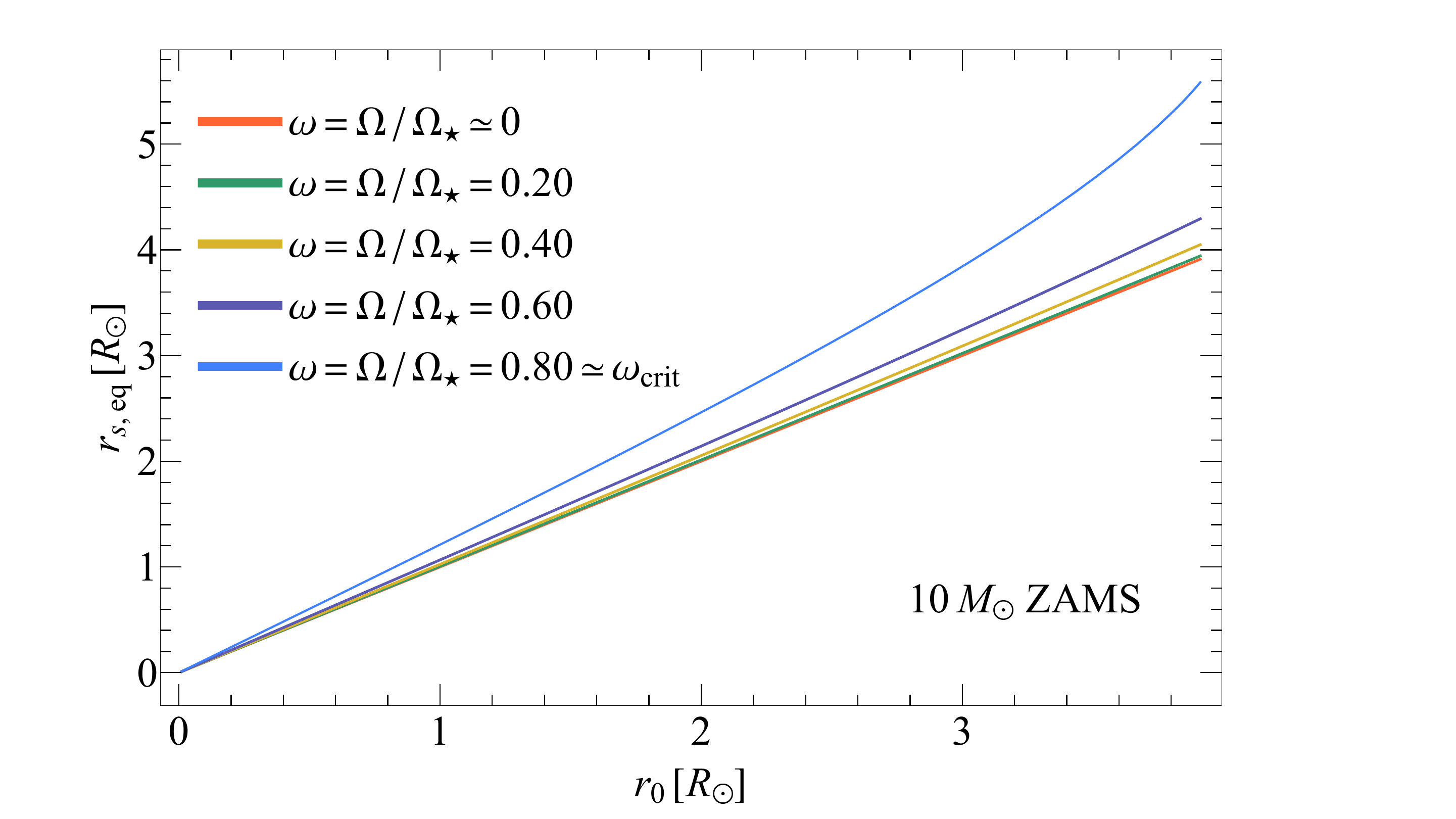} \hspace{-1.4cm}
    \includegraphics[width=0.55\textwidth]{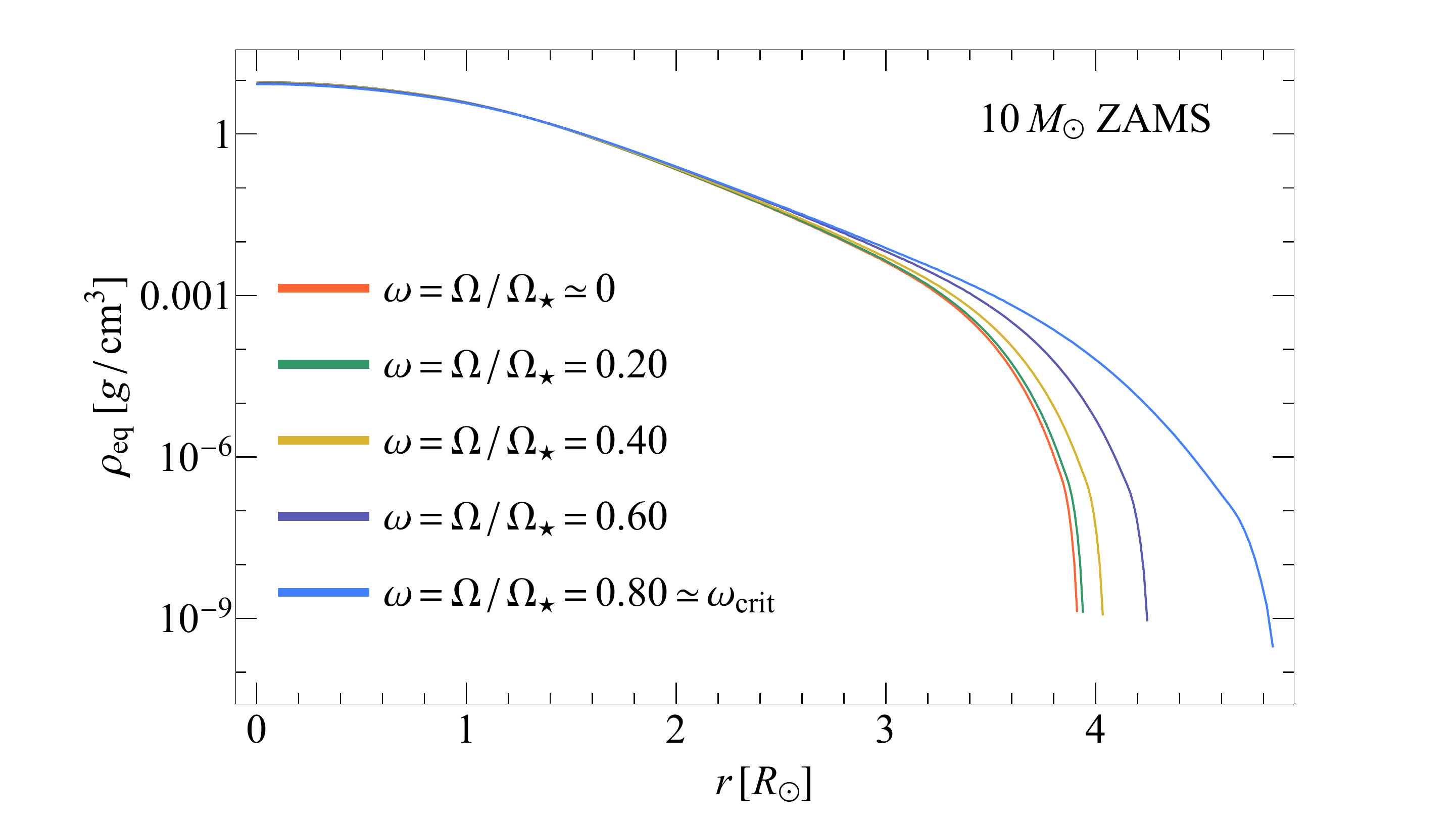}
    \caption{The spherically symmetric, equilibrium Lagrangian displacement as a function of the initial Lagrangian radius (left), and the equilibrium density profile as a function of Eulerian radius (right) for a $0.3 M_{\odot}$ (top), $ 1M_{\odot}$ (middle), and $10 M_{\odot}$ (bottom) star. The curves correspond to the dimensionless rotation rates shown in the legend of each panel. For small $\omega$ the equilibrium displacement satisfies $r_{\rm s, eq} \simeq r_0$ and the density profile is largely unaffected, but both become increasingly modified as the angular velocity approaches $\omega_{\rm crit}$ (the blue curve in each panel), beyond which there are no solutions. }\label{fig:ZAMS1-rotation}
\end{figure*}

\begin{figure}
  \hspace{-.3in}  \includegraphics[width=0.575\textwidth]{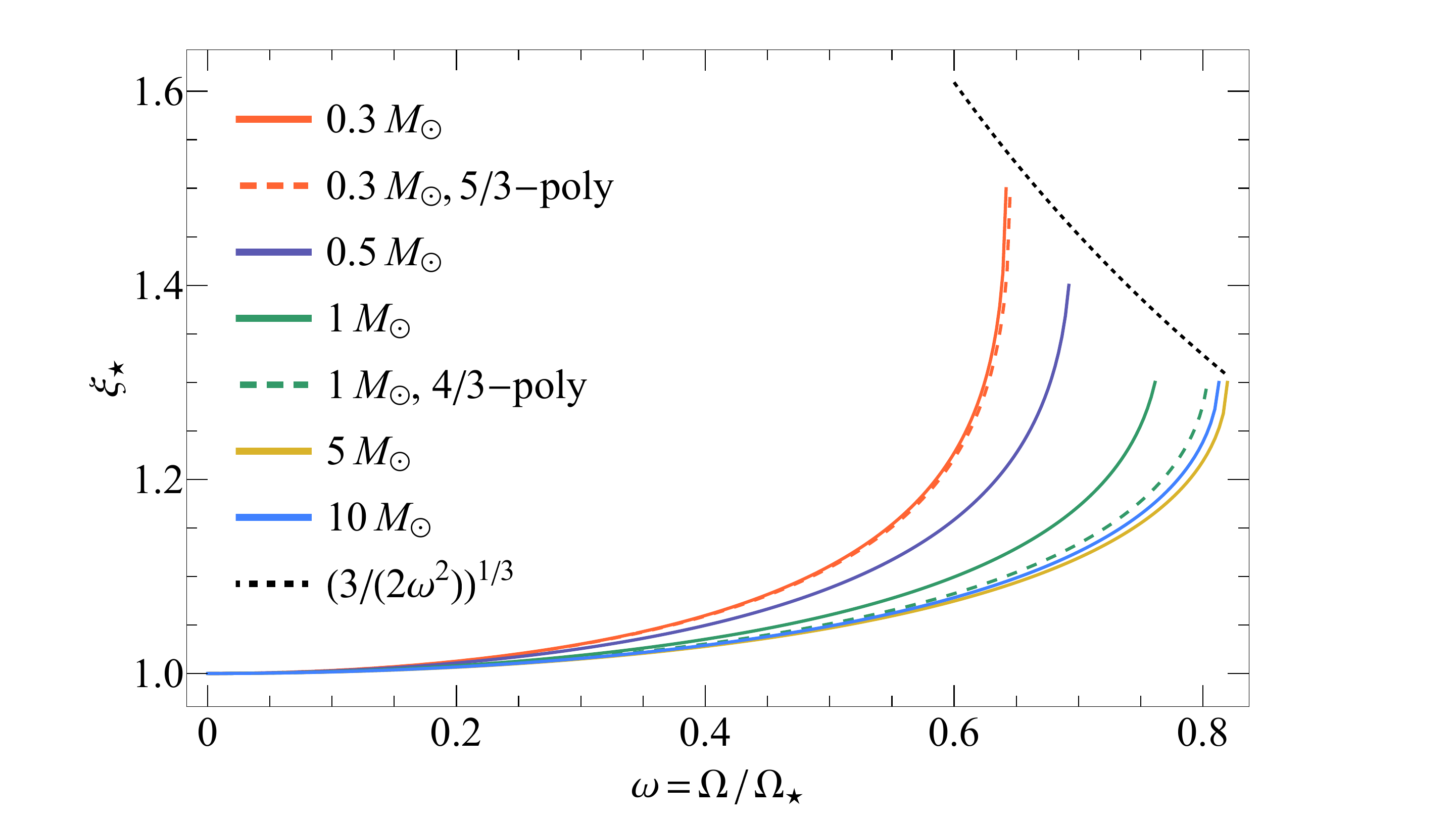} 
   \caption{The dimensionless radius of the star relative to the non-rotating radius, $\xi_{\star}$, as a function of the dimensionless rotation rate, $\omega$, for the stars in the legend. The dashed curves are polytropic profiles matched to the bulk stellar properties, i.e., the dashed-orange (dashed-green) is a 5/3-polytrope (4/3-polytrope) matched to the mass and radius of the $0.3 M_{\odot}$ ZAMS ($1 M_{\odot}$ ZAMS) star. The black-dotted curve is the maximum possible value of $\xi_{\star}(\omega)$ beyond which $\xi_{\star}$ cannot extend, which comes from balancing the centrifugal and self-gravitational forces at the stellar surface. The maximum $\xi_{\star}$ reached at $\omega_{\rm crit}$, which is coincident with where each curve ends, is close to, but does not equal, this maximum value.}
   \label{fig:mesa-R-vs-Omega}
\end{figure}

\begin{figure*}
     \hspace{-.25in}  \includegraphics[width=0.58\textwidth]{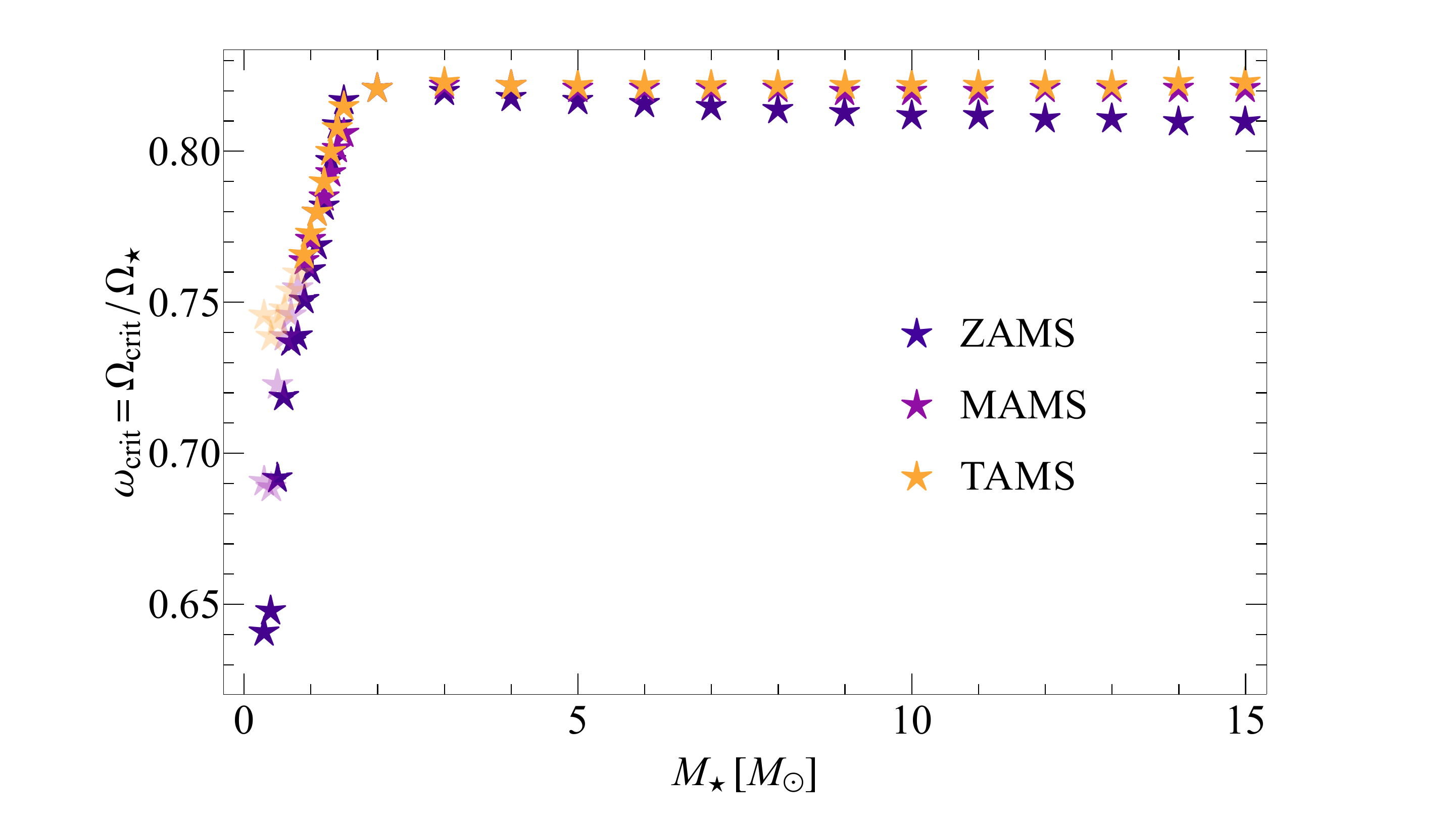} 
     \hspace{-.55in}
    \includegraphics[width=0.58\textwidth]{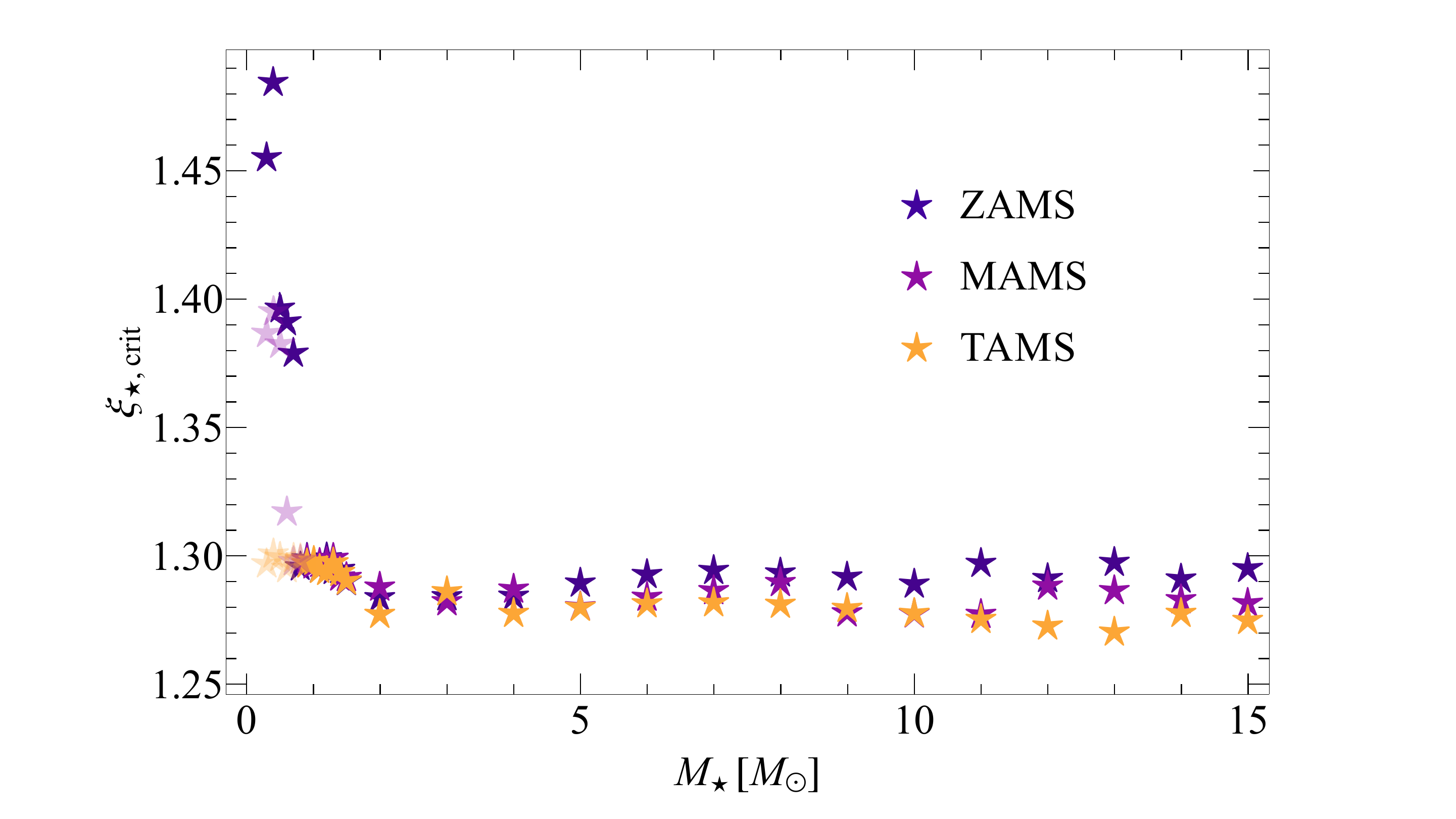}
    \caption{Left: the maximum stable angular velocity $\Omega_{\rm crit}$, in units of $\Omega_\star = \sqrt{GM_\star/R_\star^3}$, as a function of stellar mass, for ZAMS, MAMS and TAMS stars. Low-mass stars ($M_\star < 0.9 M_\odot$) depicted with semi-transparent markers,do not reach MAMS or TAMS within the age of the universe, and are not observationally relevant. Right: the dimensionless radius of the stellar surface (normalized by the original stellar radius $R_\star$) as the angular velocity approaches $\omega_{\rm crit}$, for the same stars.} \label{fig:mesa-M-vs-Omegacrit}
\end{figure*}

Figure \ref{fig:ZAMS1-rotation} shows the results of this model applied to an initially non-spinning $0.3 M_{\odot}$ star (top), $1M_\odot$ star (middle), and $10 M_{\odot}$ star (bottom), all at zero-age main sequence (ZAMS; when the core hydrogen fraction is $X_{\rm c} \sim 0.7$) and constructed with {\sc mesa} (version 24.08.1, \citealp{paxton11}). The left panels illustrate the equilibrium Lagrangian radius in solar radii, $r_{\rm s, eq} = R_{\star}\xi_{\rm eq}(\xi_0)$, as a function of the initial Lagrangian radius, $r_0$, for the rotation rates in the legend, while the right panels give the equilibrium and Eulerian density profiles, $\rho_{\rm eq}(r)$, in g cm$^{-3}$. The orange curves correspond to the non-rotating density profiles (and, needless to say, have $\xi_{\rm eq} = \xi_0$), and as the angular velocity increases the stellar radius correspondingly increases and the average (and central) density declines. Figure \ref{fig:mesa-R-vs-Omega} provides the ratio of the stellar radius to the initial stellar radius, $\xi_{\star}$, as a function of the dimensionless angular velocity, and highlights the increase in the stellar radius and the dependence on $\omega$. Note that the dashed curves adopt polytropic relationships between the pressure and the density, i.e., $p \propto \rho^{\gamma}$, where $\gamma = 5/3$ and $\gamma = 4/3$ for the $0.3 M_{\odot}$ and $1 M_{\odot}$ stars, respectively, and each polytrope is matched to the appropriate stellar mass and radius. 

Each of these figures highlights that the small-$\omega$ response of the star to rotation is as-expected: the radius increases in a way that is $\propto \omega^2$ and the average density declines accordingly under the influence of the centrifugal barrier. However, as the angular velocity approaches an appreciable fraction of $\Omega_{\star}$, $\xi_{\star}$ increases as a stronger function of $\omega$ and there is a critical value, which we define as $\omega_{\rm crit} = \Omega_{\rm crit}/\Omega_{\star}$, above which no solutions can be found. That is, integrating from the surface and shooting inward while increasing $\xi_{\star}$ does not permit a solution with $\xi_{\star} < \left(3/(2\omega^2)\right)^{1/3}$, which is the dimensionless radius at which surface centrifugal and self-gravitational forces balance and beyond which the surface boundary condition \eqref{spheqbc} cannot be satisfied. The black-dotted curve in Figure \ref{fig:mesa-R-vs-Omega} represents this relationship, and demonstrates that the maximum value of $\xi_{\star}$ reached at $\omega_{\rm crit}$, defined as $\xi_{\star, \rm crit}$, is close to but less than this maximum value, and hence the solution in the limit that $\Omega \rightarrow \Omega_{\rm crit}$ is well-defined and physical. We identify this angular velocity as the largest one that is able to be sustained by the star and beyond which the star is destroyed, or at least substantially modified by, rotation. 

Figure \ref{fig:mesa-M-vs-Omegacrit} illustrates the maximum angular velocity as a function of stellar mass on the left, and the corresponding ratio of the stellar radius at breakup to the original stellar radius on the right. The differently colored markers in each panel are appropriate to the stellar age indicated in the legend, where terminal age main sequence (TAMS) corresponds to the central hydrogen mass fraction falling below $0.1\%$, while middle age main sequence (MAMS) coincides with a central hydrogen mass fraction $X_{\rm c} \lesssim 0.2$ (semi-transparent symbols are stars that do not exist within the age of the Universe, but we show them anyway for completeness). We see that the maximum angular velocity is an increasing function of stellar mass in going from $0.3 M_{\odot}$ to $\sim 1.5 M_{\odot}$, approximately satisfying the linear relationship $\Omega_{\rm crit}/\Omega_{\star} = 0.64+0.13\left(M_{\star}/M_{\odot}-0.3\right)$ for $0.3 \le M_{\star}/M_{\odot} \le 1.5$, while the maximum stellar radius is a decreasing function of mass within this same range. However, beyond $\sim 1 M_{\odot}$, there is effectively no variation in $\omega_{\rm crit}$ or $\xi_{\star, \rm crit}$ with the mass of the star or the age, with $\omega_{\rm crit} \simeq 0.8$ and $\xi_{\rm \star, crit} \simeq 1.3$. We return to a discussion of this finding and a comparison to the Roche model in Section \ref{sec:universality}. 

\begin{figure*}
\includegraphics[width=0.36\textwidth]{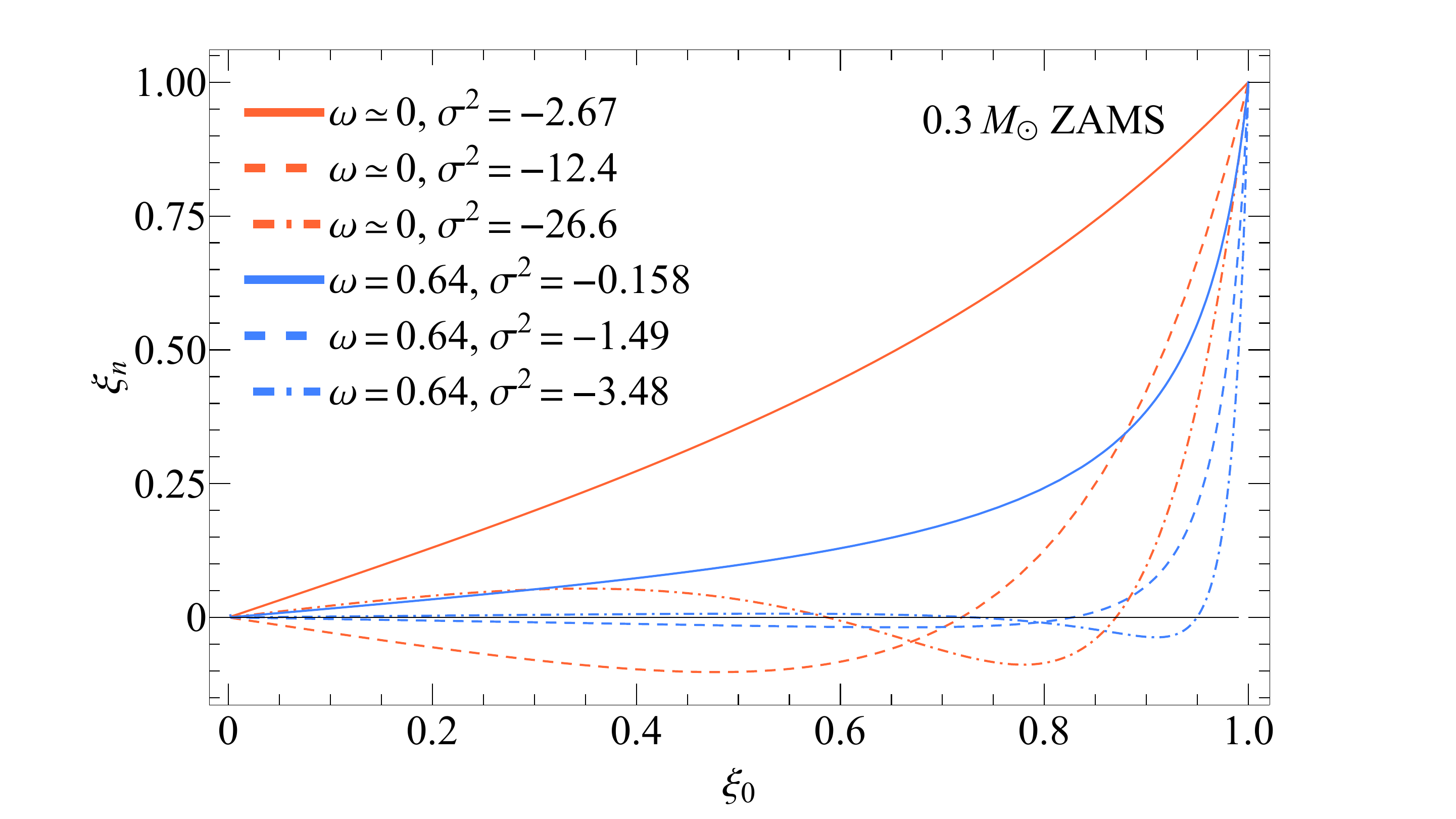}
\hspace{-.2in}
\includegraphics[width=0.36\textwidth]{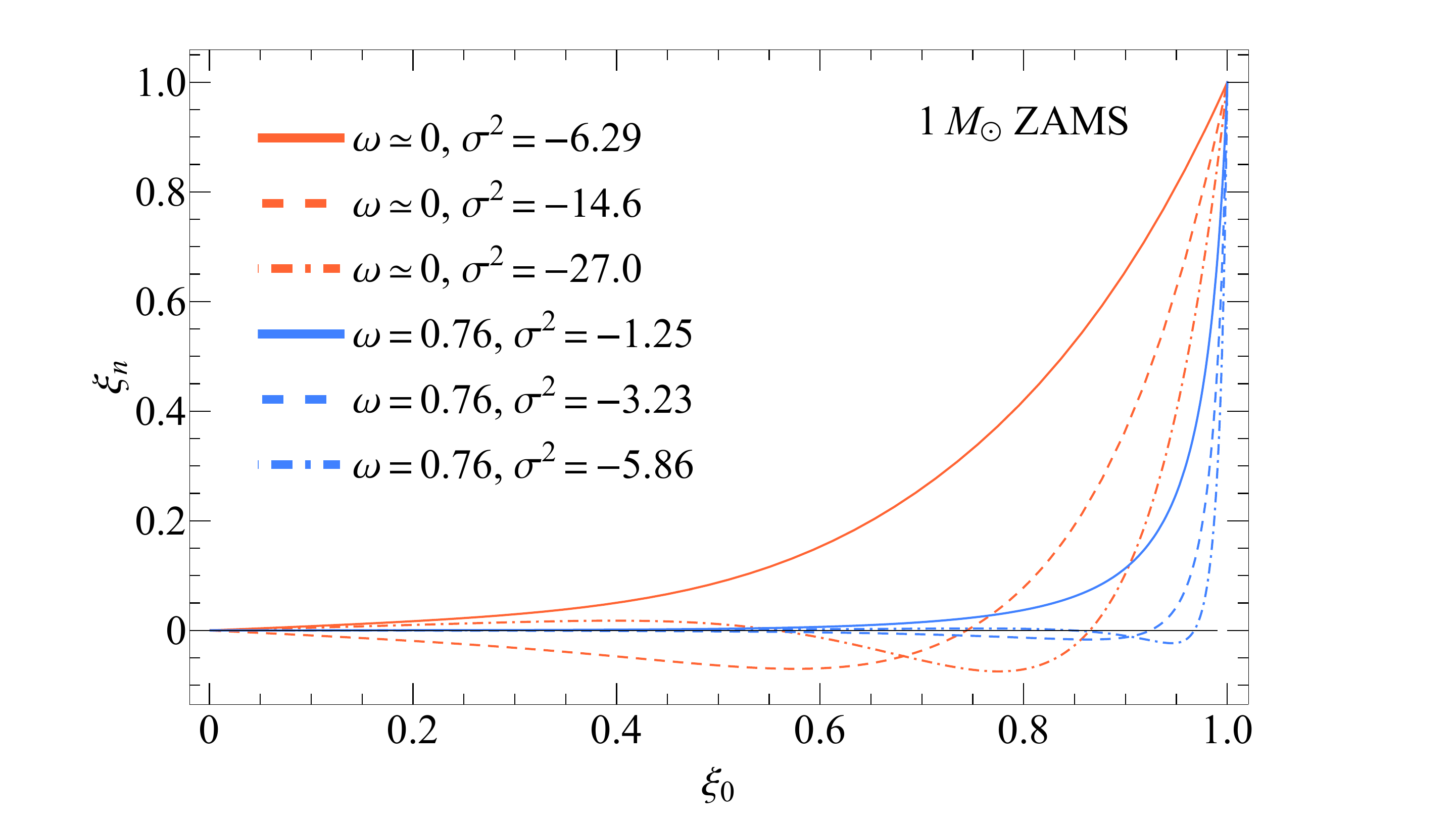}
\hspace{-.2in}
\includegraphics[width=0.36\textwidth]{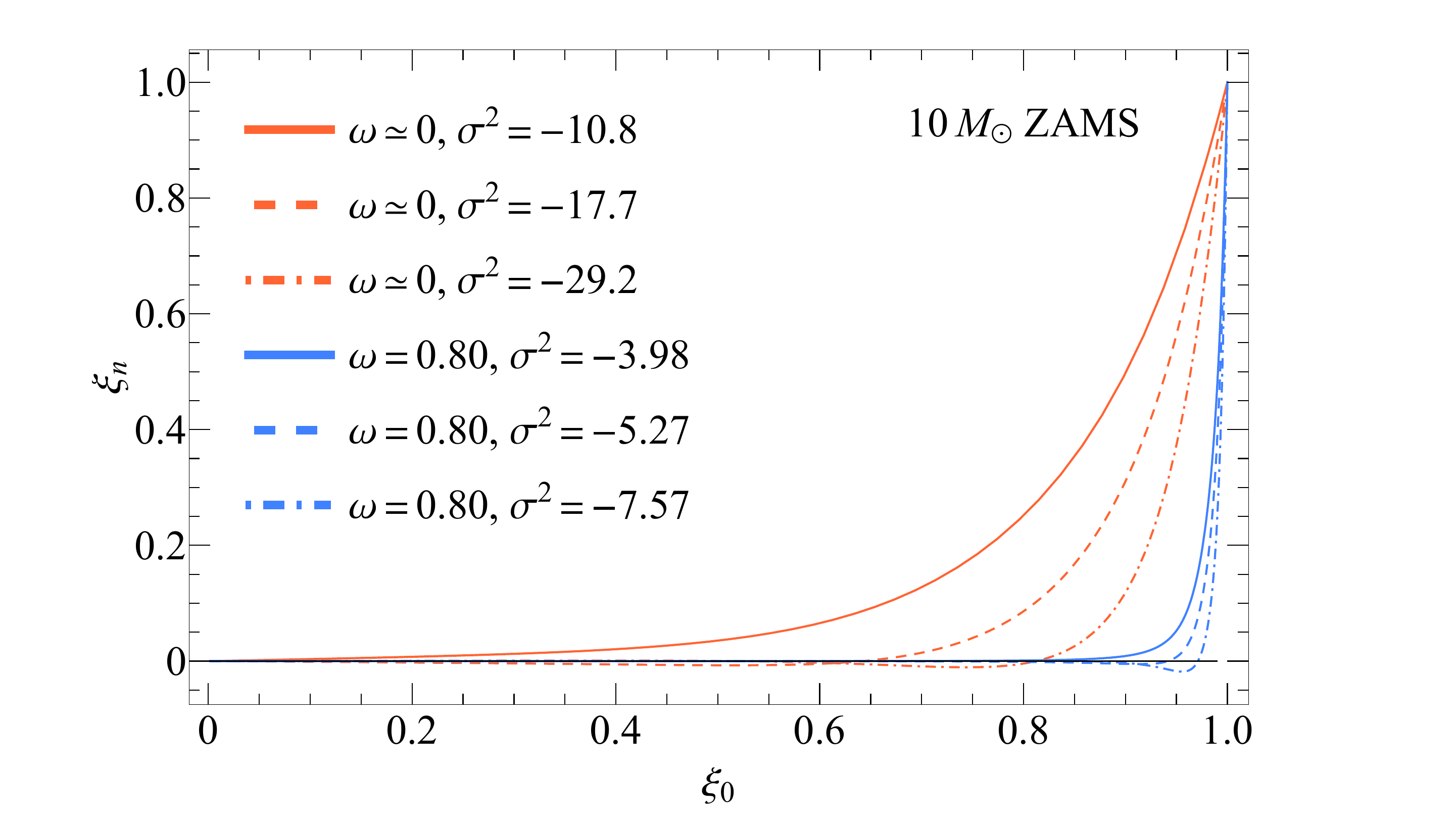}
\includegraphics[width=0.36\textwidth]{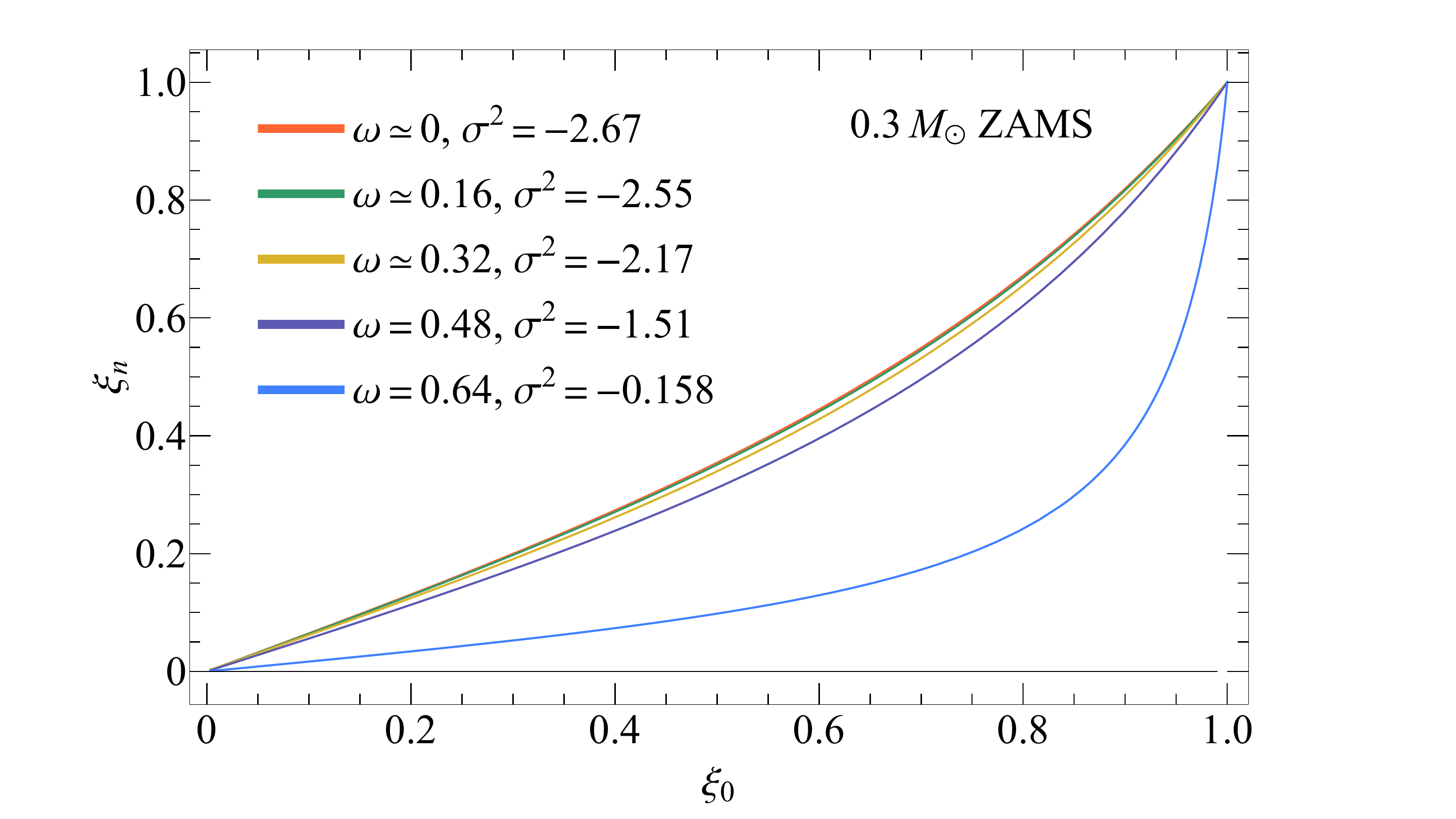}
\hspace{-.2in}
\includegraphics[width=0.36\textwidth]{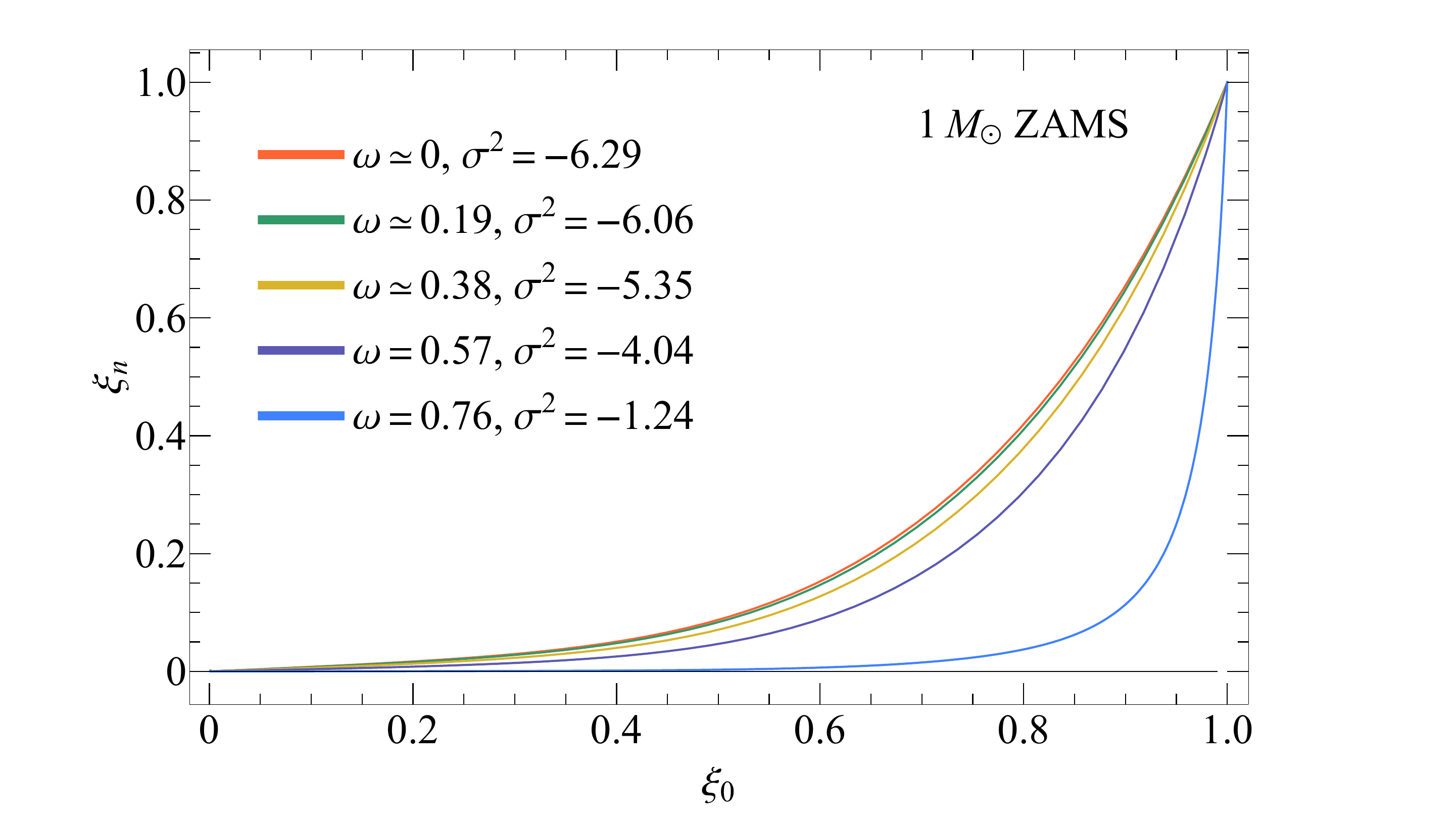}
\hspace{-.2in}
\includegraphics[width=0.36\textwidth]{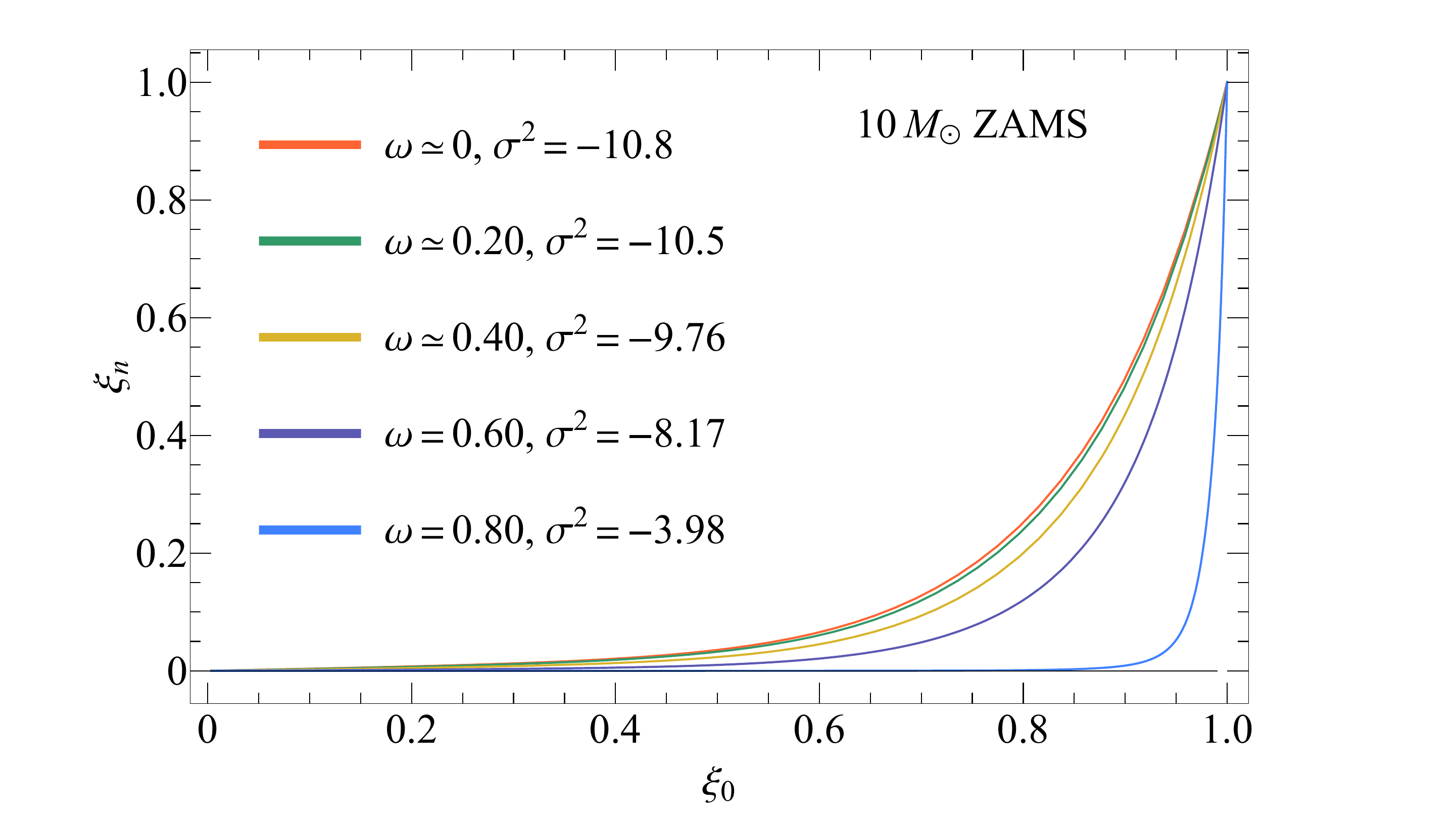}
\includegraphics[width=0.36\textwidth]{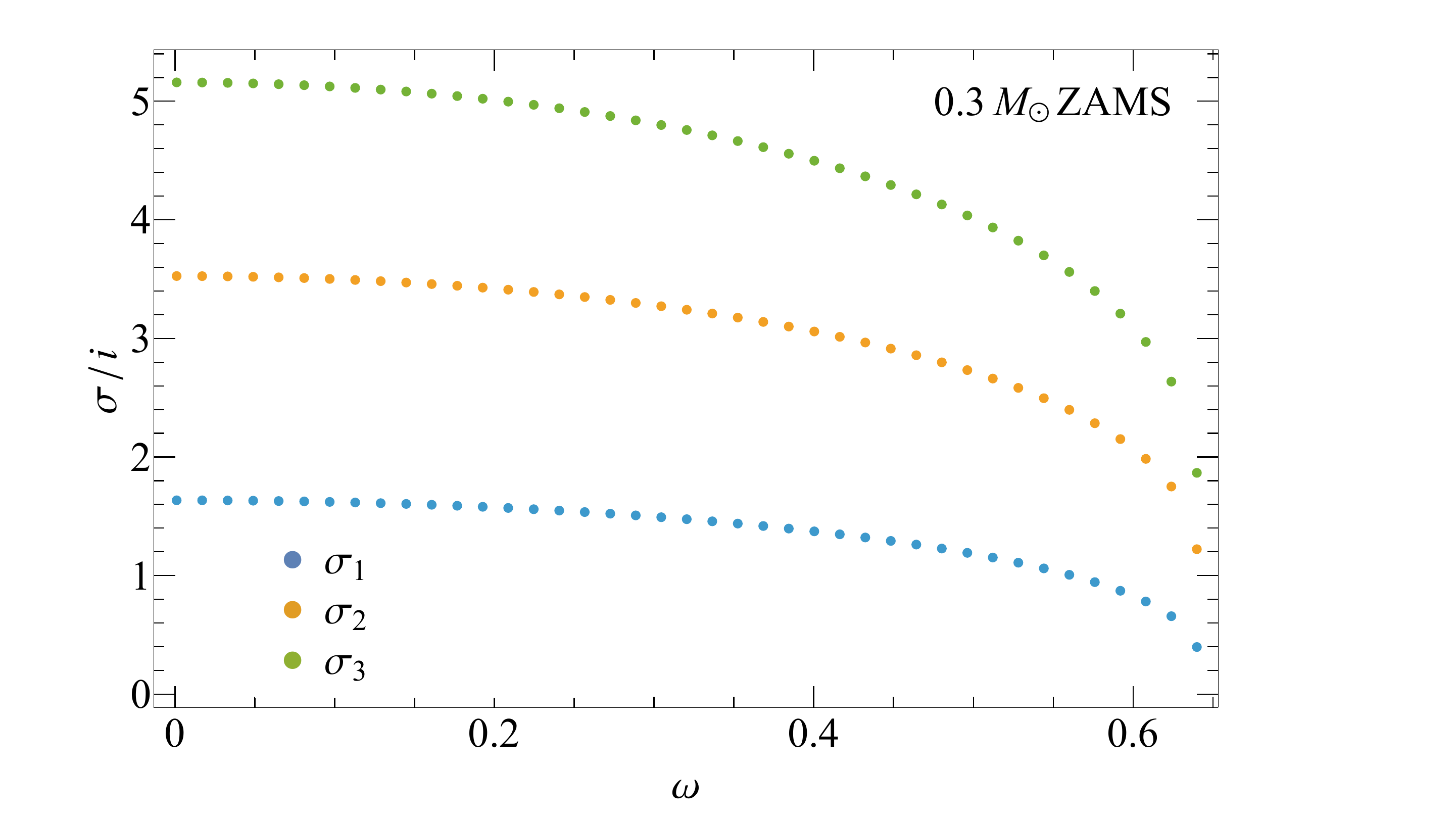}
\hspace{-.2in}
\includegraphics[width=0.36\textwidth]{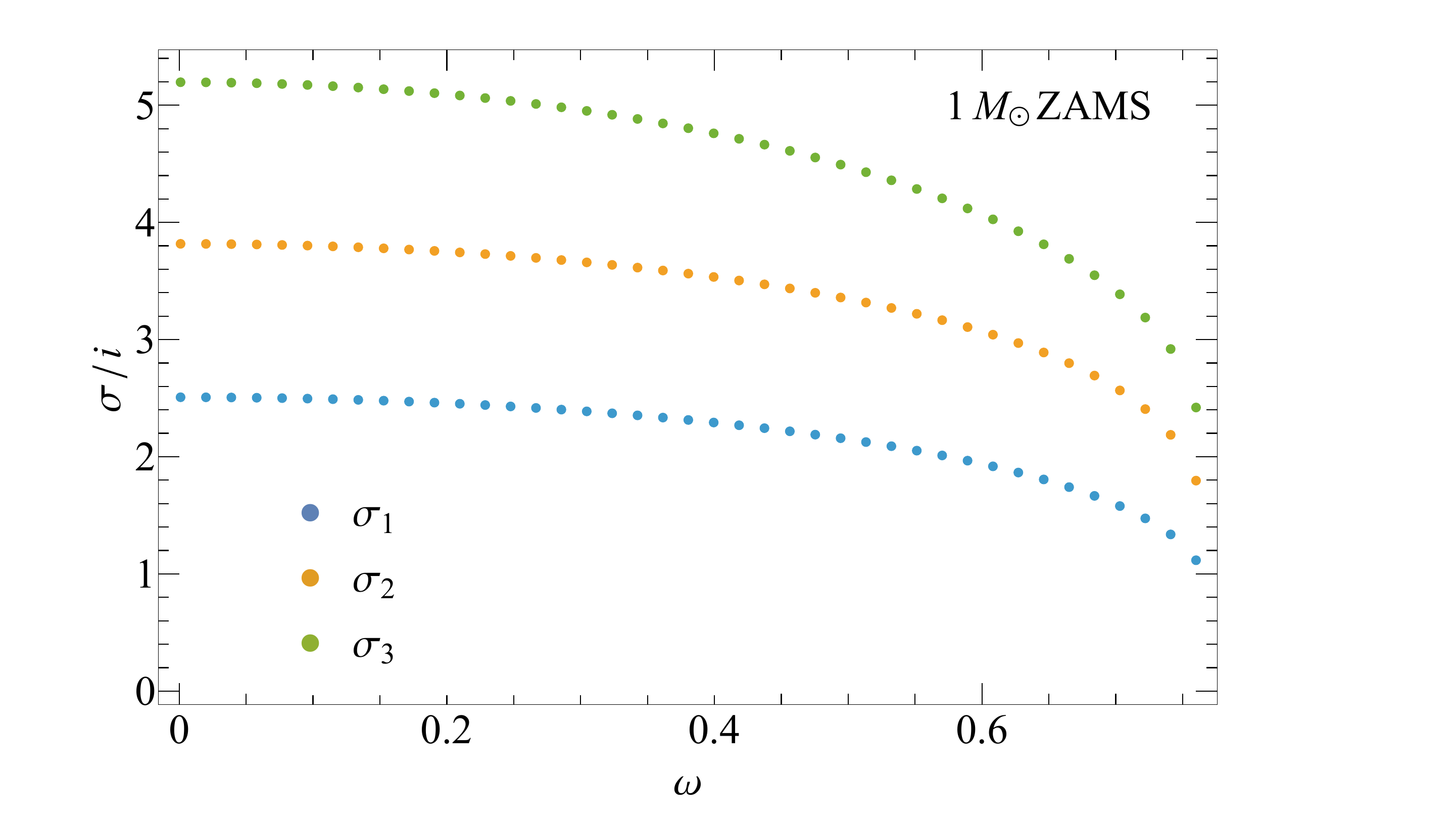}
\hspace{-.2in}
\includegraphics[width=0.36\textwidth]{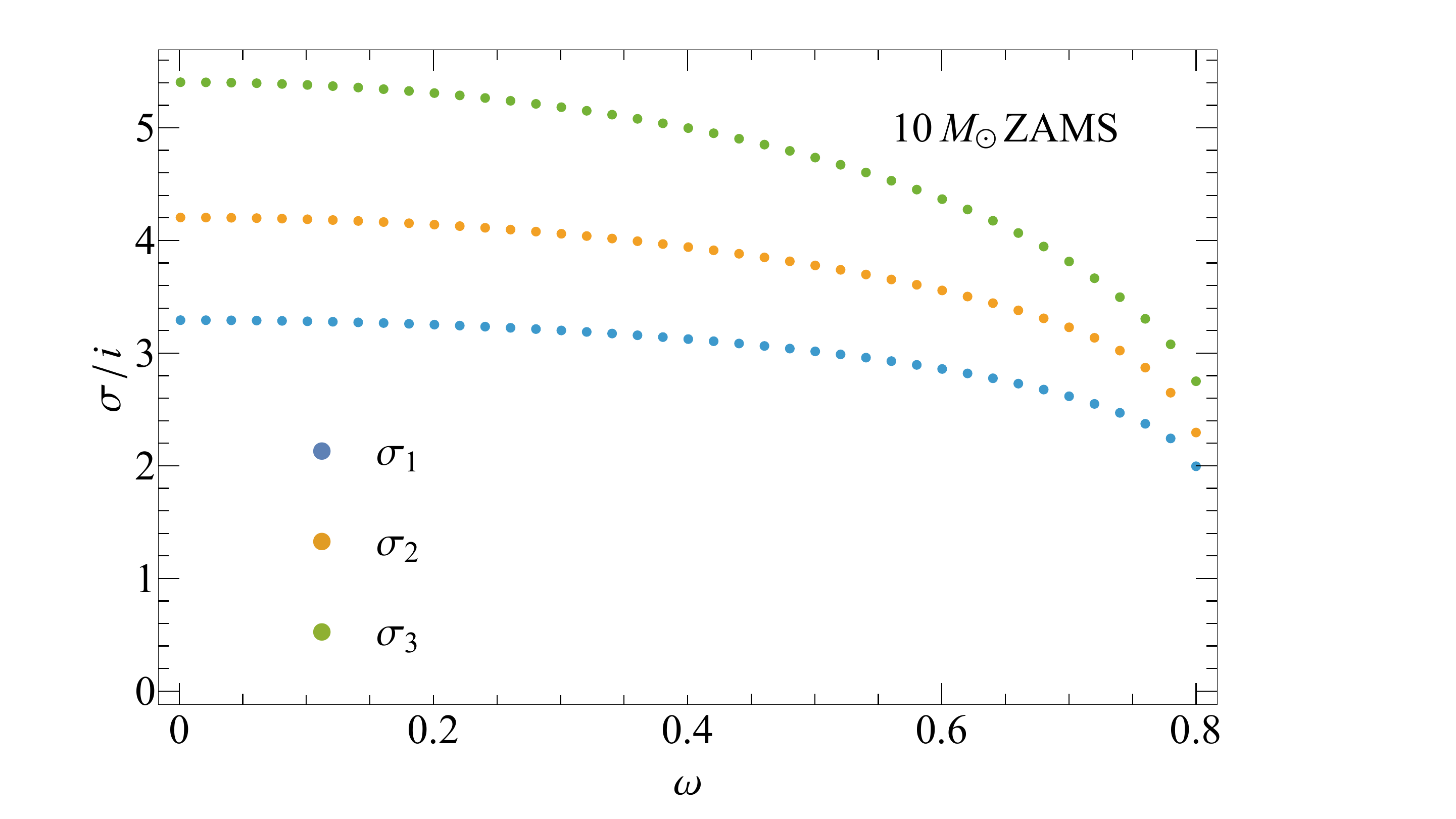}
    \caption{Top: the first three eigenmodes for the $0.3 M_{\odot}$ star (left), $1 M_{\odot}$ star (middle), and $10 M_{\odot}$ star (right), all at zero-age main sequence, and a rotation rate of $\omega \simeq 0$ (orange curves) and $\omega \simeq \omega_{\rm crit}$ for each star (blue curves). Rotation decreases the mode frequency and places more mode power near the stellar surface compared to the non-rotating state, and in a way that is not simply related to the increased stellar radius, i.e., normalizing the horizontal axis by the expanded stellar radius does not completely remove the enhanced power near the stellar surface, and multiplying the rotating-star eigenvalues by $\xi_{\star}^{3/2}$ does not bring them into agreement with the non-rotating eigenvalues. Middle: the lowest-order mode for the star indicated in each panel and the rotation rates indicated in the legend, showing (as implied by the top-row plots) that the modes become increasingly compressed near the stellar surface as the rotation rate increases. Bottom: the first three mode frequencies as a function of rotation for the same three stars as the top and middle rows. As the rotation rate increases, each mode decreases approximately quadratically with the rotation rate.}
    \label{fig:sph-modes}
\end{figure*}

The top row of Figure \ref{fig:sph-modes} shows the first three spherically symmetric eigenmodes (i.e., the solutions to Equation \ref{perteqs}) for a $0.3 M_{\odot}$ star (left), a $1 M_{\odot}$ star (middle), and a $10 M_{\odot}$ star (right), all at ZAMS. The orange curves correspond to the non-rotating star and the blue curves to the one that is rotating near $\omega_{\rm crit}$; the eigenfrequencies appropriate to the eigenfunctions are provided in the legends. As the rotation rate of the star increases, the eigenfrequency declines and the eigenmode power is increasingly concentrated near the stellar surface. This behavior might be expected from the fact that the stellar surface expands as the rotation rate increases, and one could argue that the mode frequency and its spatial dependence should be measured with respect to the Eulerian radius (i.e., the stellar radius that has increased in response to the centrifugal barrier) rather than the original stellar radius. However, if this were the sole effect, the square of the frequency of the lowest-order mode for the $\omega = 0.76$, $1 M_{\odot}$ star would be given by $\simeq -6.29/1.3^3 \simeq -2.86$, where we used the fact that $\xi_{\star} \simeq 1.3$ near the critical rotation rate (see the right panel of Figure \ref{fig:mesa-M-vs-Omegacrit}), which is clearly larger in magnitude than the true value of $-1.25$. Thus, the enhanced power of the modes near the stellar surface and the longer oscillation timescale is not simply a reflection of the rotation-induced, increased stellar radius. 

The middle row of Figure \ref{fig:sph-modes} illustrates, for the same three stars, the lowest-order mode for the frequencies in the legend, going from the irrotational star to the one near maximum rotation. The bottom row shows the first three mode frequencies over a finely sampled range in $\omega$. Each of these rows more directly demonstrates the behavior and the trends of the top row, namely that the power becomes increasingly concentrated near the stellar surface and the eigenfrequency declines substantially as the rotation rate increases.

\subsection{Dependence on the adiabatic index}
\label{sec:adindex}
Stars with masses $\le 20 M_{\odot}$ are heavily gas-pressure dominated, justifying the $\Gamma = 5/3$ assumption used in the previous subsection. Nonetheless, the dependence on $\Gamma$ appearing in the equation that is solved for the spherically symmetric state, Equation \eqref{xieqeq}, is highly nonlinear, implying that relatively small changes in the adiabatic index could nontrivially modify the maximum rotation rate of the star. Since radiation pressure becomes increasingly important -- and the effective adiabatic index correspondingly reduced -- as the stellar mass increases, there could be a non-negligible trend in the maximum rotation rate as a function of stellar mass that is not reflected in Figure \ref{fig:mesa-M-vs-Omegacrit}. 

Since the ASUM assumes that the gas is described by a single adiabatic index, a multi-species approach to understanding the importance of radiation pressure (i.e., treating the contribution of each separately under the assumption of local thermodynamic equilibrium) would require revisiting the underlying assumptions of the model and generalizing it appropriately. This option is outside of the scope of the present investigation, not least because the {\sc mesa} stellar models are considerably more detailed in their treatment of the thermodynamics anyway (more detailed than just assuming a single-species ideal gas and radiation), and also because we are only interested in the general influence of the adiabatic index on the nature of the solutions. We therefore opt to simply characterize the effective $\Gamma$ via the Eddington standard model, for which the (globally constant) ratio of radiation to gas pressure in the star, $y \equiv p_{\rm rad}/p_{\rm gas}$, and the adiabatic index, $\Gamma$, satisfy (e.g., \citealt{hansen04})
\begin{equation}
\begin{split}
    &y\left(1+y\right)^3 = 0.002996\left(0.62\right)^4\left(\frac{M_{\star}}{M_{\odot}}\right)^4, \\
    &\Gamma_{\rm Edd} = \frac{5+40y+32y^2}{3+27y+24y^2}, 
    \end{split} \label{GammaEdd}
\end{equation}
where we adopted a mean molecular weight of $0.62$. This model is clearly physically inapplicable to low-mass stars that are largely convective throughout their interiors, but such stars have $y \ll 1$ and hence $\Gamma \simeq 5/3$, such that the model is practically applicable to every star we are considering (but also obviously practically indistinguishable from the model in the previous subsection that let $\Gamma = 5/3$ for the low-mass stars). 

\begin{figure}
    \advance\leftskip-0.5cm
    \includegraphics[width=0.54\textwidth]{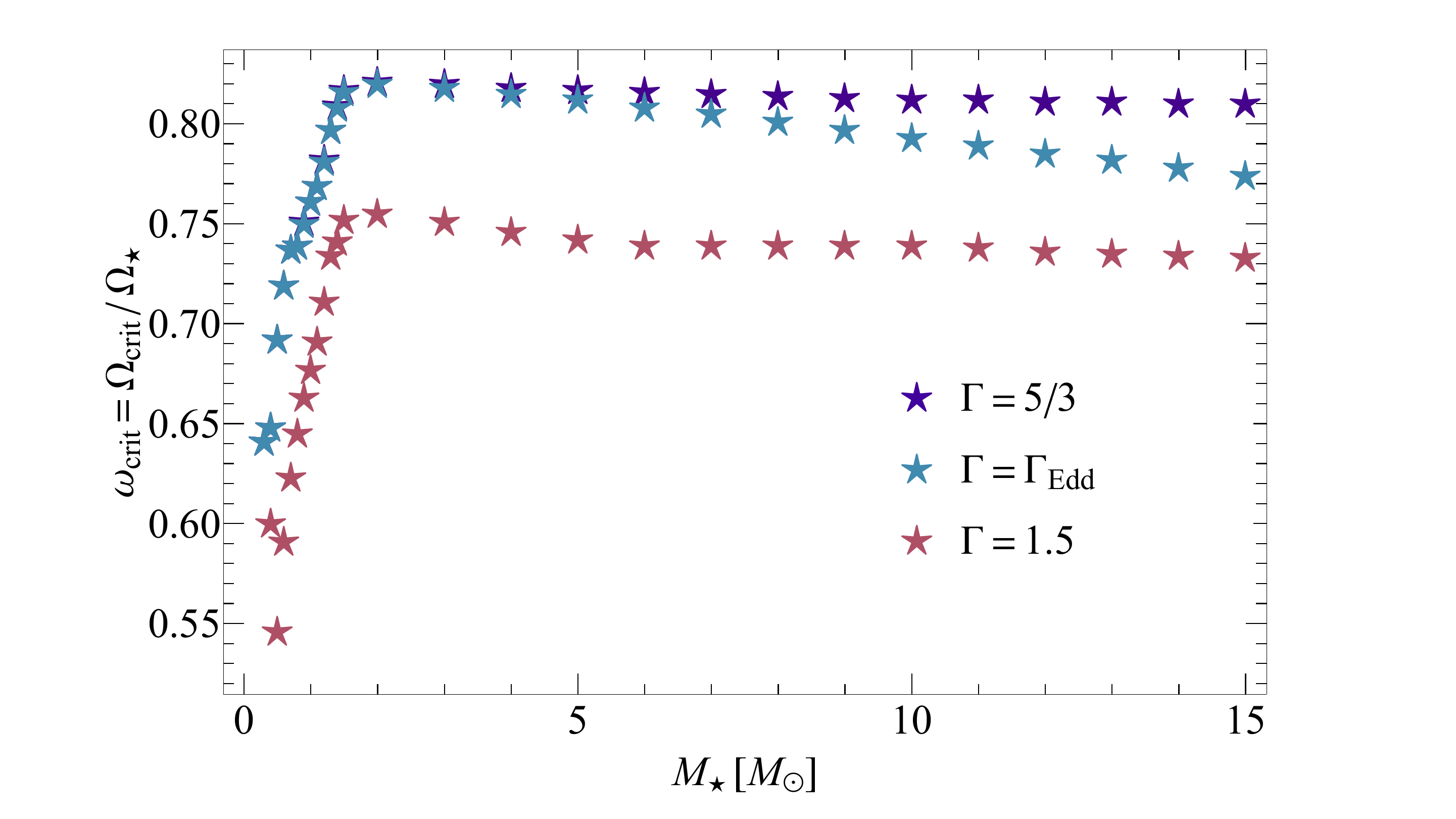} 
   \caption{The maximum angular velocity for ZAMS stars with $\Gamma =5/3$ (which are the same points as the dark-blue stars in Figure \ref{fig:mesa-M-vs-Omegacrit}), $\Gamma_{\rm Edd}$, and $\Gamma = 1.55$; the latter is not particularly physically relevant and serves only to highlight the dependence on $\Gamma$ when $\Gamma$ is a fixed value other than $5/3$.} 
   \label{fig:omegacr_gammaEdd}
\end{figure}

Figure \ref{fig:omegacr_gammaEdd} shows $\Omega_{\rm crit}/\Omega_{\star}$ as a function of stellar mass for the ZAMS stars (we focus only on the ZAMS stars; the gradient of the molecular weight for more highly evolved stars makes the Eddington standard model more questionable than it already is for the ZAMS stars) for the adiabatic indices in the legend; solutions with $\Gamma = 1.55$ are only shown to highlight the functional dependence of $\Omega_{\rm crit}$ on $\Gamma$ when $\Gamma$ is a constant other than $5/3$. Not surprisingly, the solutions with $\Gamma = 5/3$ and $\Gamma_{\rm Edd}$ are indistinguishable for low-mass stars, but differences are noticeable and at the $\sim 5\%$ level for $M_{\star} \gtrsim 10M_{\odot}$ and when $\Gamma_{\rm Edd} \simeq 1.6$. Nonetheless, this figure demonstrates that -- at least for massive stars in the range $2 M_{\odot} \le M_{\star} \le 15 M_{\odot}$ -- the maximum rotational velocity of the star is simply $\Omega_{\rm crit} \simeq \left(0.80\pm 0.02\right) \Omega_{\star}$.

\subsection{Non-uniform rotation}
\label{sec:non-uniform}
The spherically symmetric model assumes that a star is torqued to some uniform angular velocity while maintaining Lagrangian entropy (and mass) conservation, which is sufficient to derive the equilibrium state of the (uniformly) rotating star. With the aspherical perturbations considered in the next section, this solution therefore addresses the simple question of: given some non-rotating initial stellar profile, what is the equilibrium solution that describes the uniformly rotating counterpart, provided that the gas conserves entropy in a Lagrangian sense when transitioning to that new equilibrium? It similarly addresses the maximum rotation rate that such a star can have.

Aside from being perhaps the simplest model that probes the response of a star to imposed rotation, it has physical relevance when there are processes at play in a stellar interior that can readily (i.e., on timescales much shorter than the thermal diffusion time) transport angular momentum throughout the star. Such processes could be magnetic or related to convective motions in the star, and there is strong observational evidence to suggest that many stars are solid-body rotators (see the references in the Introduction \ref{sec:intro}). 

On the other hand, one could imagine an alternative limit in which there is no presumed and strong viscous coupling inherent in the gas, and the fluid elements instead retain their specific angular momentum upon being given some \emph{initial} angular velocity, $\Omega_0$. In this case one would expect differential rotation to develop in the star, as fluid elements near the surface are more strongly displaced by the rotation and therefore -- from angular momentum conservation -- must decline in their angular velocities. In the absence of any viscous processes, this angular velocity profile, with $\partial\Omega/\partial r < 0$, would persist indefinitely. 

While it is not our primary focus, one can straightforwardly investigate the development of differential rotation within the ASUM by replacing the assumption of uniform angular velocity with the conservation of angular momentum. Specifically, the $\phi$-momentum equation in this limit (i.e., maintaining azimuthal symmetry and without viscosity) simply reduces to
\begin{equation}
    \frac{\partial}{\partial t}\left[\Omega r^2\sin^2\theta\right] = 0,
\end{equation}
i.e., specific angular momentum is conserved in a Lagrangian sense, and using the initial condition that the star is torqued to $\Omega_0$ at $t = 0$ gives
\begin{equation}
    \Omega r^2 \sin^2\theta = \Omega_0 r_0^2\sin^2\theta_0.
\end{equation}
Still treating the angular distortion of the star as small, such that $\theta \simeq \theta_0$ to leading order in $\Omega_0$, and using this relationship alongside entropy and mass conservation in the radial momentum equation yields the following for the equilibrium spherically symmetric state:
\begin{multline}
  \hspace{-.2in}  -\frac{2}{3}\omega_0^2\left(\frac{\xi_{\rm eq}}{\xi_0}\right)^{-4}\xi_{\rm eq}+\left(\frac{\xi_{\rm eq}}{\xi_0}\right)^2\bigg(-\frac{m_0}{\xi_0^2}\left(\frac{\partial\xi_{\rm eq}}{\partial \xi_0}\right)^{-\Gamma}\left(\frac{\xi_{\rm eq}}{\xi_0}\right)^{-2\Gamma} \\ 
    +\frac{h_0}{g_0}\frac{\partial}{\partial \xi_0}\left[\left(\frac{\partial\xi_{\rm eq}}{\partial \xi_0}\right)^{-\Gamma}\left(\frac{\xi_{\rm eq}}{\xi_0}\right)^{-2\Gamma}\right]\bigg) = -\frac{m_0}{\xi_{\rm eq}^2}, \label{xieqeq2}
\end{multline}
which is identical to that obtained for uniform rotation, except for the factor of $\left(\xi_{\rm eq}/\xi_0\right)^{-4}$ in the first term and that $\omega_0 = \Omega_0/\Omega_{\star}$ is the initial angular velocity imparted to the star (i.e., it is no longer the angular velocity of every fluid element at any given time). 

Nevertheless, there are profound differences for the equilibrium solution that are introduced from this single modification, the most important of which is that equating the centrifugal and self-gravitational forces at the stellar surface yields a minimum surface displacement -- from requiring that self-gravity be larger in magnitude than the centrifugal barrier -- that \emph{increases} with increasing $\omega_0$, rather than the decreasing one obtained for uniform rotation (the black-dotted curve in Figure \ref{fig:mesa-R-vs-Omega}). Since we require $\xi_{\rm eq}(\xi_0 = 1) = \xi_{\star} > 1$, this minimum displacement provides a \emph{lower bound} on $\xi_{\star}$ for a given $\omega_0$, rather than an upper bound. This behavior suggests that differential rotation strongly stabilizes the star, allowing equilibrium states to be achieved for larger values of $\omega_0$ than were able to be attained when $\omega$ was the uniform angular velocity.

\begin{figure}
\hspace{-.15in}\includegraphics[width=0.55\textwidth]{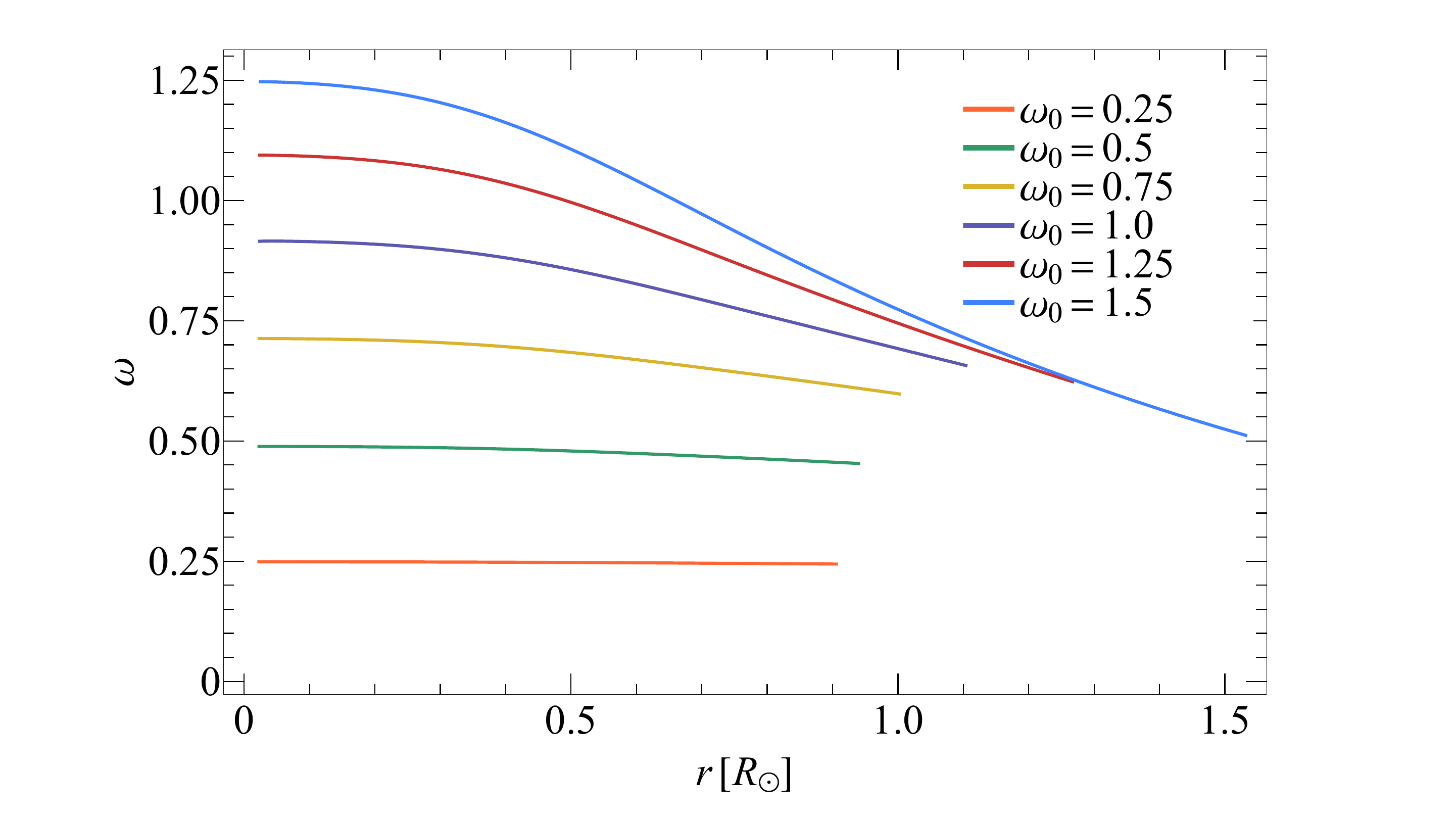}
\caption{The angular velocity profile as a function of Eulerian radius for the initial angular velocities in the legend. For small $\omega_0$ the profile remains roughly uniform at $\omega_0$, but strong differential shear develops in the outer layers of the star as $\omega_0$ increases.}
\label{fig:omega-diff}
\end{figure}

As a concrete example of this stabilizing influence, Figure \ref{fig:omega-diff} shows $\omega(r)$ for the $1 M_{\odot}$, ZAMS star for the initial rotation rates in the legend. For $\omega_0 \lesssim 0.75$, the angular velocity is approximately uniform and equal to the initial value. However, for larger values of $\omega_0$ -- specifically those that are larger than the maximum-attainable uniform angular velocity, $\omega_{\rm crit} \simeq 0.76$ for this star -- the radially averaged equilibrium angular velocity is significantly smaller than the initial one, and there is substantial shear near the stellar surface. It is also clear that while the central rotation rate can exceed $\omega_{\rm crit}$, the surface rotation rate does not, and it reaches a relative maximum around $\omega_0 = 1$ before declining for larger $\omega_0$. 

Our main focus is not on these solutions that possess differential rotation, because even though they can be generated for larger values of $\omega_0$ than those for which $\omega$ is the uniform rotational velocity, they are likely not realized due to the order-unity corrections that arise from the aspherical distortion of the star (considered in the next section). They are also inherently tied to contrived initial conditions: the rotation rate $\omega_0$ is strictly interpreted as the initial uniform velocity imparted to the star, and there is no reason to suspect these initial conditions to be actualized in realistic astrophysical contexts (but see Section \ref{sec:repeating-TDEs} below). On the other hand, the equilibrium solutions described in Section \ref{sec:spherical} and for time-steady uniform rotation are more general, and do not rely on the means by which the uniform velocity was achieved. We return to a discussion of this point, as well as the impact of differential rotation in the context of Be and rapidly rotating stars generally, in Sections \ref{sec:universality} and \ref{sec:Be-stars} below.

\section{Aspherical corrections}
\label{sec:perturbations}
The results of the preceding section demonstrate that the spherically symmetric response of the star to being adiabatically torqued to a uniform angular velocity, $\Omega$, can be written in a way that does not explicitly rely on the smallness of $\Omega$. The same is not true of the terms that encode its angular distortion, because the $\theta$-momentum equation is only ``ignorable'' to order $\Omega^2$. The aspherical corrections to the stellar structure can therefore only be derived self-consistently by keeping leading-order terms in the rotation rate of the star, and hence the approach to analyzing these corrections is standard linear perturbation theory about the non-rotating initial state. That is, we write for $r_1$ and $\theta_1$ appearing in Equation \eqref{pertsdef}
\begin{equation}
\begin{split}
    r_1(r_0,\theta_0,t) &= \omega^2R_{\star}f_{\rm r}(\xi_0,\tau)\left(1-3\cos^2\theta_0\right), \\ \theta_1(r_0,\theta_0,t) &= \omega^2f_{\perp}(\xi_0,\tau)\frac{\partial}{\partial \theta_0}\left(1-3\cos^2\theta_0\right).
\end{split}
\end{equation}
We similarly write the perturbation to the gravitational potential as
\begin{equation}
    \Phi_1(r_0,\theta_0,t) =\omega^2 \frac{GM_{\star}}{R_{\star}}j_1(\xi_0,\tau)\left(1-3\cos^2\theta_0\right).
\end{equation}
Inserting these definitions into the momentum equations (Equations \ref{eq:momentum1} and \ref{eq:momentum2}) and the Poisson equation \eqref{eq:poisson} and keeping only leading-order terms in $\omega^2$ -- including the spherically symmetric state, which simply reduces to $\xi_{\rm eq} = \xi_0$ in this limit -- yields three linearized equations for $f_{\rm r}$, $f_{\perp}$, and $j_1$. Upon taking their Laplace transform, they become
\begin{multline}
    \sigma^2\left(\tilde{f}_{\rm r}-\frac{\partial}{\partial\xi_0}\left[\xi_0^2 \tilde{f}_{\perp}\right]\right) \\ 
    +\frac{h_0}{g_0}\left(\frac{1}{\xi_0^2}\frac{\partial}{\partial \xi_0}\left[\xi_0^2 \tilde{f}_{\rm r}\right]-6 \tilde{f}_{\perp}\right)\frac{\partial}{\partial \xi_0}\ln\left(\frac{h_0}{g_0^{\Gamma}}\right) = 0, \label{pert1}
\end{multline}
\begin{multline}
    \sigma^2\xi_0^2 \tilde{f}_{\perp}+\frac{\Gamma h_0}{g_0}\left(-\frac{1}{\xi_0^2}\frac{\partial}{\partial \xi_0}\left[\xi_0^2 \tilde{f}_{\rm r}\right]+6 \tilde{f}_{\perp}\right) \\ 
    +\frac{dj_0}{d\xi_0}\tilde{f}_{\rm r}+\Delta \tilde{j}_1 = \frac{1}{\sigma}\frac{\xi_0^2}{6}, \label{pert2}
\end{multline}
\begin{equation}
\begin{split}
    &\frac{1}{\xi_0^2}\frac{\partial}{\partial \xi_0}\left[\xi_0^2\frac{\partial\Delta \tilde{j}_1}{\partial \xi_0}\right]-\frac{6}{\xi_0^2}\Delta \tilde{j}_1 \\
    &\quad \quad =\left(-\frac{1}{\xi_0^2}\frac{\partial}{\partial \xi_0}\left[\xi_0^2 g_0 \tilde{f}_{\rm r}\right]+6 g_0 \tilde{f}_{\perp}\right) \\ 
   & \quad \quad =\Delta \tilde{g}_1. \label{pert3}
\end{split}
\end{equation}
Here we introduced the Eulerian perturbation to the gravitational potential and the density, $\Delta \tilde{j}_1$ and $\Delta \tilde{g}_1$ respectively, which satisfy
\begin{equation}
    \Delta \tilde{j}_1 = \tilde{j}_1-\frac{\partial j_0}{\partial \xi_0}\tilde{f}_{\rm r}, \,\,\, \Delta \tilde{g}_1 = \tilde{g}_1-\tilde{f}_{\rm r}\frac{dg_0}{d\xi_0},
\end{equation}
where $j_0$ is defined in terms of the gravitational potential of the non-rotating star via 
\begin{equation}
    \Phi_0(\xi_0) = \frac{GM_{\star}}{R_{\star}}j_0(\xi_0),
\end{equation}
while $\tilde{g}_1$ is the Lagrangian density perturbation and is given by the second term in parentheses in Equation \eqref{eq:density} (relative to $\omega^2$), i.e., 
\begin{equation}
\tilde{g}_1 = g_0\left(-\frac{1}{\xi_0^2}\frac{\partial}{\partial \xi_0}\left[\xi_0^2 \tilde{f}_{\rm r}\right]+6\tilde{f}_{\perp}\right).   
\end{equation}

We emphasize that the term on the right-hand side of Equation \eqref{pert2} only arises self-consistently from our usage of the Laplace transform alongside the initial conditions: because we are assuming that the star is torqued to $\Omega$ at $\tau = 0$, the centrifugal term contains an implicit time dependence in the form of a Heaviside step function, which introduces the factor of $1/\sigma$ upon being Laplace transformed. This term establishes a non-zero equilibrium state (i.e., a non-zero aspherical distortion about which the star oscillates, analogously to the spherically symmetric state) that we can calculate. Specifically, we define $\hat{f}_{\rm r}\equiv \sigma \tilde{f}_{\rm r}$, $\hat{f}_{\perp} \equiv \sigma\tilde{f}_{\perp}$, and $\Delta\hat{j}_1 \equiv \sigma\Delta\tilde{j}_1$, which removes the $\sigma$ dependence from the right-hand side of Equation \eqref{pert2}. These functions satisfy the boundary conditions
\begin{equation}
\begin{split}
   & \hat{f}_{\rm r}(1) = \hat{f}_1, \\
   &\Delta\hat{j}(1) = J_1, \\
   &\frac{d\Delta\hat{j}}{d\xi_0}\bigg{|}_{\xi_0 = 1} = -3J_1, \\
   & \hat{f}_{\perp}(1) = \frac{1}{\sigma^2}\left(\frac{1}{6}-J_1-\frac{dj_0}{d\xi_0}\bigg{|}_{\xi_0 = 1}\hat{f}_1\right), \label{surfbcs}
\end{split}
\end{equation}
where $J_1$ is the Eulerian perturbation to the gravitational field at the stellar surface. The third of these conditions comes from the fact that the Eulerian gravitational potential is a vacuum solution to Poisson's equation outside of the star (which is apparent from Equation \ref{pert3}), such that $\Delta \hat{j}_1 \propto \xi_0^{-3}$ for $\xi_0 > 1$, while the fourth comes from Equation \eqref{pert2} after setting the gas sound speed (squared, $\Gamma h_0/g_0$) to zero at the stellar surface, similarly to the spherically symmetric response of the star (see the discussion around Equation \ref{spheqbc} in Section \ref{sec:spherical}). We then expand the solutions about the eigenmodes, $f_{\rm r, n}$, $f_{\perp, \rm n}$, and $\Delta j_{\rm n}$, which are simple poles in the complex plane and therefore satisfy the homogeneous versions of Equations \eqref{pert1} -- \eqref{pert3} (i.e., the right-hand side of Equation \ref{pert2} is zero and the boundary condition on $\hat{f}_{\perp}$ does not have the factor of $1/6$); we further impose the boundary condition that $f_{\rm r, n}(1) = 1$, which is the usual definition that sets their normalization (e.g., \citealt{hansen04}). In the vicinity of the eigenvalues it follows that
\begin{equation}
    \hat{f}_{\rm r} = \sum_{n}\frac{C_{\rm n}f_{\rm r, n}(\xi_0)}{\sigma-\sigma_{\rm n}}, \label{fhateq}
\end{equation}
where the $\sigma_{\rm n}$ are the eigenvalues (i.e., the poles) and the $C_{\rm n}$ are numerical coefficients, and hence
\begin{equation}
    \tilde{f}_{\rm r} = \sum_{n}\frac{C_{\rm n}f_{\rm r, n}(\xi_0)}{\sigma\left(\sigma-\sigma_{\rm n}\right)}. \label{ftildegen}
\end{equation}

The equilibrium state is obtained via the inverse Laplace transform of Equation \eqref{ftildegen} evaluated at the pole $\sigma = 0$. We can compute the eigenvalues, eigenfunctions, and coefficients to determine the Lagrangian displacement. Stars that are not pure polytropes with $h_0 \propto g_0^{\Gamma}$ (which is a good approximation for fully convective stars, hence the agreement between the solid-orange and dashed-orange curves in Figure \ref{fig:mesa-R-vs-Omega}; see also Figure \ref{fig:freq} below) possess infinitely many modes in the limit that $\sigma \rightarrow 0$, known as g-modes. For this reason, one cannot simply insert $\sigma \equiv 0$ into the eigenmode equations and recover the equilibrium solution for the Lagrangian displacement. 

On the other hand, it must be possible to construct the Eulerian equilibria for the density, pressure, and gravitational potential without reference to the entropy or mass continuity equations, as the latter are trivially satisfied in an Eulerian sense. Thus, an alternative approach to calculating these quantities involves solving the Eulerian momentum equations and Poisson equation with $\partial/\partial t = 0$; doing so yields 
\begin{equation}
    \Delta g_{1, \rm eq} = -\frac{1}{m_0(\xi_0)}\xi_0^2\frac{dg_0}{d\xi_0}\left(\frac{1}{6}\xi_0^2-\Delta j_{1, \rm eq}\right). \label{Deltarho1}
\end{equation}
Inserting this expression into the Eulerian Poisson equation (still given by Equation \ref{eq:poisson} but non-Laplace-transformed) then gives the following for the perturbation to the Eulerian gravitational potential:
\begin{multline}
    \frac{1}{\xi_0^2}\frac{\partial}{\partial \xi_0}\left[\xi_0^2\frac{\partial\Delta j_{\rm 1, eq}}{\partial \xi_0}\right]-\frac{6}{\xi_0^2}\Delta j_{\rm 1, eq} \\
    = -\frac{\xi_0^2}{m_0}\frac{d g_0}{d \xi_0}\left(\frac{1}{6}\xi_0^2-\Delta j_{\rm 1, eq}\right). \label{Deltajeq}
\end{multline}
Integrating this equation determines the Eulerian perturbation to the gravitational potential for a given stellar mass and density profile. Doing so from the inside out -- i.e., demanding that $\Delta j_{\rm 1, eq} \propto \xi_0^2$ near the origin and determining the coefficient of proportionality by requiring that $d\Delta j_{\rm 1, eq}/d\xi_0+3\Delta j_{\rm 1, eq} = 0$ at $\xi_0 = 1$ -- with a single-shooting method is straightforward and efficient. 

While this approach does not (apparently) determine the Lagrangian displacement throughout the stellar interior, it does constrain the surface deformation of the star: recalling the relation between the Eulerian and the Lagrangian density perturbations, $\Delta g_{\rm 1, eq} = g_{\rm 1, eq} - f_{\rm r, eq} dg_0/d\xi_0$, the latter is, from Equation \eqref{Deltarho1},
\begin{equation}
    g_{\rm 1, eq} = \frac{dg_0}{d\xi_0}\left(f_{\rm r, eq}-\frac{\xi_0^2}{m_0}\left(\frac{1}{6}\xi_0^2-\Delta j_{\rm 1, eq}\right)\right). \label{rho1eq}
\end{equation}
If the perturbation to the Lagrangian displacement of the surface is to be well-defined, the relative Lagrangian density perturbation, $g_{1, \rm eq}/g_0$, must remain finite at the surface. Since $g_0$ generally goes to zero as a power-law in radius near the surface (the simplest case in the Eddington standard model being $g_0 \propto (1-\xi_0)^3$), we see that this ratio will diverge as $\xi_0 \rightarrow 1$, unless the quantity in parentheses in Equation \eqref{rho1eq} also approaches zero in the same limit. The equilibrium surface deformation is therefore
\begin{equation}
    f_{r, \rm eq}(\xi_0 = 1)  =
    \frac{1}{6}-\frac{2}{3}J_{\rm 1, eq}.
    \label{frsurf}
\end{equation}
Here $J_{1, \rm eq}$ is the perturbation to the Eulerian gravitational potential at the stellar surface appropriate to the equilibrium solution. This demonstrates that the ratio of equatorial to polar radii is 
\begin{equation}
    \frac{R_{\rm equator}}{R_{\rm polar}} = 1+3\omega^2f_{\rm r, eq}(\xi_0 = 1), \label{Requator}
\end{equation}
which is the self-consistent leading-order solution that comes from Equation \eqref{pertsdef}. Thus, if the correction to the Eulerian gravitational potential at the surface is small, massive stars at critical rotation satisfy $R_{\rm equator}/R_{\rm polar} \simeq 1+0.5\times 0.8^2 = 1.32$.

\begin{figure*}
    \includegraphics[width=0.515\textwidth]{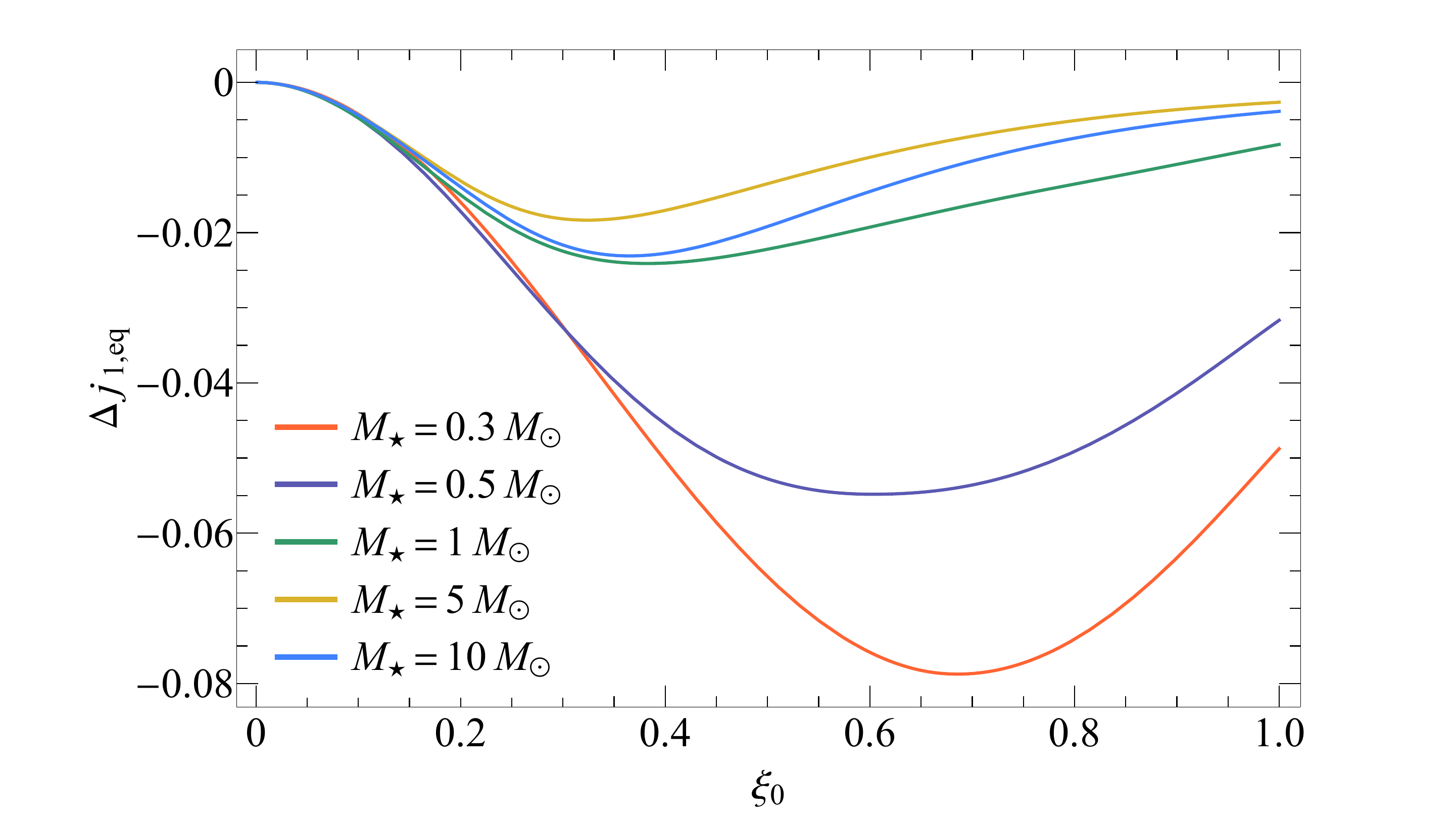}
     \includegraphics[width=0.515\textwidth]{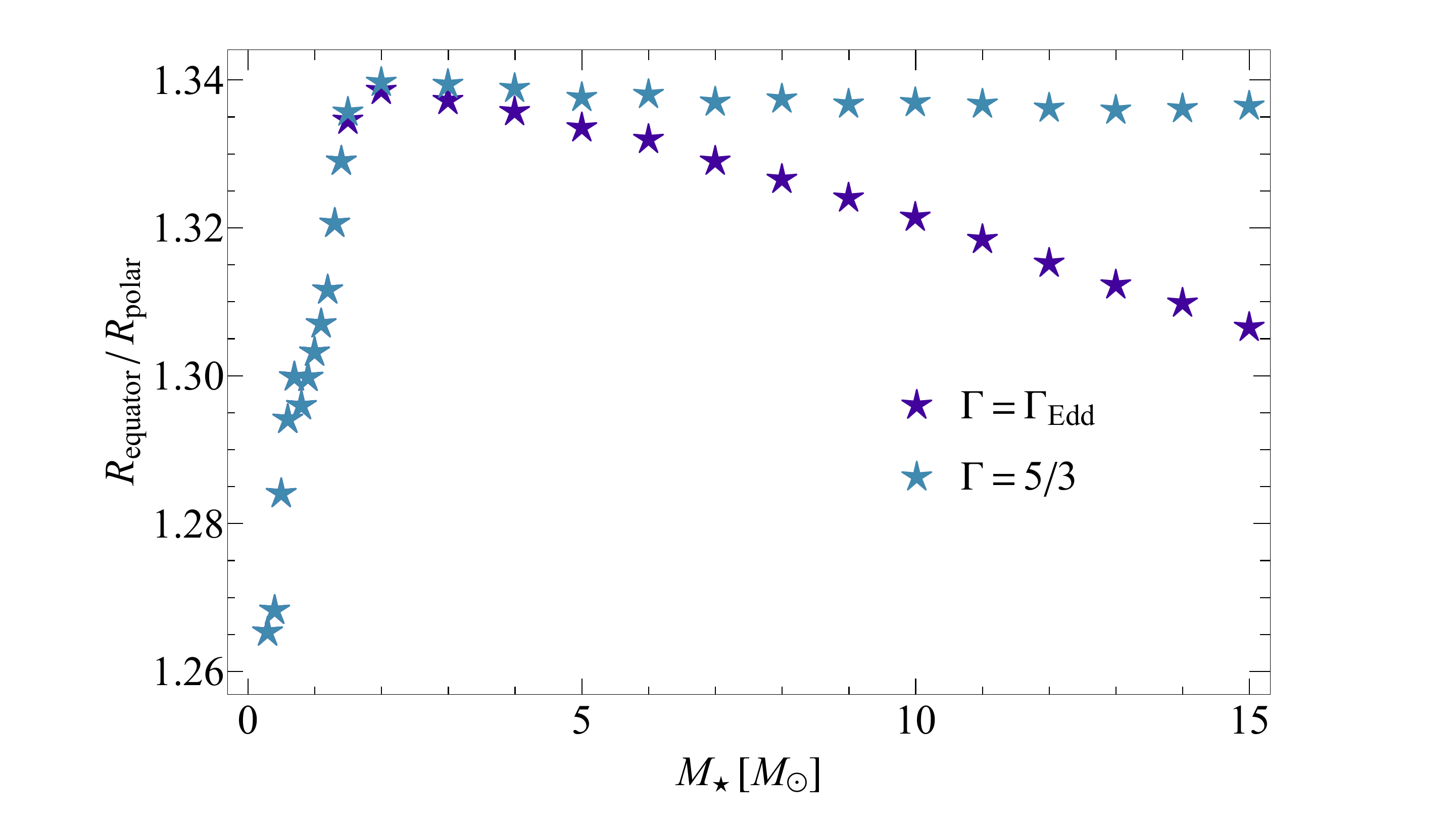}
    \caption{Left: The Eulerian perturbation to the equilibrium gravitational potential for the stars shown in the legend. Right: The ratio of equatorial to polar radii obtained at the maximum rotation rate of the star as a function of stellar mass, where the assumed adiabatic index is indicated in the legend ($\Gamma_{\rm Edd}$ comes from the Eddington standard model, given in Equation \ref{GammaEdd}). As predicted, the ratio is $\sim 1.3$ for massive stars, for which $\Delta j_1(1) \simeq 0$ and $\Omega_{\rm crit}/\Omega_{\star} \simeq 0.8$.}
    \label{fig:DeltaJ}
\end{figure*}

The left panel of Figure \ref{fig:DeltaJ} shows the Eulerian perturbation to the gravitational potential for the equilibrium state, where the different curves are appropriate to the stellar masses in the legend, all of which are at ZAMS. The right panel gives the ratio of equatorial to polar radii achieved at $\Omega_{\rm crit}$, where the assumed adiabatic index is provided in the legend. We see that high-mass stars are, indeed, characterized by an effectively universal ratio of $R_{\rm equator}/R_{\rm polar} \simeq 1.3$; we provide additional discussion of this finding in the context of the Roche model in Section \ref{sec:universality}.

Seemingly, the only means of determining the Lagrangian displacement $f_{\rm r, eq}(\xi_0)$ throughout the stellar interior -- and not just at the stellar surface, which is given by Equation \eqref{frsurf} -- is via the calculation of the eigenmodes and the coefficients $C_{\rm n}$ and directly evaluating the sum in Equation \eqref{ftildegen}. This sum extends to infinitely large values of $|\sigma_{\rm n}|$, modes with $|\sigma_{\rm n}| \gg 1$ being known as p-modes. As noted above, radiative stars (or, more generally, those with a non-zero entropy gradient) also possess infinitely many modes as $\sigma \rightarrow 0$ along the imaginary axis, known as g-modes. In practice and for a given {\sc mesa} progenitor both of these limits must be truncated at finite values, but -- except for the lowest-mass stars that are fully convective and effectively pure polytropes with $\Gamma = 5/3$ -- the sum must extend fairly deep into the g-mode and p-mode parts of the eigenmode spectrum. This is because the $g$-modes of stars with radiative cores ($M_{\star} \lesssim 1.5 M_{\odot}$) have most of their power near their centers, implying that many such modes are needed to accurately reconstruct the solution deep in the stellar interior, even if the $C_{\rm n}$ are small. On the other hand, stars with radiative envelopes ($M_{\star} \gtrsim 1.5 M_{\odot}$) have relatively large $|C_{\rm n}|$ that alternate in sign for the first $\sim 5-10$ p-modes, which requires many $p$-modes with accurately constrained $C_{\rm n}$ to reconstruct the solution near the surface.

The eigenmode decomposition of the equilibrium radial displacement is therefore numerically nontrivial; we describe the details of the calculations in Appendix \ref{sec:appendix} and present the results here. Figure \ref{fig:freq} shows the equilibrium radial displacement, $f_{\rm r, eq}(\xi_0)$, for the stars indicated in the legend. For all stars the displacement is negligible deep in the stellar interior, and grows to $10-20\%$ near the stellar surface. Including the spherically symmetric solution from Section \ref{sec:equilibrium}, the total equilibrium radial displacement of the fluid elements is
\begin{equation}
    r_{\rm eq} = R_{\star}\left(\xi_{\rm eq}(\omega, \xi_0) 
    +\omega^2\left(1-3\cos^2\theta_0\right)f_{\rm r, eq}(\xi_0)\right). \label{rtotsol}
\end{equation}
Thus, even though the function $f_{\rm r, eq}$ reaches values of the order $few\times 0.16$ at $\xi_0 = 1$ (in agreement with Equation \ref{frsurf}), the true aspherical correction to the equilibrium solution is reduced by another factor of $\omega^2$. Since the maximum rotation rate corresponds to $\omega_{\rm crit} \lesssim 0.80$ (Figure \ref{fig:mesa-M-vs-Omegacrit}), the overall angle-dependent correction to the spherically symmetric state of the star is $\lesssim 0.1$.

\begin{figure}
    \includegraphics[width=0.515\textwidth]{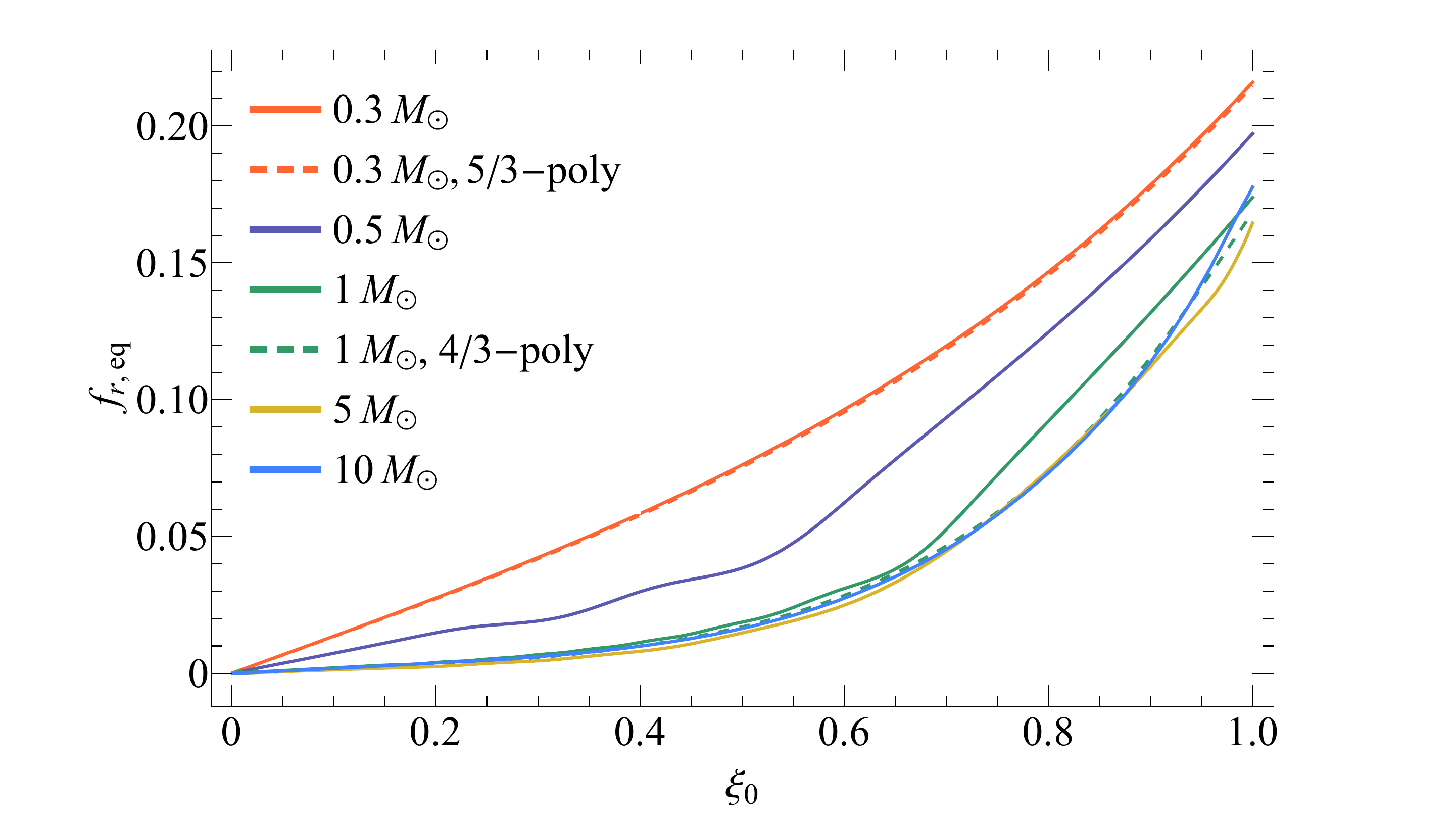}
    \caption{The equilibrium radial displacement, $f_{\rm r, eq}$, as a function of the initial Lagrangian radius $\xi_0$ and for the stars indicated in the legend; the solutions were calculated from the eigenmode expansion \eqref{freq} with the adiabatic index from the Eddington standard model. For higher-mass stars the displacement is negligible throughout most of the star by volume, reaching values on the order of tens of percent near the stellar surface.}
    \label{fig:freq}
\end{figure}

\section{Comparison to Simulations}
\label{sec:hydro}
We used the Smoothed Particle Hydrodynamics (SPH) code {\sc phantom} \citep{price18} to spin up three ZAMS stars of masses $0.5M_\odot, 1M_\odot$ and $3M_\odot$, modeled with {\sc mesa} (version 23.05.1), and compare the maximum stable rotation rates for which the stars attain hydrostatic equilibrium to those predicted by the model. We chose the {\sc mesa} version to be consistent with that used in previous works (e.g., \citealp{bandopadhyay24,bandopadhyay26}), which is thus different from the version used in Sections~\ref{sec:spherical} and \ref{sec:perturbations} here. The original (non-rotating) {\sc mesa} profiles were mapped onto a three dimensional particle distribution in {\sc phantom} and relaxed with a velocity damping force for ten sound crossing times across the stellar radius. Subsequently, they were placed in a corotating potential with a constant angular velocity $\Omega$ (where $0 \leqslant \Omega/\Omega_\star \leqslant 1$) for $20$ sound crossing times, such that the centrifugal barrier is treated as an external force. To verify the stability of the solutions, we evolved them in isolation (without the velocity damping force) for another $20$ sound crossing times across the stellar radius. 

We used an adiabatic equation of state with an adiabatic index $\Gamma=5/3$ and for which the specific entropy of each SPH particle is identically (to machine precision) conserved, i.e., the pressure is updated at each timestep according to explicit entropy conservation. The outcome is different from that obtained by evolving the energy equation, wherein kinetic energy dissipated through shocks (treated in SPH via artificial viscosity) is converted into heat. We use the former (entropy conserving) approach to test the idealization of instantaneously torquing up a star alongside entropy conservation, appropriate to the ASUM. Instantaneously torquing up the star excites its internal oscillatory modes, and the kinetic energy of the oscillations can be substantial, particularly for high-mass stars that have large numerical coefficients ($|C_{\rm n}|>1$) for the low-order p-modes (see Appendix \ref{sec:appendix}). In a simulation that conserves the total energy rather than the entropy, the dissipation of this kinetic energy would heat the gas and raise its entropy, predominantly in the outer layers, and the star would settle into an equilibrium that differs from the one obtained under entropy conservation. In our simulations, the velocity damping removes this kinetic energy from the system without modifying the entropy profile.

This idealized setup is appropriately suited to test the ASUM. As discussed in Section~\ref{sec:universality}, the equilibria predicted by the adiabatic model do not depend on the details of how the star is torqued to $\Omega$, provided the kinetic energy of the oscillations can be lost from the system without substantially modifying the entropy profile. The entropy conservation prescription adopted in our simulations enforces this condition, therefore isolating the equilibrium solutions described by the model from the unphysical details of the instantaneous spin-up. We note that a simulation that instantaneously torques the star to $\Omega$ while conserving energy rather than entropy, as is the case in standard finite-volume codes that employ Godunov schemes, would not be expected to recover the same equilibrium solutions. Such a comparison would require either entropy conservation, or spinning up the star sufficiently slowly that the energy deposited in its oscillatory modes is negligible. 

\begin{figure*}
    \includegraphics[width=0.495\textwidth]{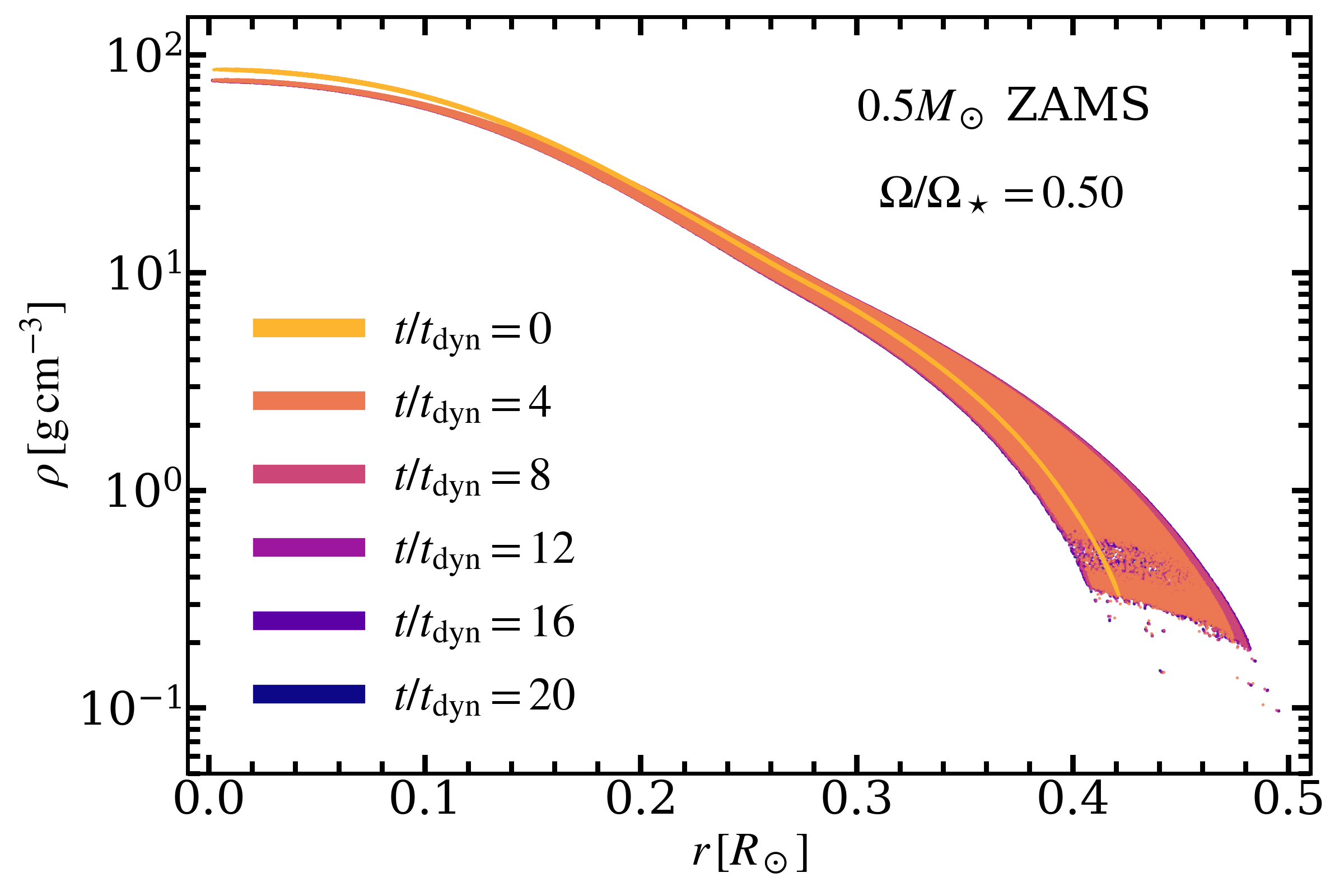} 
    \includegraphics[width=0.495\textwidth]{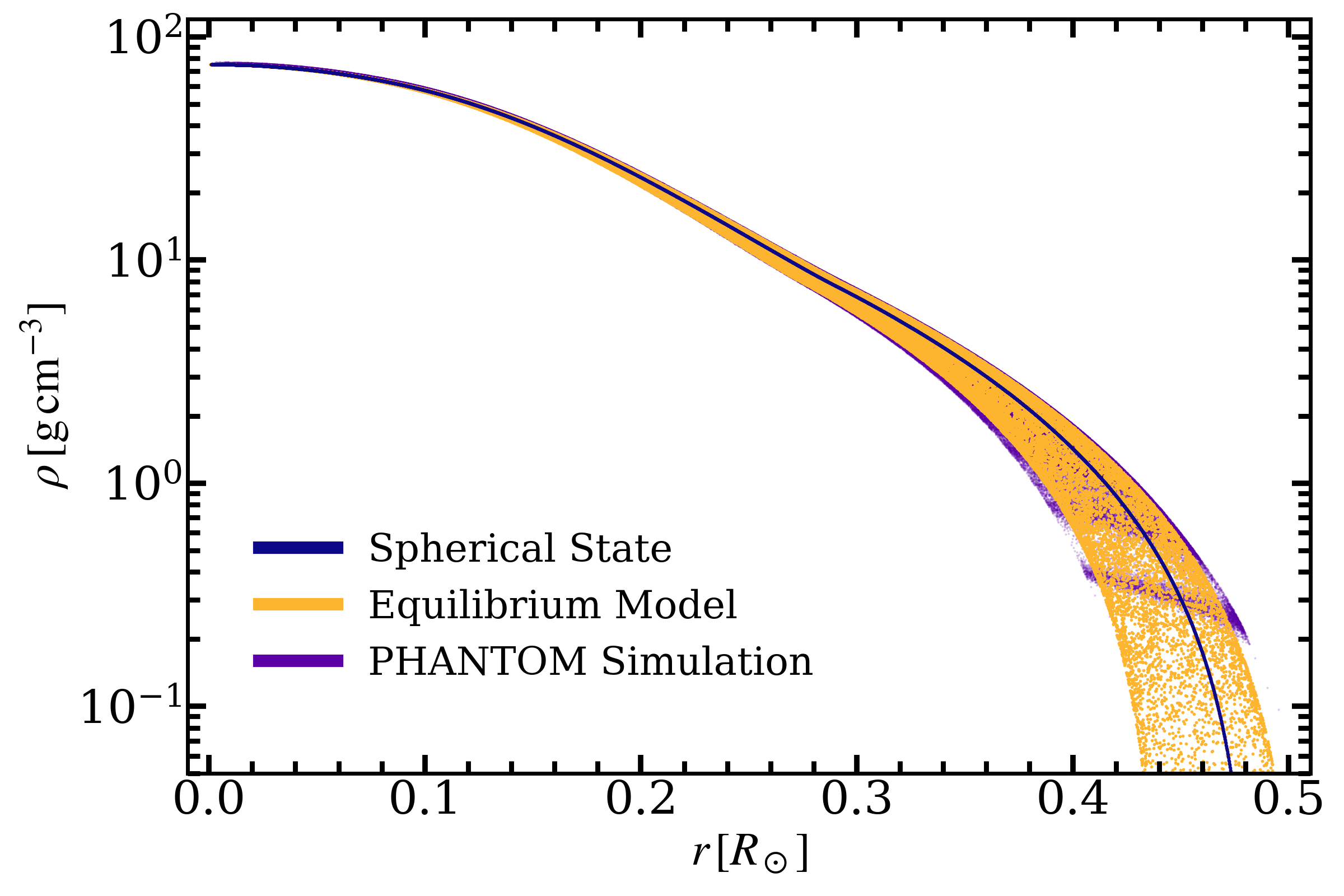} \\
    \includegraphics[width=0.495\textwidth]{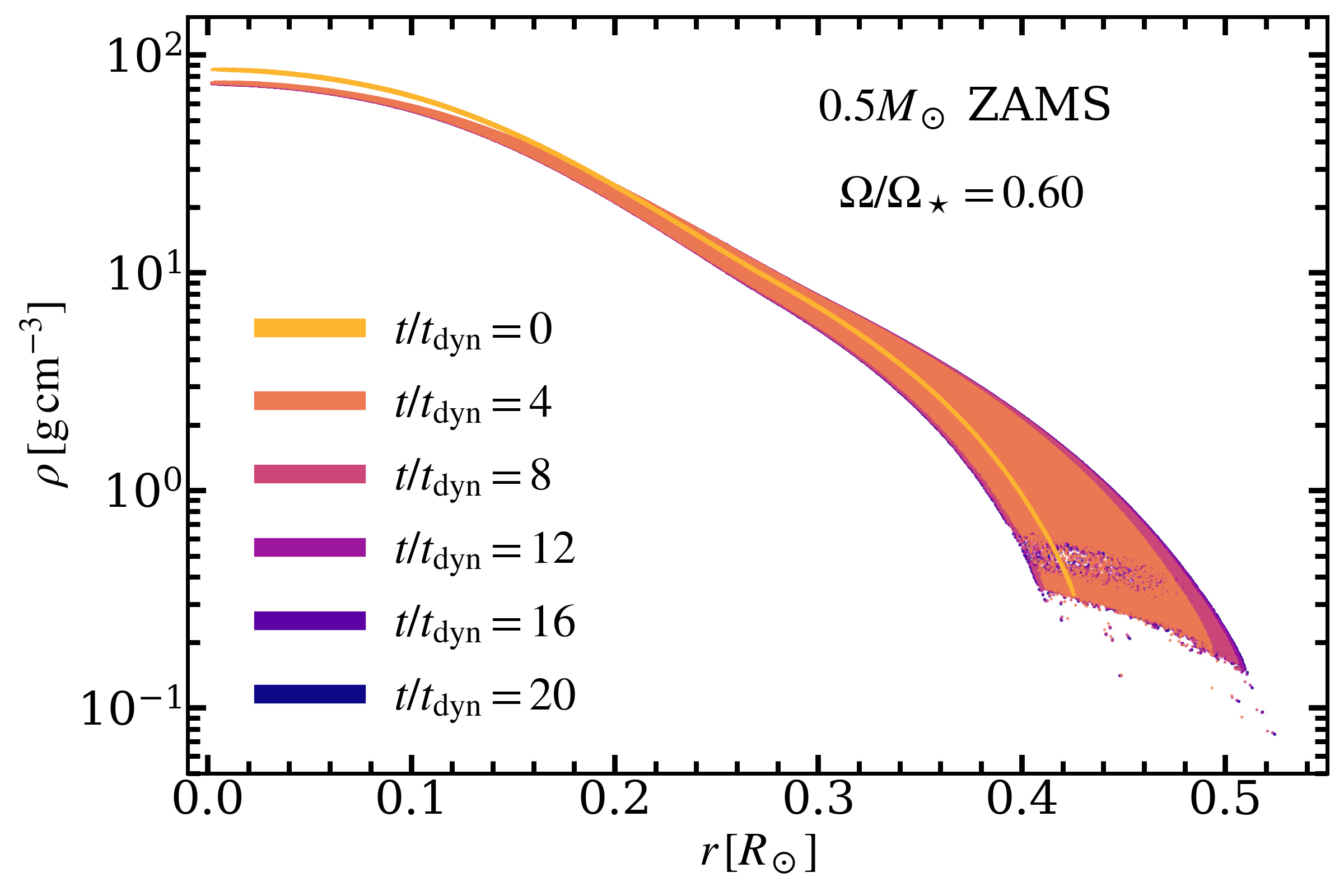} 
    \includegraphics[width=0.495\textwidth]{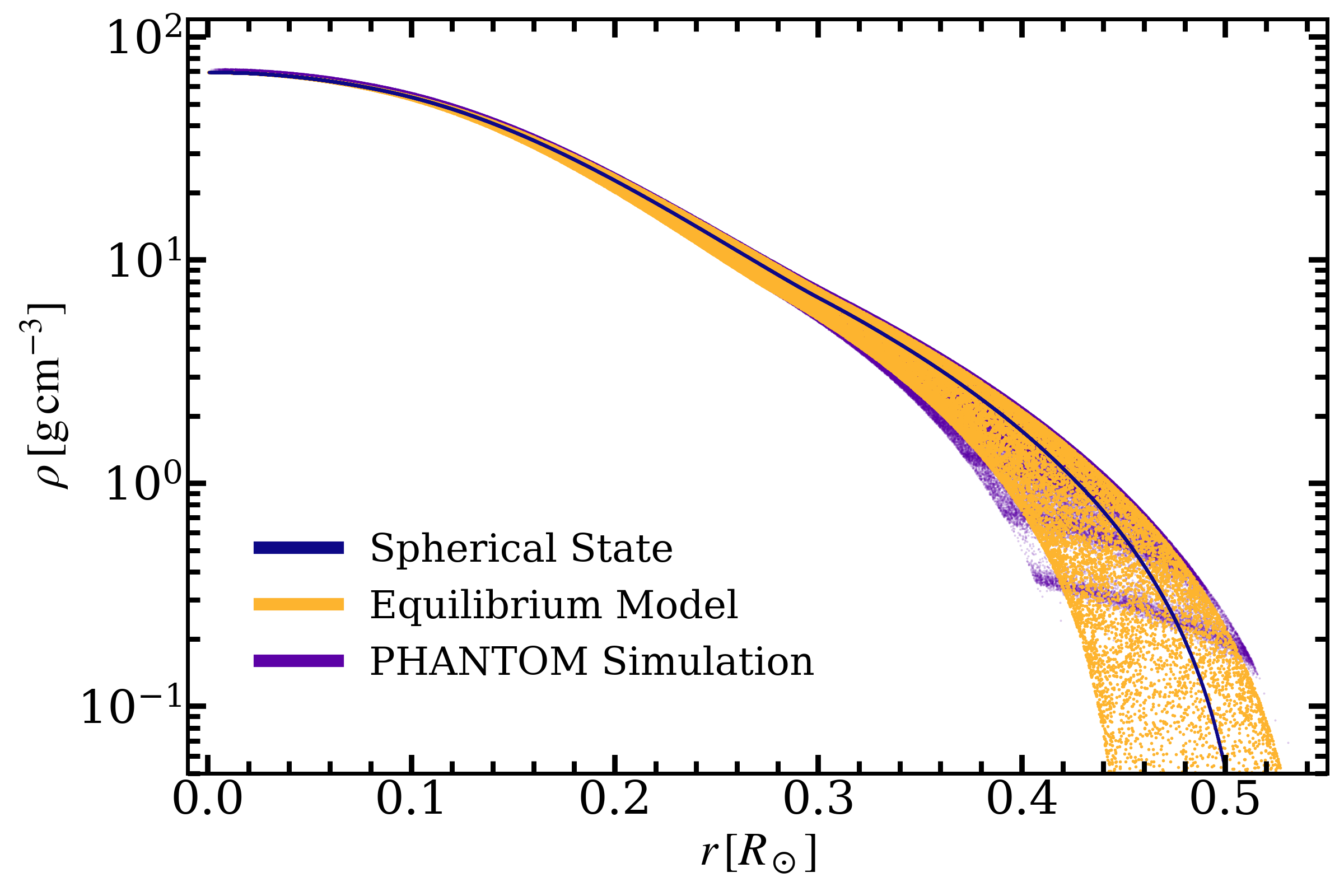} \\
    \includegraphics[width=0.51\textwidth]{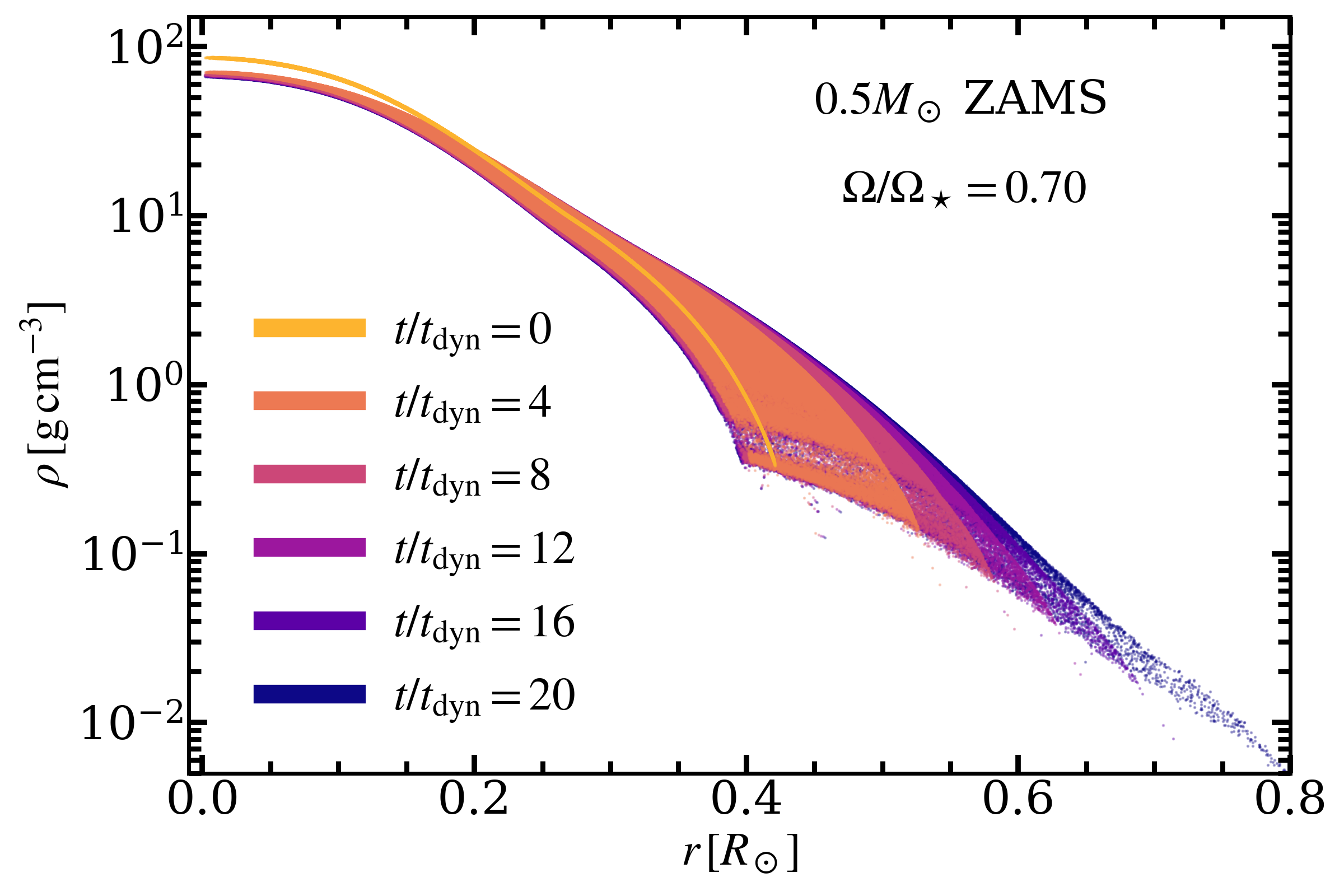} \hspace{-0.3cm}
    \includegraphics[width=0.495\textwidth]{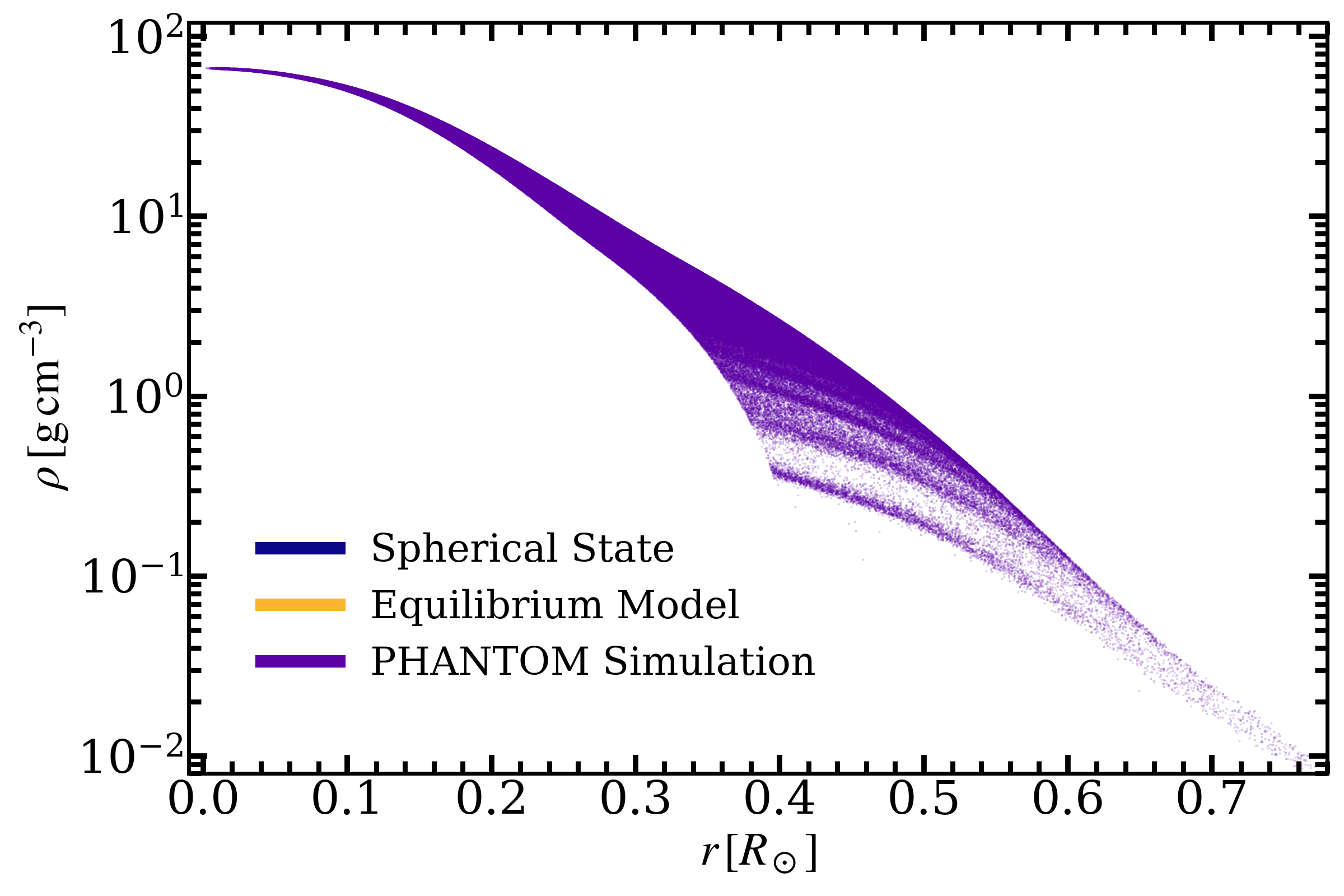} 
    \caption{Left: snapshots of the density profile for a $0.5M_\odot$ ZAMS star with $\Omega/\Omega_\star=0.50$ (top panel), $\Omega/\Omega_\star=0.60$ (middle panel) and $\Omega/\Omega_\star= 0.70$ (bottom panel), at different stages in the relax phase. For the $\Omega/\Omega_\star=0.50$ and $\Omega/\Omega_\star=0.60$ cases, the star expands and settles to a new equilibrium under the influence of the co-rotation potential. For $\Omega/\Omega_\star=0.70$, no equilibrium solution is reached. Right: a comparison of the numerical relaxed density profiles (purple) for the same star and $\Omega/\Omega_\star$ value as in the left panel and the corresponding equilibrium prediction from the adiabatic model (yellow). The blue curve shows the spherically symmetric equilibrium density profile predicted by the model. Since $\Omega/\Omega_\star=0.70$ is greater than the critical value of $\Omega$ for this star, the model prediction does not exist, consistent with the non-existence of a steady state configuration for the {\sc phantom} simulation. } \label{fig:ZAMS0p5-densities}
\end{figure*}

The left panel of Figure~\ref{fig:ZAMS0p5-densities} shows the time evolution of a $0.5M_\odot$ ZAMS star as it is placed in the corotating potential with $\Omega/\Omega_\star=0.50$ (top panel), $\Omega/\Omega_\star=0.60$ (middle panel) and $\Omega/\Omega_\star=0.70$ (bottom panel). For $\Omega/\Omega_\star=0.50$ and $\Omega/\Omega_\star=0.60$, the star expands and reaches a new equilibrium configuration. For $\Omega/\Omega_\star=0.70$, the rotation rate is higher than $\Omega_{\rm crit}$ predicted by the model. The bottom panel of Figure~\ref{fig:ZAMS0p5-densities} shows that the star continues to expand, and does not reach a stable equilibrium configuration for $\Omega/\Omega_\star=0.70$, consistent with the expectation from the adiabatic model. The top and middle panels of the figure show a comparison of the equilbrium density profile of the star against the time-averaged solution predicted by the model (Equation~\ref{eq:density}; the model prediction is absent for $\Omega/\Omega_\star=0.70$ since $\Omega>\Omega_{\rm crit}$), demonstrating excellent agreement between the two.

\begin{figure*}
    \includegraphics[width=0.52\textwidth]{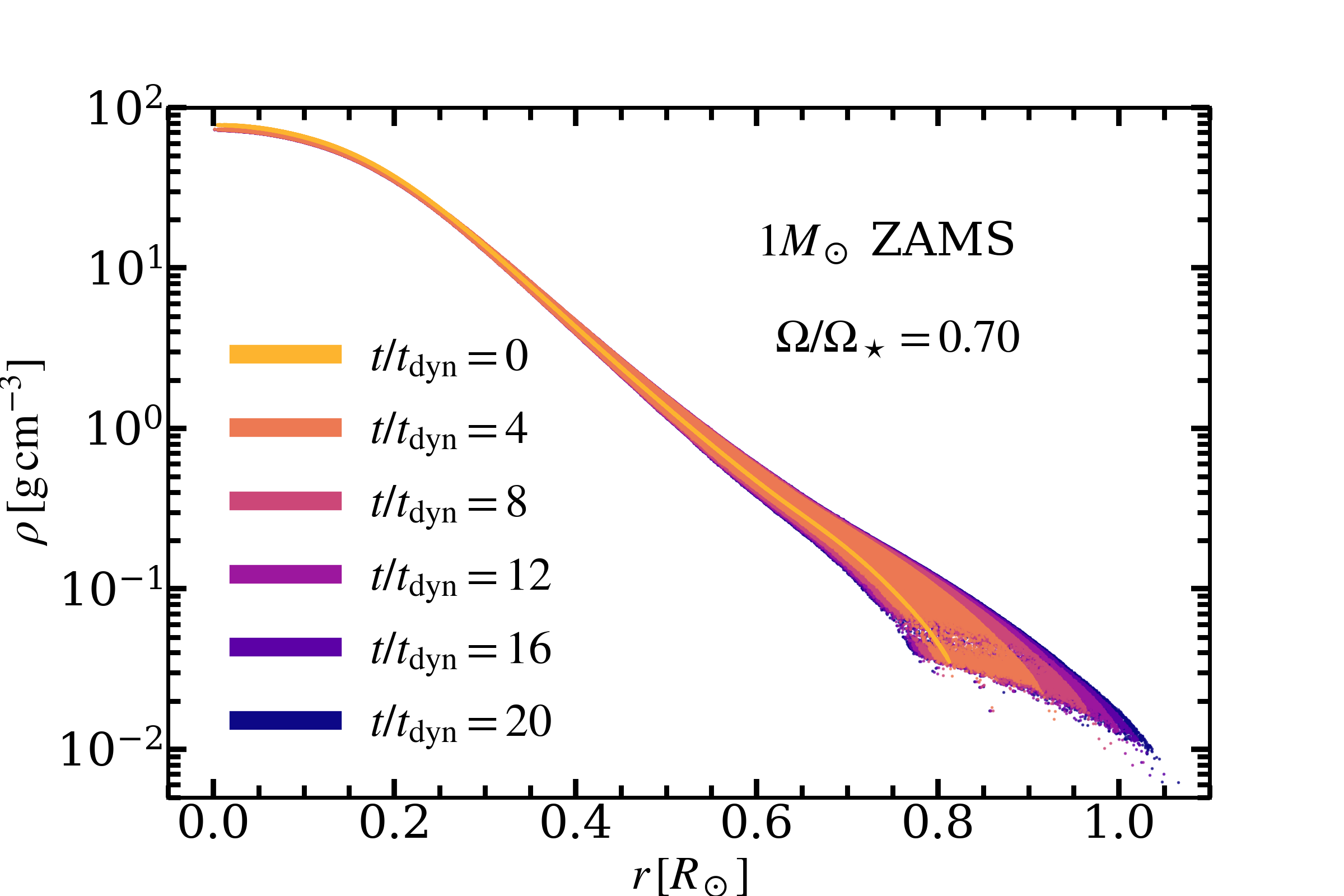} \hspace{-0.5cm}
    \includegraphics[width=0.47\textwidth]{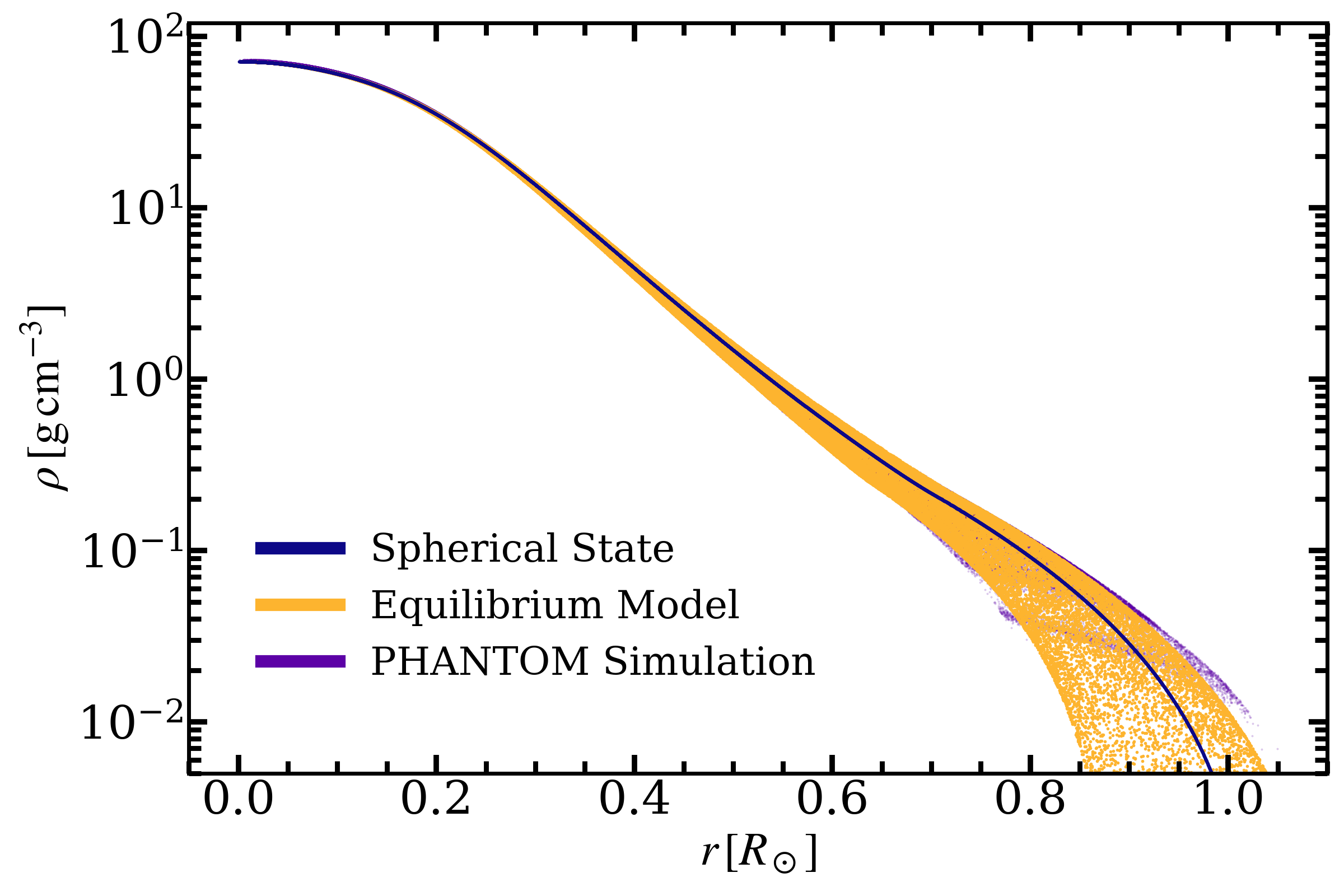} \\
    \includegraphics[width=0.52\textwidth]{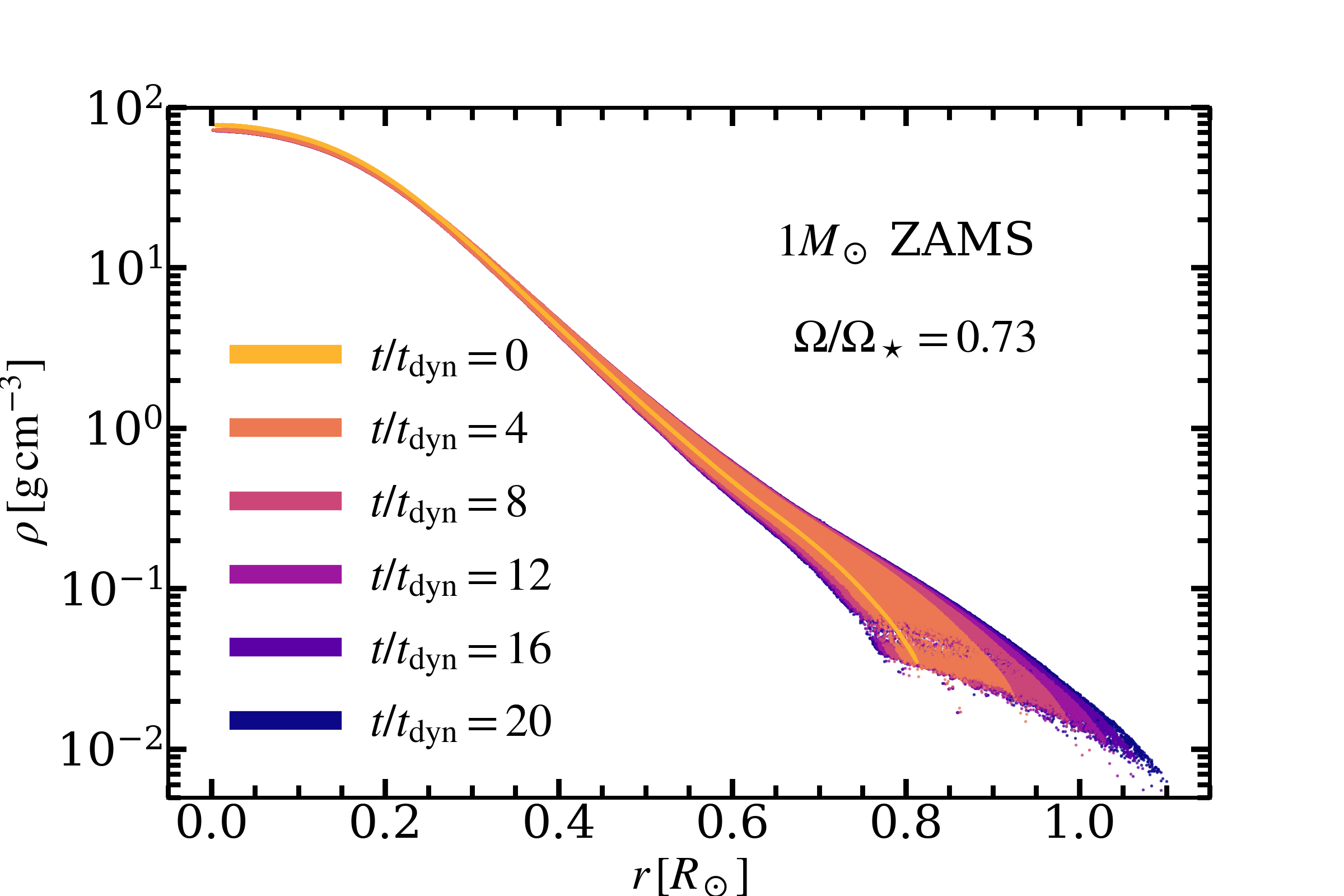} \hspace{-0.5cm}
    \includegraphics[width=0.47\textwidth]{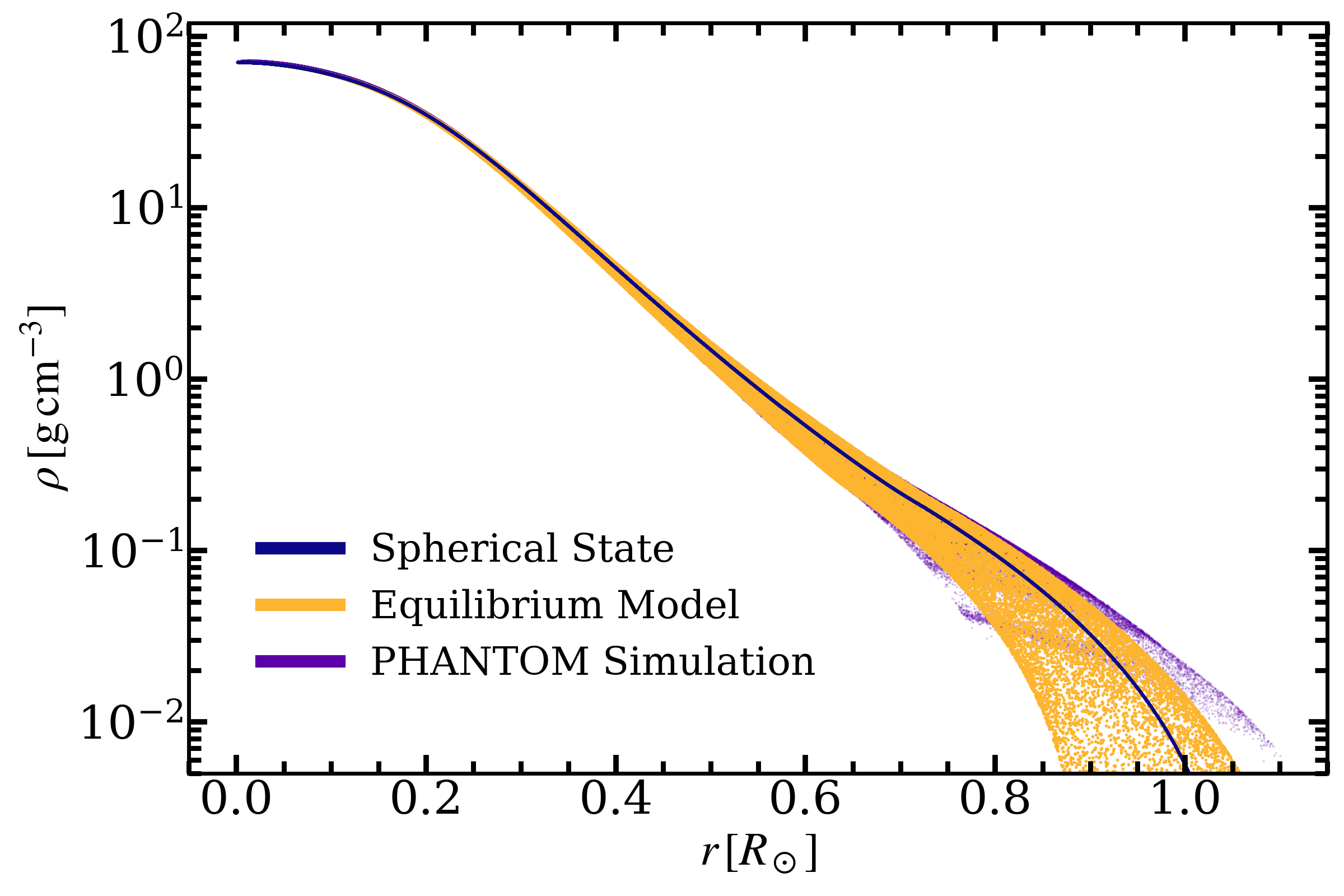} \\
    \includegraphics[width=0.52\textwidth]{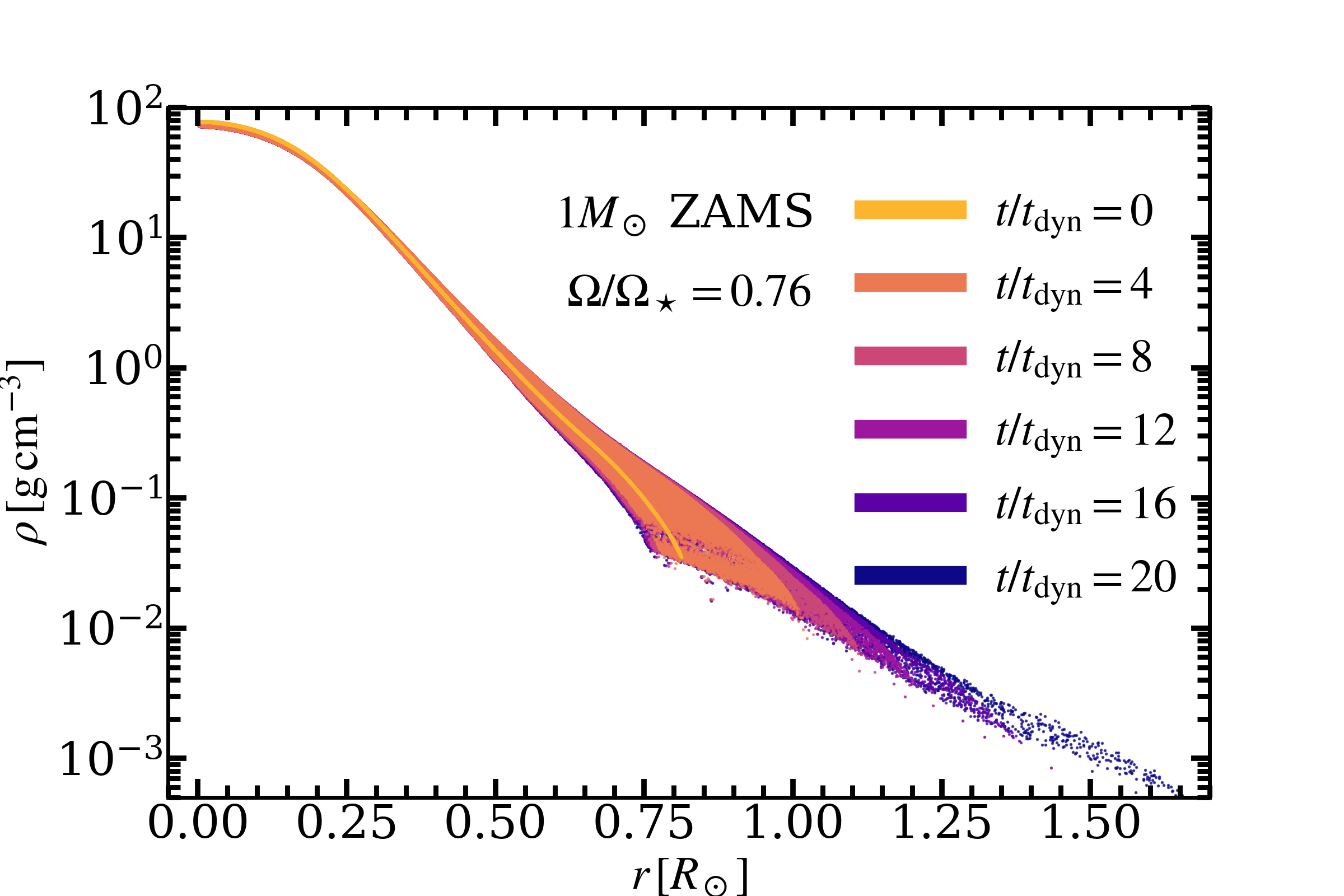} \hspace{-0.5cm}
    \includegraphics[width=0.47\textwidth]{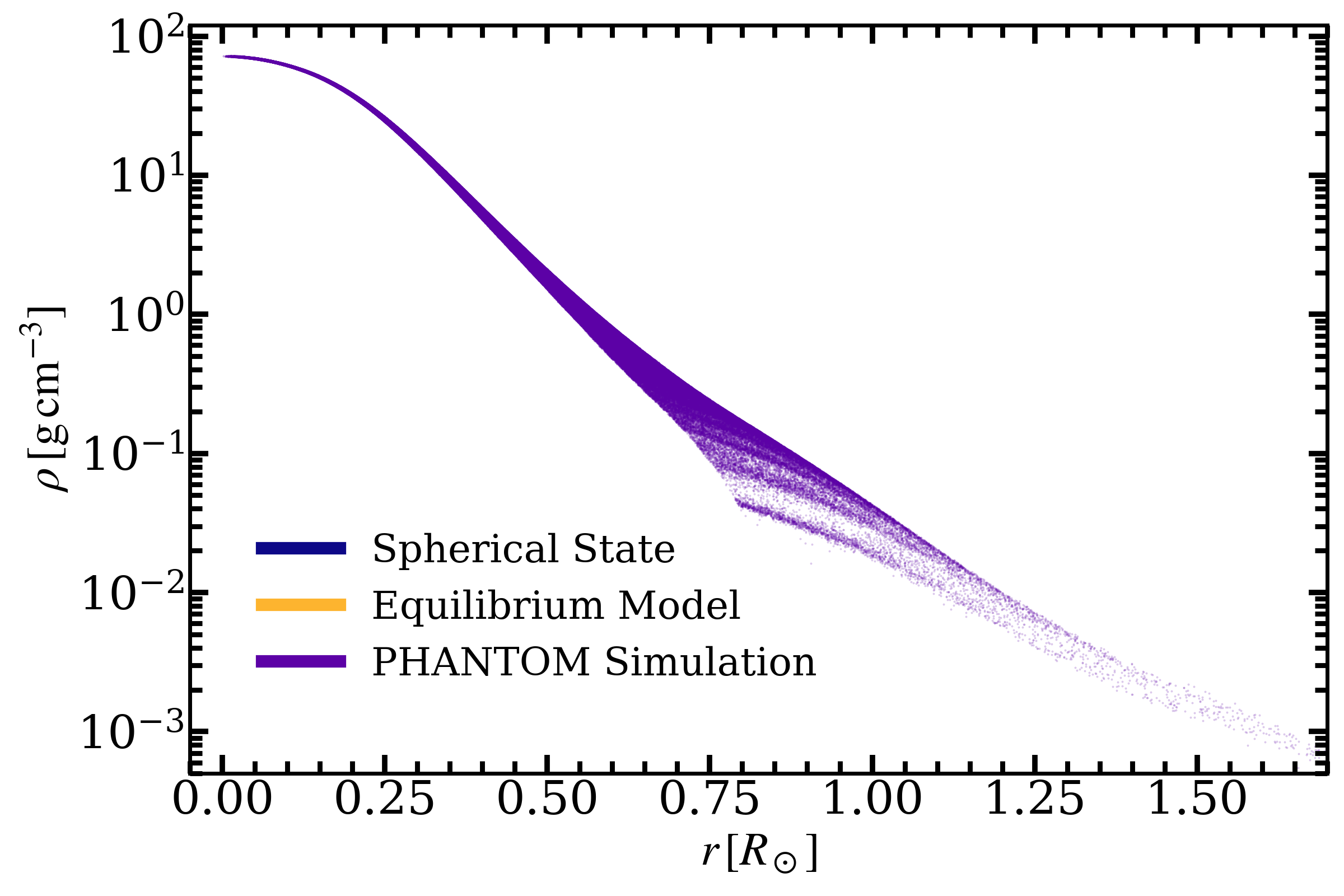}
    \caption{Same as Figure~\ref{fig:ZAMS0p5-densities} but for a $1M_\odot$ ZAMS star at $\Omega/\Omega_\star=0.70$ (top), $\Omega/\Omega_\star=0.73$ (middle) and $\Omega/\Omega_\star=0.76$ (bottom). $\Omega/\Omega_\star=0.70$ and $\Omega/\Omega_\star=0.73$ yield stable equilibrium configurations, while $\Omega/\Omega_\star=0.76$ continues to expand unabated under the influence of the co-rotation potential. } \label{fig:ZAMS1-densities}
\end{figure*}

Figure~\ref{fig:ZAMS1-densities} shows a comparison of the results from the {\sc phantom} simulation for a $1M_\odot$ ZAMS star placed in a co-rotation potential with $\Omega/\Omega_\star=0.70$ (top panel), $\Omega/\Omega_\star=0.73$ (middle panel) and $\Omega/\Omega_\star=0.76$ (bottom panel). The left panels show the time dependent evolution of the star as it expands and reaches a new equilibrium configuration for $\Omega/\Omega_\star=0.70$ and $\Omega/\Omega_\star=0.73$, and continues to expand under the influence of the co-rotation potential for $\Omega/\Omega_\star=0.76$. The model prediction for $\Omega_{\rm crit}/\Omega_\star$ is $0.767$; this small difference between the predicted $\Omega_{\rm crit}$ and the {\sc phantom}-realized one is plausibly due to differences in the {\sc phantom}-relaxed star and the {\sc mesa} model, or to higher-order couplings in the aspherical distortion of the star (see Section \ref{sec:high-order} below for additional discussion). The right panel of the figure shows a comparison of the equilibrium density profile obtained from {\sc phantom} and the time-averaged prediction from the model (for $\Omega<\Omega_{\rm crit}$).

\begin{figure*}
    \includegraphics[width=0.52\textwidth]{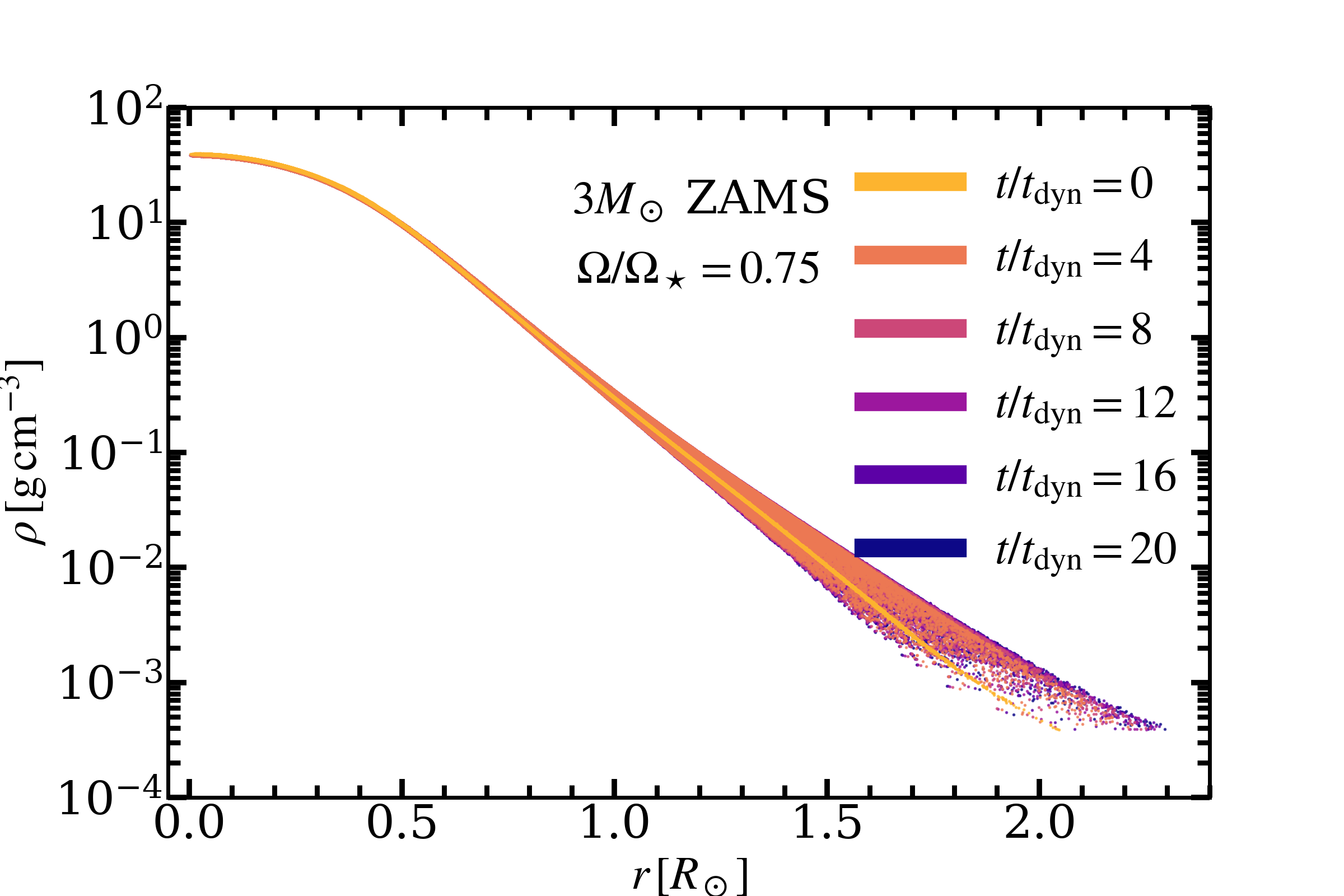} \hspace{-0.5cm}
    \includegraphics[width=0.47\textwidth]{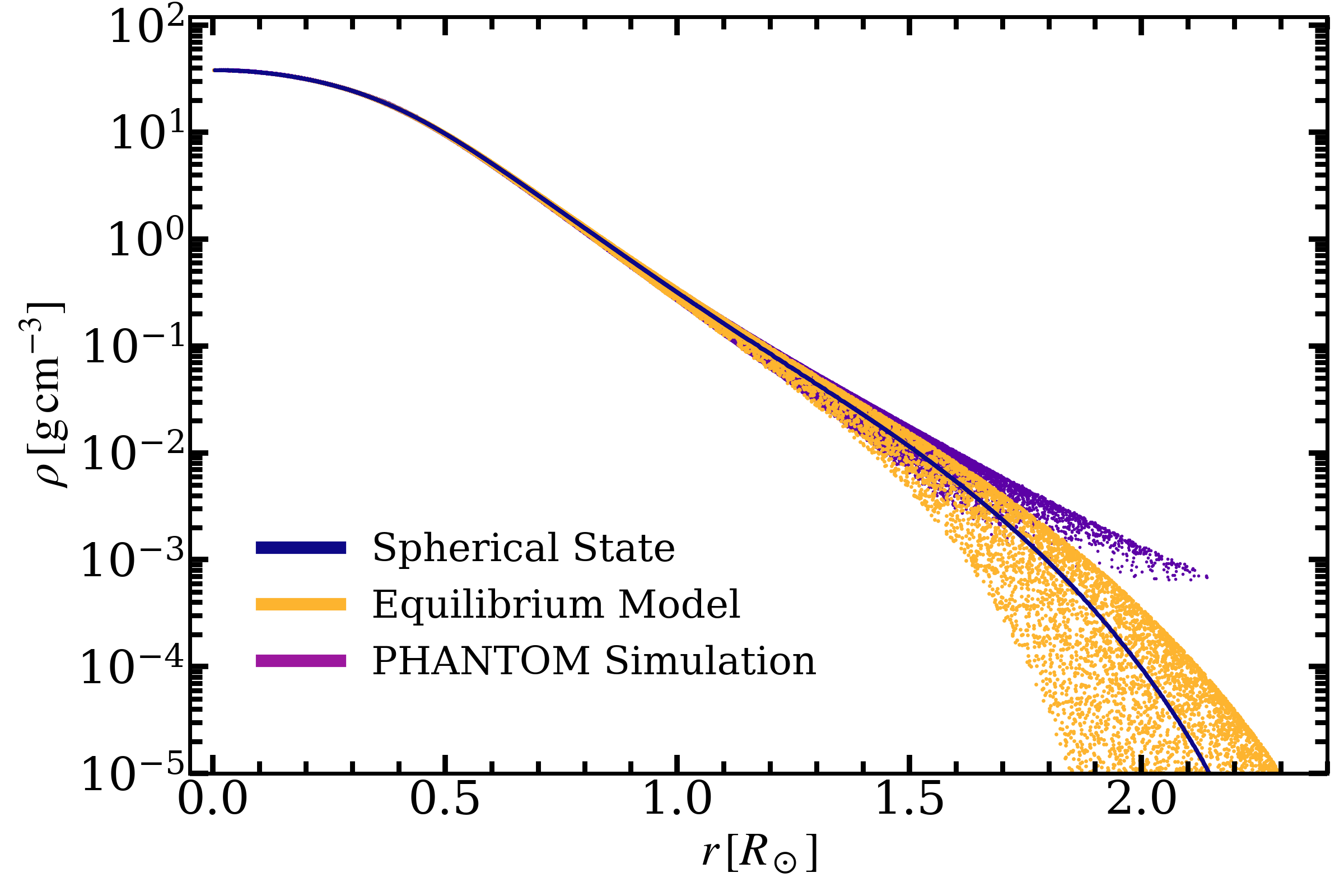} \\
    \includegraphics[width=0.52\textwidth]{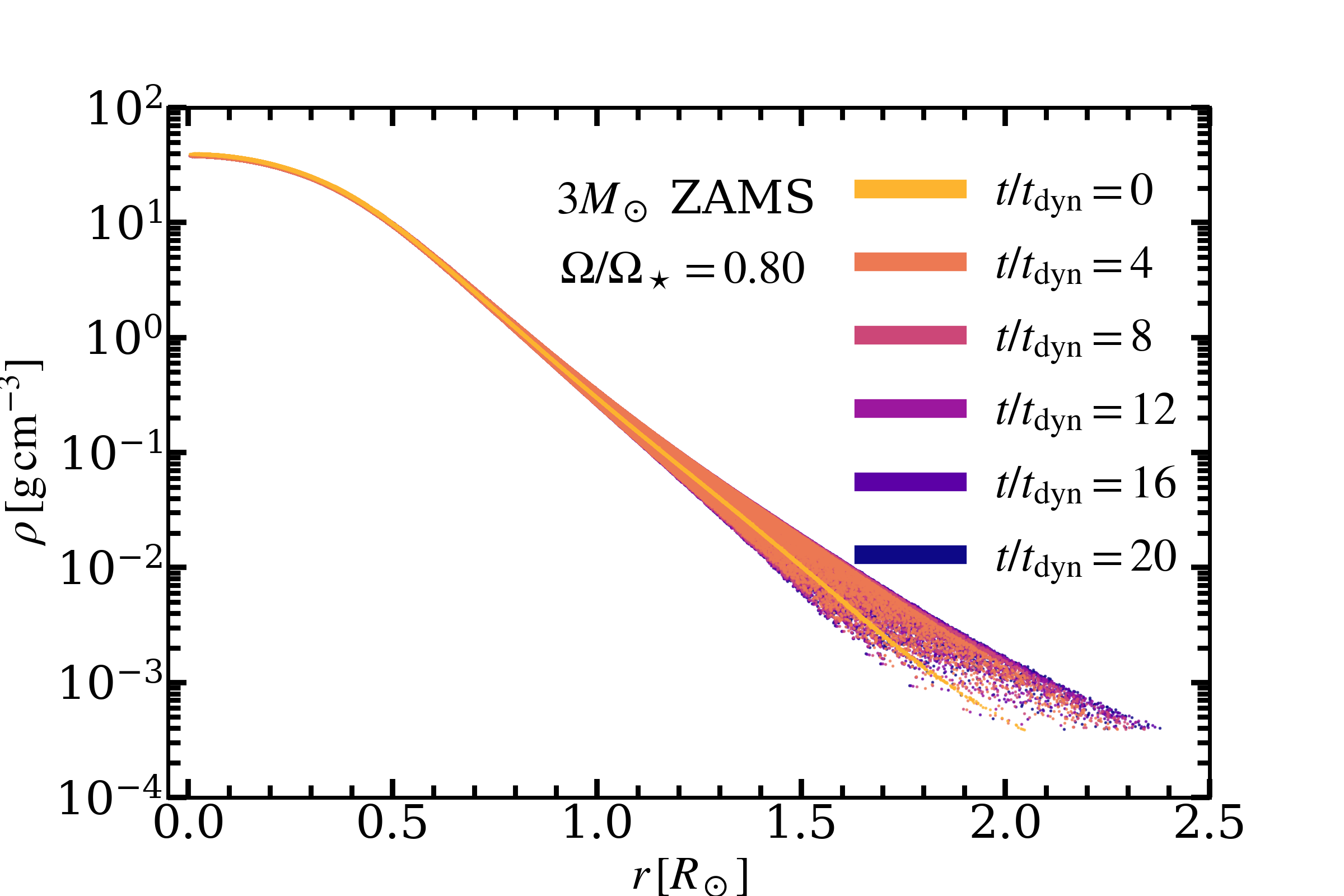} \hspace{-0.5cm}
    \includegraphics[width=0.47\textwidth]{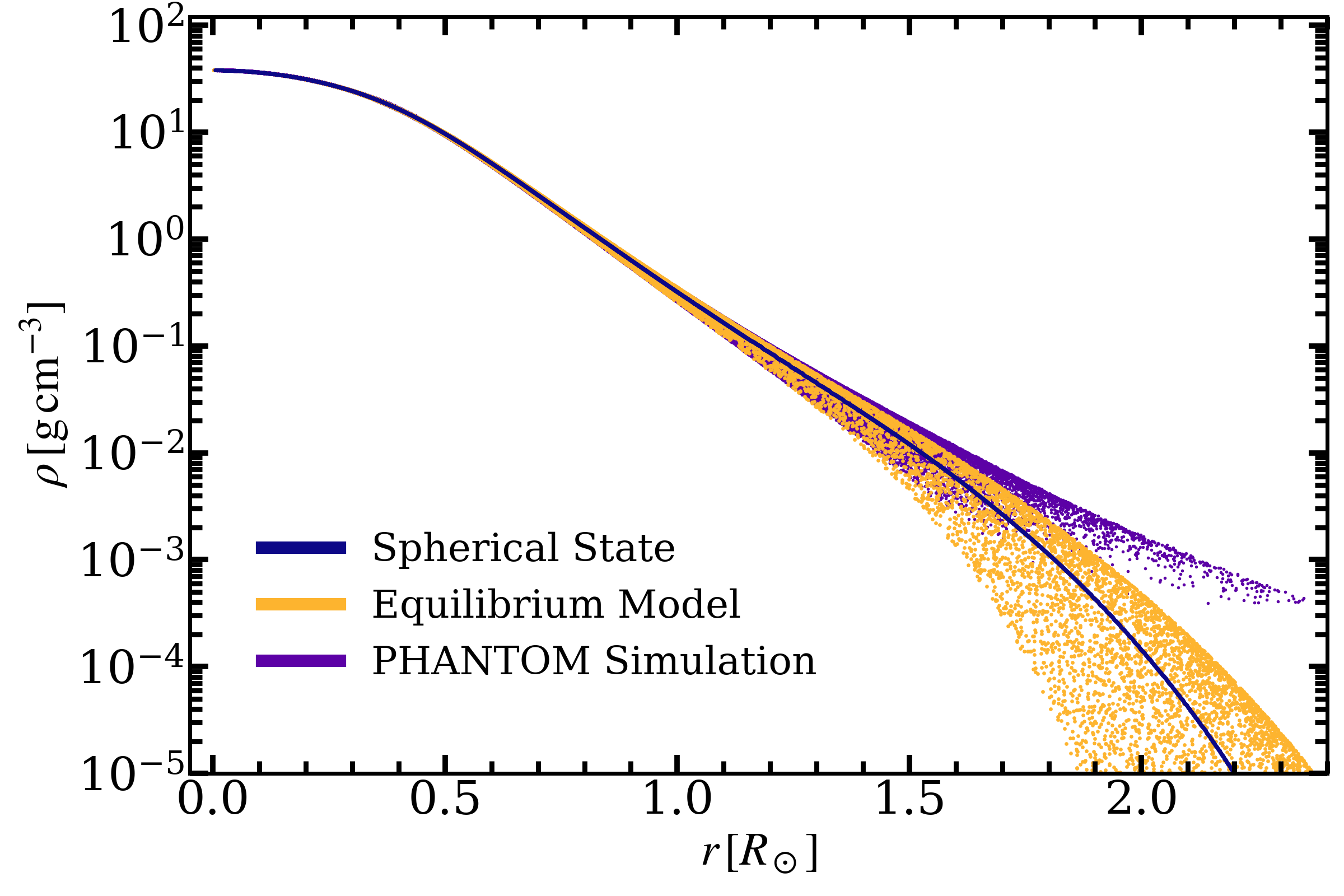} \\
    \includegraphics[width=0.52\textwidth]{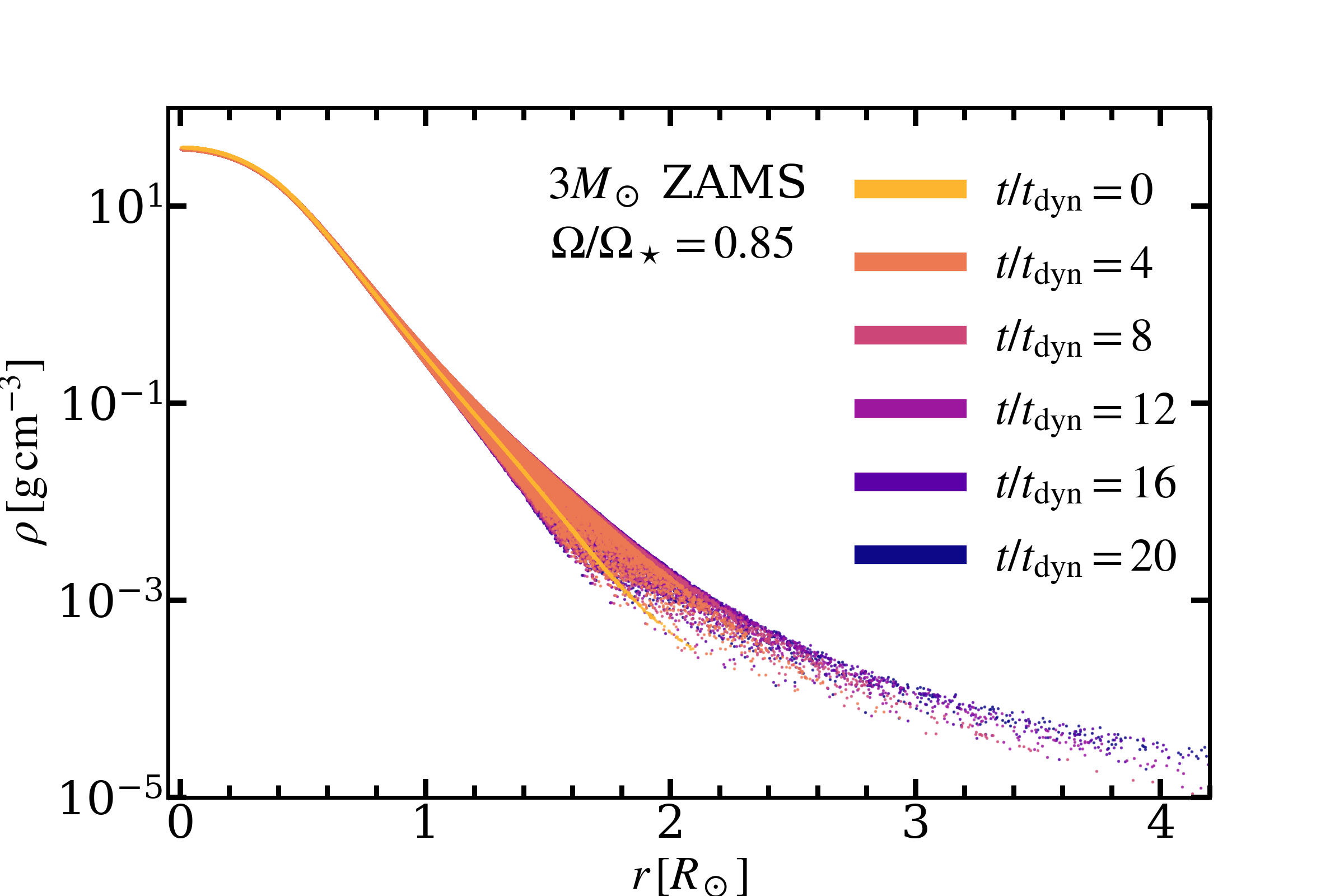} \hspace{-0.5cm}
    \includegraphics[width=0.47\textwidth]{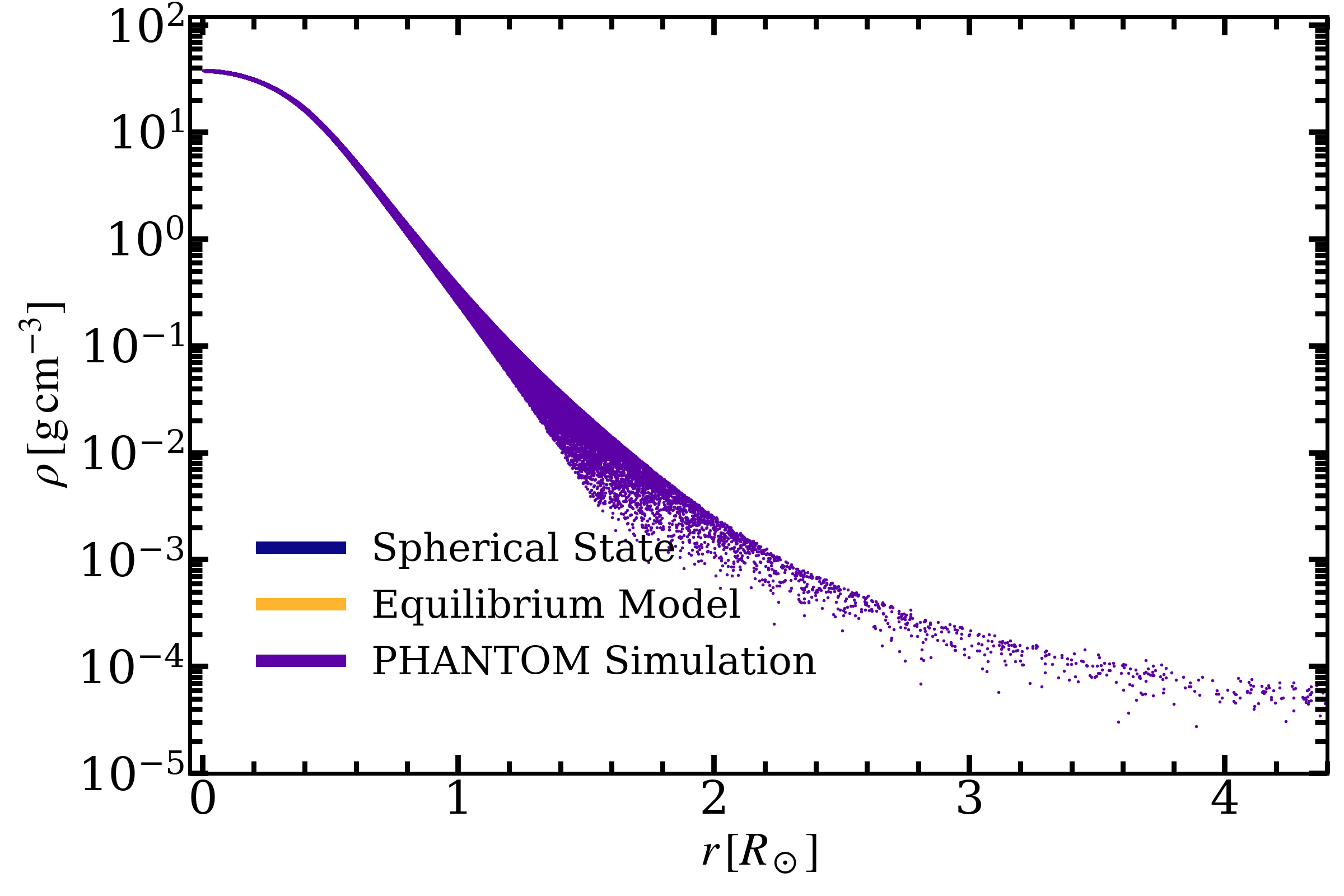}
    \caption{Same as Figure~\ref{fig:ZAMS0p5-densities} but for a $3M_\odot$ ZAMS star at $\Omega/\Omega_\star=0.75$ (top), $\Omega/\Omega_\star=0.80$ (middle) and $\Omega/\Omega_\star=0.85$ (bottom). $\Omega/\Omega_\star=0.75$ and $\Omega/\Omega_\star=0.80$ yield stable equilibrium configurations, while $\Omega/\Omega_\star=0.85$ continues to expand unabated under the influence of the co-rotation potential. } \label{fig:ZAMS3-densities}
\end{figure*}

\begin{figure}
    \includegraphics[width=0.5\textwidth]{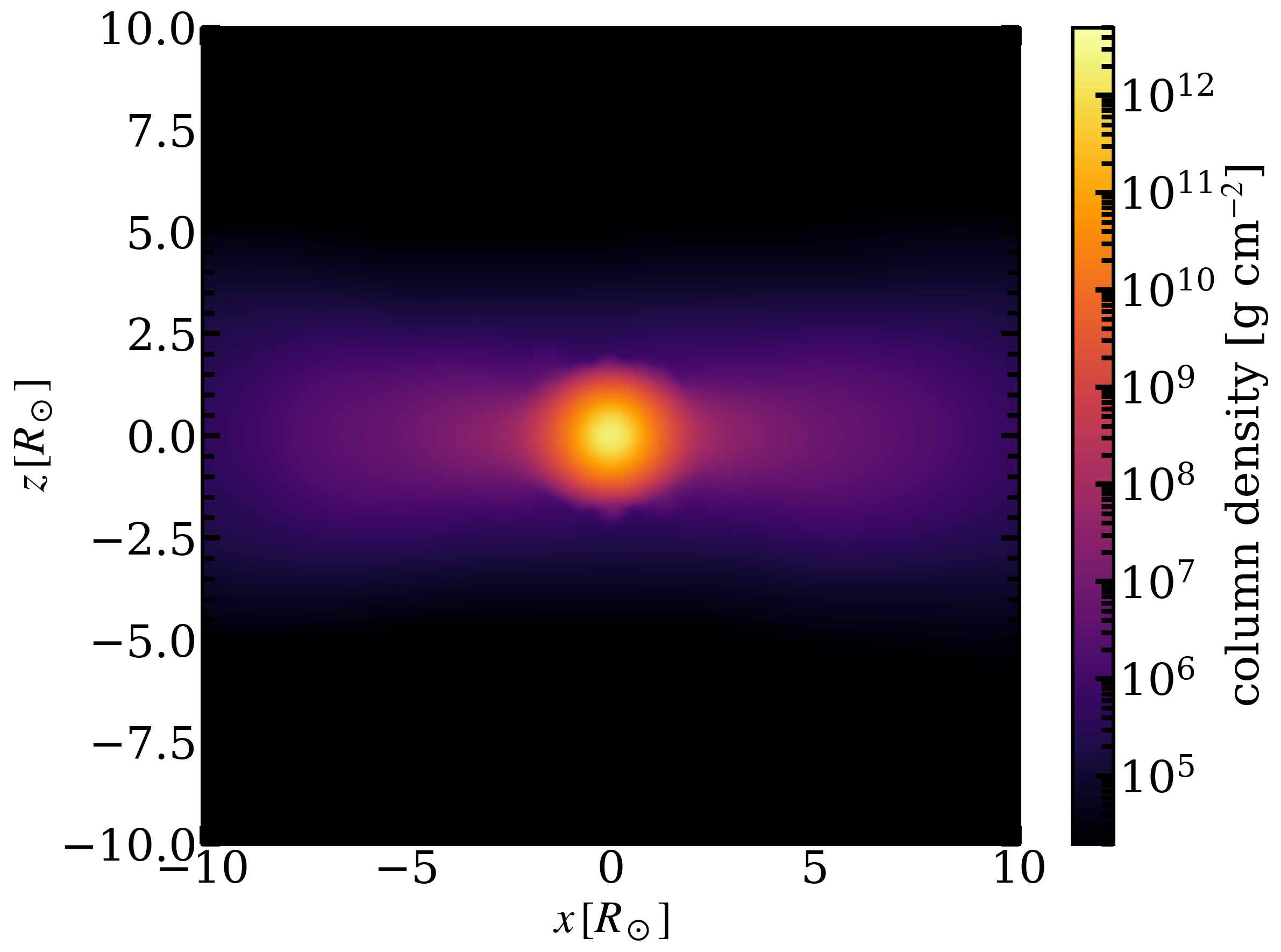} 
    \caption{A density rendering of the $3M_\odot$ ZAMS star at $\Omega/\Omega_\star=0.85$, demonstrating that for $\Omega>\Omega_{\rm crit}$, the star loses some fraction of its mass, that forms a rotationally supported disk in its equatorial plane. } 
    \label{fig:ZAMS3-disk}
\end{figure}

Figure~\ref{fig:ZAMS3-densities} shows a similar comparison for a $3M_\odot$ ZAMS star rotating at $\Omega/\Omega_\star \in \{ 0.75, 0.80, 0.85 \}$. For the subcritical values $\Omega/\Omega_\star=0.75$ and $0.80$, the star expands and reaches an equilibrium state that is in good agreement with the analytical prediction. As demonstrated in the top and middle right panels of the figure, the numerically relaxed density profile tracks the analytical prediction over roughly three orders of magnitude. Near the surface, the simulated density profile becomes shallower than the model and extends to slightly larger radii for $\Omega/\Omega_\star=0.80$. Since the outer envelope of high mass stars is extremely tenuous, surface layers contain only a small fraction of the total mass. Resolving the outermost layers to a higher precision requires a substantially larger particle number. However, since the mass contained in this region is negligible, the discrepancy does not have a significant impact on the global structure of the star or on the results presented here. For $\Omega/\Omega_\star=0.85$, the angular velocity exceeds $\Omega_{\rm crit} \simeq 0.82\,\Omega_{\star}$ for this star. In this case, the outer layers of the envelope continue to expand, and the system does not attain an equilibrium. Figure~\ref{fig:ZAMS3-disk} shows a density rendering of the $3M_\odot$ ZAMS star at $\Omega/\Omega_\star=0.85$, relaxed for $\sim 20$ dynamical times. Since $\Omega>\Omega_{\rm crit}$, the outer layers of the star become gravitationally unbound, but retain the angular momentum to form a centrifugally supported disk in the equatorial plane of the star. The remaining star relaxes to a configuration rotating at or below its critical rate.

\section{Discussion}
\label{sec:discussion}

\subsection{Generality of the equilibria and critical rotation rate and comparison to the Roche model}
\label{sec:universality}
The adiabatic spin-up model developed in Sections \ref{sec:spherical} and \ref{sec:perturbations} starts with an initially non-rotating star, imparts to it a uniform angular velocity, and establishes the time-dependent spherically symmetric (Section \ref{sec:spherical}) and aspherical ($\propto Y^{0}_{2} = 1-3\cos^2\theta$; Section \ref{sec:perturbations}) responses of the star to that imparted rotation. This decomposition arises naturally from the fact that the centrifugal potential can be similarly decomposed into a spherically symmetric term and an angle-dependent one, and is -- for the spherically symmetric state in particular -- distinct from the series expansion in $\Omega^2$ adopted in \citet{chandrasekhar33}. 

For both the spherically symmetric and aspherical responses there exists an equilibrium state, which we identify as the one about which the system oscillates and is thus non-zero in a time-averaged sense. The spherically symmetric equilibrium state stops existing (i.e., solutions cannot be found that simultaneously satisfy the surface boundary conditions and regularity conditions at the center of the star; see Section \ref{sec:equilibrium}) for $\Omega > \Omega_{\rm crit}$, where $\Omega_{\rm crit}$ is dependent on the stellar properties for $M_{\star} \lesssim 1 M_{\odot}$, varying from $\sim 0.64 \,\Omega_{\star}$ for very low-mass stars ($M_{\star} \lesssim 0.4 M_{\odot}$, which are effectively polytropic) to $\sim 0.76 \,\Omega_{\star}$ for $M_{\star} = 1 M_{\odot}$. However, the dependence on stellar properties is considerably weaker for higher-mass stars, satisfying $\Omega_{\rm crit} \simeq \left(0.8\pm 0.02\right) \Omega_{\star}$ for $1 M_{\odot} \le M_{\star} \le 15 M_{\odot}$, at all ages along the main sequence, and approximately accounting for the softening of the equation of state due to radiation pressure; see Figures \ref{fig:mesa-M-vs-Omegacrit} and \ref{fig:omegacr_gammaEdd}. This critical angular velocity was derived under the assumption of entropy conservation from the irrotational star to the rotating one in a time-averaged sense. However, because the time dependence can be recovered with the eigenmodes of the equilibrium state (Section \ref{sec:sphmodes}), the means by which the star is torqued to $\Omega$ is irrelevant. Thus, while instantaneously torquing the star to $\Omega$ represents a simplified thought experiment that motivates the model and is trivial to implement numerically (Section \ref{sec:hydro}), it does not affect the equilibrium spherically symmetric solution. 

Similarly, the equilibrium aspherical distortion of the star seemingly relied on the fact that the star was torqued to $\Omega$ at $t = 0$, specifically in the form of the right-hand side of Equation \eqref{pert2}: the factor of $1/\sigma$ arises from the Laplace transform of the implicit Heaviside function that characterizes the time dependence of the centrifugal barrier. However, any additional time dependence in $\Omega$ can always be incorporated in such a way that the amplitudes of the time-dependent contributions approach zero in the limit that $t \rightarrow \infty$, and those time-dependent contributions can therefore be written as a Fourier series that (therefore) does not contribute to the time-averaged state. The equilibrium aspherical stellar distortion is thus similarly independent of how the star reaches its uniform angular velocity profile, and near $\Omega_{\rm crit}$ satisfies $R_{\rm equator}/R_{\rm polar} \simeq 4/3$ for stars with masses $\gtrsim 1 M_{\odot}$, independent of stellar mass and age; see the discussion around Equation \eqref{Requator} and the right panel of Figure \ref{fig:DeltaJ}.

While the equilibria attained by the star do not depend on the means by which the imparted angular velocity is achieved, the same is clearly not true of the time-dependent response. A caveat associated with the generality of the equilibria is that the time-averaged contribution to the kinetic energy must not significantly modify the total binding energy of the star or the entropy profile -- whatever the mechanism may be that acts to torque the star on whichever timescale. The simulations performed in Section \ref{sec:hydro} cannot address this aspect of the solutions, as they exactly conserve entropy in a Lagrangian sense by virtue of the employed equation of state. The kinetic energy could also be especially important for the high-mass stars, as the eigenmode coefficients $C_{\rm n}$ for the p-modes of these stars satisfy $|C_{\rm n}| > 1$; see Figure \ref{fig:Cnstars} in Appendix \ref{sec:appendix}. Thus, even though the equilibrium aspherical distortion is small because of the precise cancellation of the modes near the stellar surface, the time-dependent aspherical response will reach large amplitudes and in a highly stochastic way (i.e., the time-dependent coefficients in the sum in Equation \ref{eigensum} will not produce the same near-exact cancellation among the modes as is obtained from Equation \ref{freq}). 

The ASUM therefore predicts $\Omega_{\rm crit} \simeq 0.8 \,\Omega_{\star}$ and $R_{\rm equator}/R_{\rm polar} = 4/3$ at $\Omega_{\rm crit}$ over a wide range of stellar mass and age. The only other models of which we are aware that provide an upper limit to the rotation rate of a star are the Roche prescription, which assumes that a star is rigidly rotating and that the gravitational potential is unmodified by the rotation, and the generalized ellipsoidal models (see the discussion in the Introduction \ref{sec:intro}). The Roche-predicted ratio of equatorial to polar radii at critical rotation is
\begin{equation}
    \frac{R_{\rm equator}}{R_{\rm pole}} = \frac{3}{2} \label{ReqRoche}
\end{equation}
while the critical rotation rate itself is 
\begin{equation}
    \Omega_{\rm crit, Roche} = \sqrt{\frac{GM_{\star}}{R_{\rm equator}^3}} 
    \Rightarrow \,\,\, \frac{\Omega_{\rm crit}}{\Omega_{\star}} = \sqrt{\frac{8}{27}} \simeq 0.54, \label{omegacritroche}
\end{equation}
while the ellipsoidal models generally predict smaller critical rotation rates and larger $R_{\rm equator}/R_{\rm polar}$. The ASUM predictions go in the other direction: it predicts a substantially larger maximum rotation rate in units of $\Omega_{\star}$ but a smaller ratio $R_{\rm equator}/R_{\rm pole}$. 

That there are substantial differences between these model predictions is not surprising, not least because the Roche model is not a solution to the fluid equations. The simulations of partial disruptions of high-mass and rapidly rotating stars performed in \citet{bandopadhyay26} also clearly violate the Roche criterion (and, therefore, the generalized ellipsoidal models in \citealt{lai93}), i.e., it was already indirectly shown to be especially inaccurate for massive stars in that work and the results of the simulations in Section \ref{sec:hydro} reinforce this inaccuracy directly. One simple possibility for the origin of the difference in $\Omega_{\rm crit}$ between the two models is that the spherically symmetric response of the star -- from which $\Omega_{\rm crit}$ is derived -- only contains $2/3$ of the centrifugal force, with the other $1/3$ contributing to the aspherical response, while the Roche model equates the centrifugal force at the equator (i.e., absent the factor of $2/3$) to the self-gravitational potential. One might therefore very naively suggest that the $\Omega_{\rm crit}$ from this model would be $\sim 3/2$ larger than that from the Roche prescription, and indeed $3/2\times\sqrt{8/27} \simeq 0.8$. 

On the other hand, the same reasoning\footnote{We acknowledge that even referring to this as ``reasoning'' is probably going a bit far, as one could argue that multiplying by $3/2$, as opposed to $\sqrt{3/2}$, as would be appropriate for the angular velocity in relation to the centrifugal force, is already questionable.} does not apply to the lower-mass stars, nor does it explain the smaller ratio of $R_{\rm equator}/R_{\rm pole}$. Another possibility is the modification to the gravitational field of the star as imparted by the rotation, for while the Eulerian perturbation to the gravitational potential is small (see the left panel of Figure \ref{fig:DeltaJ}), the same is not true for the Lagrangian perturbation, which is augmented by the factor $r_{\rm eq}d\Phi_0/dr_0$. The equilibrium radial displacement reaches $\sim 10\%$ near the critical rotation rate, such that the Lagrangian perturbation to the gravitational field is more important than the Eulerian one. The increased gravitational field would simultaneously increase the maximum-achievable stellar rotation and resist rotational flattening, which agrees with the trend of the ASUM predictions relative to the Roche model. However, since $\Omega_{\rm crit}$ is derived from the spherically symmetric response of the star, the aspherical correction to the gravitational field is only indirectly responsible for these differences.

\begin{figure}
  \hspace{-.3in} 
 \includegraphics[width=0.58\textwidth]{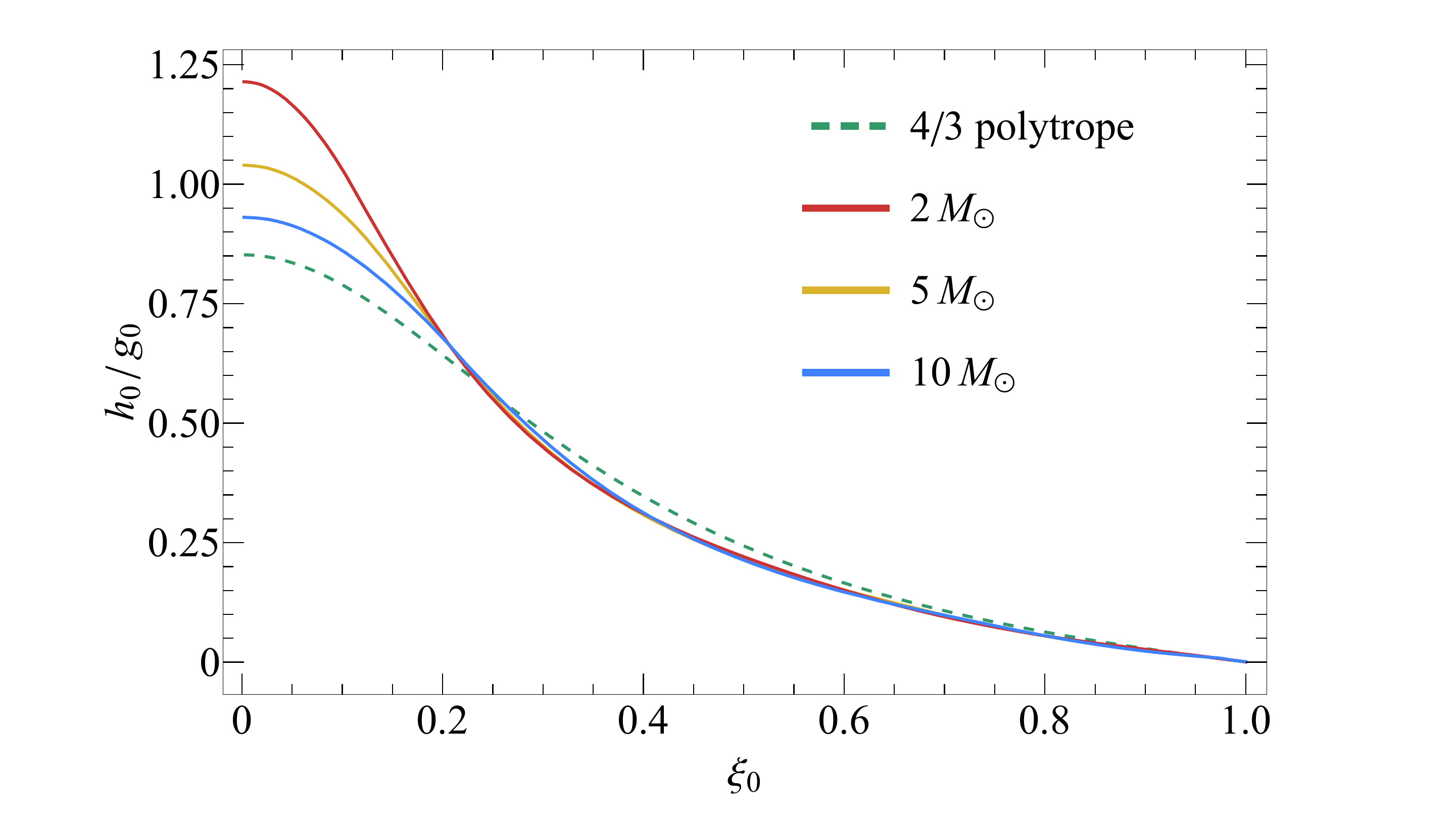}
    \caption{The square of the dimensionless sound speed (modulo the adiabatic index $\Gamma$) for the high-mass stars indicated in the legend, as well as a $4/3$ polytrope. That these display nearly identical behavior throughout the majority of the star by volume is the origin of the universality of the critical rotation rate, $\Omega_{\rm crit} \simeq 0.8 \, \Omega_{\star}$, for high-mass stars.}
    \label{fig:h0_on_g0}
\end{figure}

Independent of its origin, the insensitivity of $\Omega_{\rm crit}$ to the stellar properties for high-mass stars is likely and simply a reflection of the fact that higher-mass stars are hot and radiative throughout most of their envelopes, implying that the functional forms of $h_0/g_0$ for such stars are similar to one another (as is $m_0$, being $\sim 1$; note that it is only $h_0/g_0$, $m_0$, and $\Gamma$ that enter into Equation \ref{xieqeq}, which establishes $\omega_{\rm crit} = \Omega_{\rm crit}/\Omega_{\star}$). It is also reasonable to suspect that it is the outer regions of the star that most predominantly establish $\Omega_{\rm crit}$, as it is at the surface that the boundary conditions are imposed. In support of this suggestion, Figure \ref{fig:h0_on_g0} shows $h_0/g_0$ for three high-mass stars and a $4/3$ polytrope, all of which are functionally nearly identical at dimensionless radii $\xi_0 \gtrsim 0.2$.

\subsection{Higher-order spherically symmetric terms}
\label{sec:high-order}
The obvious approach to modeling stellar rotation treats the angular velocity as a perturbation on top of the non-rotating stellar configuration, such that the influence of the rotation on the star is a series in $\Omega^2$, independent of the angular structure of those perturbative terms \citep{chandrasekhar33}. Instead, here we used the fact that the centrifugal barrier in the radial momentum equation can be first decomposed into a spherically symmetric component and another that is $\propto Y^{0}_{2} = 1-3\cos^2\theta$. It follows that, if one decomposes the Lagrangian response of the fluid elements (to the imparted rotation) in terms of a spherically symmetric component and another that incorporates the angular dependence, one can identify the equation of motion for the spherically symmetric component without ever explicitly invoking the smallness of $\omega = \Omega/\Omega_{\star}$. It is for this reason that one can analyze the impact of order-unity $\omega$ on a star and its spherically symmetric eigenmodes. Because the $\theta$-momentum equation is only satisfied to order $\omega^2$, the aspherical distortion of the star can only be self-consistently modeled as a series in $\omega^2$ and relative to the non-rotating star, analogously to standard stellar perturbation theory.

Because the aspherical terms must be modeled perturbatively, there are still higher-order corrections -- scaling as $\omega^4$ to lowest order -- to the spherically symmetric state that are not included in the analysis in Section \ref{sec:spherical}. These terms arise from the nonlinear couplings of the aspherical corrections to themselves and to the centrifugal barrier. For example, the centrifugal term in the radial momentum equation becomes
\begin{multline}
    -\Omega^2r^2\sin^2\theta \\
    =-\Omega^2r_{\rm s}^2\left(1+\frac{2 r_1}{r_{\rm s}}\right)\left(\frac{2}{3}+\frac{1}{3}\left(1-3\cos^2\theta\right)\right),
\end{multline}
such that the angular dependence of the product of the $r_1$ term and the second term in the second set of parentheses (i.e., the $\ell = 2$ contribution to $\sin^2\theta$) is
\begin{equation}
    \left(1-3\cos^2\theta\right)^2 = A+B Y^{0}_{2}(\theta)+CY^{0}_{4}(\theta),
\end{equation}
with $A = 4/5$ (which comes from letting $Y^{0}_2 = 1-3\cos^2\theta$ and $Y^{0}_{4} = 3-30\cos^2\theta+35\cos^4\theta$). The angle-independent term in this expression therefore couples the aspherical distortion of the star to the spherically symmetric state, which thus modifies equilibrium solution and the maximum-attainable rotation rate of the star. 

The equilibrium spherically symmetric solution and the prediction for $\omega_{\rm crit}$ are therefore only accurate and self-consistent if these additional terms are small.\footnote{This statement obviously applies to any solution that is based on a series expansion, not just the one presented here.} That these terms are indeed small follows from the fact that a) the predicted $\omega_{\rm crit}$ satisfies $\omega_{\rm crit} \lesssim 0.8$ for all stars, such that their fourth-order nature automatically reduces them to $\lesssim (0.8)^4 \sim 0.4$ in magnitude, and b) the aspherical distortion (i.e., after removing the $\omega^2$ dependence) itself is small, with the equilibrium radial displacement satisfying $f_{\rm r, eq} \lesssim 1/6$ at the stellar surface and reaching smaller values in the stellar interior; see Figure \ref{fig:freq}. We would therefore expect the higher-order couplings of the centrifugal and aspherical terms (and the nonlinear couplings of the aspherical terms to themselves) to contribute to the spherically symmetric state at the $\sim 1\%$ level, and while we have not performed the calculation directly -- it is outside the scope of the present investigation -- the hydrodynamical simulations in Section \ref{sec:hydro} support this conclusion.

While these higher-order corrections are probably not important in modifying the spherically symmetric state or the critical rotational velocity, they could play a role in establishing the precise degree of rotational flattening obtained by the star very near $\omega_{\rm crit}$, although -- and as shown by the simulations in Section \ref{sec:hydro} -- the expulsion of material near the equator as $\omega_{\rm crit}$ is reached makes the definition of rotational flattening ambiguous anyway. They could also be important for relating the polar radius to the original stellar radius (also near $\omega_{\rm crit}$), and -- when considered alongside the time dependence of the spherically symmetric eigenmodes -- they could generate resonances between the aspherical modes of the star and its spherical modes at substantially smaller values of $\omega$ (than $\omega_{\rm crit}$). Such parametric-type instabilities could be related to the production of mass ejection episodes in only moderately rapidly rotating stars, and we discuss this possibility in the context of Be stars in the next subsection.

\subsection{Implications for Be stars}
\label{sec:Be-stars}
Be-stars represent a subclass of B-type stars that exhibit rapid rotation and a ``decretion disc,'' which consists of material ejected from the stellar surface that is subsequently rotationally supported, and these discs are typically transient; see \citet{slettebak79, porter03, rivinius13, rivinius26} for an overview of the observations and theoretical models of these systems, see, e.g., \cite{fremat05, mcswain08, marsh12, wade16, baade18, bodensteiner20, balona21, el-badry21, bartz22, kalari25, radley25, bartz26} for relatively recent observational advances, and see, e.g., \citet{okazaki01, townsend04, nixon20, overton26, rubio26} for relatively recent theoretical advances. 

Given the results presented here, one possibility for the physical origin of the Be phenomenon is that such stars are already rotating near $\Omega_{\rm crit}$, with the inner regions rotating supercritically but with near-surface differential rotation that stabilizes the star (see Section \ref{sec:non-uniform}). Over time, viscous processes (mediated by, e.g., magnetic fields or radiation) attempt to bring the surface layers into uniform rotation, which results in the ejection of those layers and a new, sub-uniform rotation profile near the (new) stellar surface. The simulations in Section \ref{sec:hydro} of supercritically rotating stars exhibit this behavior; see Figure \ref{fig:ZAMS3-disk}. The process then repeats on the timescale appropriate to the viscous processes in the star. 

A potential issue with this interpretation is that many Be-stars are putatively observed to be rotating sub-critically, even according to the Roche criterion,\footnote{Note that \citet{overton26} write, ``The breakup spin rate is $\Omega_{\rm b} = \sqrt{GM_{\star}/R_{\star}^3}$, where $M_{\star}$ is the mass of the star and $R_{\star}$ is the radius of the star. Distributions of Be star rotation rates tend to peak between 70 and 80 percent of the breakup rate \citep{porter96}.'' If this were true, then our model precisely predicts this value, i.e., $0.8\sqrt{GM_{\star}/R_{\star}^3}$ is the breakup velocity for high-mass stars that results from the ASUM. However, the critical rotational velocity is not often defined as $\Omega_{\rm b}$, or $\Omega_{\star}$ in our terminology, but $0.54\,\Omega_{\star}$ -- the value that arises from the Roche model. Indeed, \citet{porter96} unequivocally states $v_{\rm crit} = \sqrt{2/3 \times GM_{\star}/R_{\star}}$, with $R_{\star}$ the polar radius.} i.e., $\Omega \ll 0.54 \,\Omega_{\star}$ (e.g., \citealt{rivinius13}). In terms of the rotational velocity at the equator and assuming the Roche model, $v_{\rm crit, Roche} = \sqrt{GM_{\star}/R_{\rm equator}} = 0.816 \sqrt{GM_{\star}/R_{\star}}$, while with $R_{\rm equator} \simeq 4R_{\star}/3$ the ASUM predicts $v_{\rm crit, ASUM} \simeq 0.866 \sqrt{GM_{\star}/R_{\star}}$. Early observations \citep{slettebak79} found that Be stars rotate at $\simeq 0.8 \, v_{\rm crit, Roche} \simeq 0.65 \sqrt{GM_{\star}/R_{\star}}$, or $\simeq 0.75 \, v_{\rm crit, ASUM}$. 

On the other hand, if differential rotation is responsible for stabilizing the star prior to its ejection of mass, then it is perhaps not surprising that observations -- which probe the surface layers -- recover sub-critical rotation rates. Gravity darkening may also confound the interpretation of the observations, as the equatorial and rotationally extended regions contribute less to the emission (\citealt{stoeckley68, townsend04, fremat05} and references therein). Indeed, \citet{townsend04} show that the effects of gravity darkening imply that there is very little dependence on equivalent emission line widths for rotation rates above $\sim 0.8 \, v_{\rm crit, Roche}$, and hence Be stars may be rotating very close to the critical rotation rate but in a way that is observationally untestable (via the equivalent line widths; see \citealt{stoeckley68} for the original discussion of this point and similar conclusions to \citealt{townsend04}). \citet{townsend04} also show that near-critical rotation renders the star brighter or redder (in an inclination-angle-dependent way; see the references in that paper for earlier works on this phenomenon), and that such trends are reflected in observations of Be stars (\citealt{zorec91}; see also \citealt{radley25} for more recent analyses and alternative interpretations of such trends). They go on to argue (effectively invoking Occam's Razor) that there is no apparent reason for $0.8 \, v_{\rm crit, Roche}$ to be special in terms of ejecting material from the stellar surface, and that a simpler interpretation is that these stars are, in fact, rotating very near critical but unobservably so.

As also noted by \citet{townsend04}, perhaps the most direct way to assess the criticality of Be star rotation rates (see their discussion for other, less direct, possibilities that are not as plagued by the insensitivity of line widths to rapid stellar rotation) is through direct imaging and the correspondingly direct measure of the equatorial and polar radii of the star. This method is obviously (and unfortunately) limited to the most nearby sources, but this is also where the ASUM predictions could suggest near-criticality while the Roche model would not. For example, \citet{domiciano03} found through interferometric measurements that Archenar exhibits a rotational flattening of $R_{\rm equator}/R_{\rm pole} \simeq 1.56$, but later revised this value to $R_{\rm equator}/R_{\rm pole} \simeq 1.30$ \citep{domiciano14}. The latter would be deemed sub-critical via the Roche condition, while it is effectively at maximum according to the ASUM, supporting the conclusion that the Be phenomenon is related to the very-near-critical rotation rates maintained by the star. 

Nevertheless, subcritical rotation may be present in some fraction of Be stars, and some other mechanism -- but still presumably related to rapid rotation in some way -- may be responsible for the Be phenomenon in that fraction. Observations also find that many Be stars possess substantial and temporally clear sinusoidal variability in their lightcurves, with periodograms exhibiting enhanced power in multiple ``bands'' and therefore suggesting that they are oscillating with contributions from multiple modes \citep{rivinius98, rivinius01, bartz22}. In some cases these modes have been interpreted as $g$-modes (at lower frequencies, $\lesssim 0.5-few$ d$^{-1}$) and $p$-modes (at higher frequencies, $\gtrsim few$ d$^{-1}$) associated with nonradial pulsations \citep{bartz22}. This has led to the overarching conclusion that stellar pulsations are in some way related to the production of the disc, but see \citet{nixon20} for an alternative interpretation that invokes small-scale surface magnetic fields. 

The nature of stellar oscillations in rotating stars has a deep and rich history, e.g., \citet{papaloizou78, unno89, bildsten96, ushomirsky98}, and is fundamentally different from the analysis in Section \ref{sec:perturbations} that used the modes of the background (non-spinning) star. Specifically, we modeled the aspherical impact of the rotation itself on the properties of the star, which necessitates the usage of the eigenmodes appropriate to the non-rotating state. In contrast, and given the equilibrium rotating state, one can ask how perturbations imposed to that rotating state evolve with time. Such perturbations may be in no way related to the rotation itself, and hence it is inadequate to simply discard all rotationally induced terms that may modify the eigenmodes describing the aspherical oscillations, i.e., the aspherical oscillation modes are not restricted to those of the non-rotating star. To leading order in $\Omega/\Omega_{\star}$ and when the star possesses azimuthal (i.e., non-zero $\partial/\partial\phi$) perturbations and the non-rotating stellar eigenfrequencies are much larger than $\Omega$, the modes are split in a way that varies linearly with $\Omega$ and the azimuthal spherical harmonic mode number, $m$; the closely clustered peaks in the periodograms in \citet{bartz22} could be indicative of such splittings. When the eigenmode frequency is less than $\Omega$ it is no longer correct to treat the rotation as acting perturbatively on the mode frequencies, and a new branch of low-frequency modes -- the $r$-modes \citep{papaloizou78} -- characterizes the eigenvalues, those modes having frequencies comparable to the rotation rate itself. 

It is less clear how rapid rotation modifies the aspherical mode frequencies when the quadratic terms are retained. The spherical modes analyzed in Section \ref{sec:sphmodes} are significantly reduced in frequency as the critical rotation rate is reached\footnote{We note that the analysis in Section \ref{sec:sphmodes} treats the angular velocity as strictly uniform, such that the perturbations to the angular velocity are also set to zero. It could be more physical, or at the very least interesting, to maintain the perturbations to the angular velocity, which would modify the eigenvalues in a way that reflects the generation of differential rotation in the perturbations to the angular velocity. We defer a more detailed investigation of this point to future work.}, and it is possible that a similar effect arises for the aspherical modes; this idea is plausible (or at least not totally implausible) from the fact that the increase in the oscillation timescales of the spherically symmetric modes is larger than would be obtained by measuring the frequency with respect to the rotation-induced and increased stellar radius (see the discussion in Section \ref{sec:mesa-app} in the context of Figure \ref{fig:sph-modes}). This would also explain why the observed mode frequencies of $\sim 0.5-3$ d$^{-1}$ are so deep into the g-mode part of the eigenvalue spectrum: the f-mode frequency of the high-mass stars analyzed here tends to satisfy $\sigma_{\rm f} \sim 3.5 \sqrt{GM_{\star}/R_{\star}^3}$ (see Appendix \ref{sec:appendix}), and taking $M_{\star} = 10 M_{\odot}$ with $R_{\star} = 5.5 R_{\odot}$ (e.g., Table 1 in \citealt{townsend04}) yields $\sigma_{\rm f} \simeq 46.5$ d$^{-1}$, and there are many g-modes with frequencies in between this value and those observed at $\sim few$ d$^{-1}$, and it is not clear why only the very low-frequency modes would be preferentially excited. Systematically shifting the mode frequencies to lower values as a byproduct of the rotation would alleviate this tension.

Given the added complexity of the mode structure that is induced by stellar rotation, the Be phenomenon and its relation to the oscillatory modes that are clearly present in their time-domain lightcurves could result from resonances among those modes and corresponding parametric instabilities (i.e., mode coupling between modes with nearly identical frequencies). Such instabilities would build over long timescales (linearly with time), which would mimic the correspondingly long timescales for which disks are absent in some Be systems (e.g., \citealt{rivinius13}). At any rate, the fact that g-modes are preferentially present points to the mode-excitation mechanism being deep in the stellar interior, potentially related to (or, indeed, given by) core convection and its interaction with the radiative zone (e.g., \citealt{press81, goldreich88, shiode13, shiode14}).

\subsection{Implications for repeating partial TDEs}
\label{sec:repeating-TDEs}
In a repeating partial TDE (rpTDE), a star is repeatedly tidally stripped on a bound orbit around a supermassive black hole. Observed candidates include ASASSN-14ko \citep{payne21,payne22}, eRASST J045650 \citep{liu23}, AT2022dbl \citep{lin24,hinkle24,makrygianni25}, AT2020vdq \citep{somalwar25} and AT2021aeuk \citep{sun25}. In addition to losing mass, the star is spun up in a prograde sense due to the tidal torque acting on it. The hydrodynamical simulations of partial TDEs performed in e.g., \citet{bandopadhyay24,sharma24,chen24} show that the surviving core of an initially non-rotating star can be spun up to several tens of percent of its breakup angular velocity $\Omega_\star$. The imparted angular velocity profile is nearly uniform, consistent with the damping of the tidally excited $\ell=2,m=-2$ mode \citep{kochanek92}, and independent of numerical resolution \citep{bandopadhyay24}.

Short-period rpTDE systems have been argued to be formed through the Hills mechanism \citep{hills88}, i.e., the tidal breakup of a tight stellar binary followed by the dynamical capture of a star onto its orbit around the supermassive black hole (e.g., \citealp{cufari22,pan26}). For such tight binaries, the tidal locking frequency is comparable to the breakup angular frequency of the captured star; the captured star is therefore likely to be rapidly rotating at a rate comparable to $\Omega_\star$ when it is placed onto its orbit around the black hole \citep{bandopadhyay26}. In either case, the stellar core in an rpTDE system is expected to be rapidly rotating with a uniform angular velocity that is several tens of percent $\Omega_\star$. The model presented here for the hyrdostatic structure of rapidly rotating stars can be combined with the adiabatic mass-loss model developed in \citealp{bandopadhyay25} to understand the structural changes undergone by a star as it loses mass, and is spun-up. Analyzing the time dependent perturbations to the rotating background state can yield an estimate for the energy imparted to the star, and its survival probability in response to the tidal encounter.

\section{Summary and Conclusions}
\label{sec:summary}
Here we developed an ``adiabatic spin-up model'' (ASUM) to describe the response of a star to imposed rotation, which assumes that fluid elements preserve their entropy (from the non-rotating star) during the process of being torqued to a uniform angular velocity, $\Omega$. The fundamental idea underlying the ASUM is exceedingly simple: by first decomposing the centrifugal barrier into a spherically symmetric term and a term $\propto Y^{0}_{2}(\theta) = 1-3\cos^2\theta$ and decomposing the Lagrangian displacement similarly, a time-dependent equation of motion for the spherically symmetric response can be derived that does not explicitly rely on the smallness of $\omega \equiv \Omega/\Omega_{\star}$, where $\Omega_{\star} = \sqrt{GM_{\star}/R_{\star}^3}$. This equation of motion permits an equilibrium state, being the one about which the system oscillates in a time-averaged sense, and we showed that there is a maximum angular velocity, $\Omega_{\rm crit}$, above which solutions for the equilibrium state do not exist -- the boundary conditions at the stellar surface and at the center cannot be satisfied simultaneously for $\Omega > \Omega_{\rm crit}$. For lower-mass stars with $0.3 \le M_{\star}/M_{\odot} \le 1.5$ we find $\Omega_{\rm crit}/\Omega_{\star} = 0.64+0.13\left(M_{\star}/M_{\odot}-0.3\right)$ f, while $\Omega_{\rm crit}/\Omega_{\star} = 0.8 \pm 0.02$ for all $M_{\star} > 1.5 M_{\odot}$. These relations hold for all stars along the main sequence at any age, though there is a dependence on the adiabatic index, $\Gamma$, that reduces $\Omega_{\rm crit}$ slightly for higher-mass stars owing to the increasing importance of radiation pressure, e.g., a $15 M_{\odot}$ star has $\Omega_{\rm crit}/\Omega_{\star} \simeq 0.81$ for $\Gamma = 5/3$ and $\Omega_{\rm crit}/\Omega_{\star} \simeq 0.78$ for $\Gamma = 1.58$ (simply assuming the Eddington standard model). These findings therefore suggest that the maximum rotational rate of high-mass main-sequence stars is simply $\Omega_{\rm crit}/\Omega_{\star} \simeq 0.80\pm 0.02$, which is significantly larger than the Roche value of $0.57\,\Omega_{\star}$.

We analyzed the spherically symmetric modes that accompany the equilibrium state, showing that their frequencies decline with increasing angular velocity. We also derived the equilibrium aspherical distortion of the star (\ref{sec:perturbations}), but only to order $\omega^2$, finding that the maximum degree of rotational flattening of high-mass stars is $R_{\rm equator}/R_{\rm pole} \simeq 1.33$ -- significantly smaller than the Roche value of $1.5$. The three-dimensional hydrodynamical simulations performed in Section \ref{sec:hydro} support these results, demonstrating that when the star is torqued beyond $\Omega_{\rm crit}$ an equatorial disc of material is expelled, while below $\Omega_{\rm crit}$ the star relaxes to an equilibrium configuration that is in good agreement with the predictions of Section \ref{sec:spherical} and \ref{sec:perturbations}. The time-dependent response of the star to being adiabatically torqued is recovered from the equilibrium state and the eigenmodes, and depends on the means by which the star is torqued, though the equilibria do not. We also did not consider the effects of the rotation on the stellar structure, which itself has a long and detailed history (e.g., \citealt{maeder00} and references within), but the limiting rotation of $0.80\,\Omega_{\star}$ only relies on the radiative nature of the stellar envelope (see the discussion in Section \ref{sec:universality}) and is therefore generally applicable.

We discussed the implications of our results in the context of Be stars \ref{sec:Be-stars} and repeating partial tidal disruption events \ref{sec:repeating-TDEs}, suggesting that the Be phenomenon may be related to near-critical rotation. This interpretation is supported by relatively recent observations of the Be star Archenar, which has a directly imaged \citep{domiciano14} rotational flattening of $R_{\rm equator}/R_{\rm pole} \simeq 1.3$ -- in good agreement with the maximum-possible rotational flattening predicteed by the ASUM. It is thus possible that Be stars are rotating near-maximally, but with a near-surface layer that is differentially rotating (and sub-critical) that is over time viscously brought into corotation and thus generating the outburst. Additional simulations that are designed to test this possibility represent an interesting area of future work.

Finally, rapid rotation represents a central feature of many other astrophysical objects not discussed at length in Section \ref{sec:discussion}, including stellar binaries, high-mass X-ray binaries (e.g., \citealt{remillard06}, massive planets formed from protoplanetary discs (e.g., \citealt{kratter16}), compact objects (e.g., \citealt{lorimer08}), and core-collapse supernovae (i.e., during the formation of such compact objects and the possible production of long gamma-ray bursts; e.g., \citealt{woosley06}). A particularly interesting possibility is whether a (general) relativistic generalization of the spherically symmetric state presented in Section \ref{sec:spherical} could be constructed, which would address the influence of strong gravity on these results, which is clearly relevant to rapidly rotating neutron stars (and, to a lesser extent, white dwarfs). The critical rotation rates of systems for which the effective adiabatic index is significantly softer, as is appropriate to white dwarfs and neutron stars as they approach their upper mass limits, can also be assessed with the ASUM. These areas, as well as a deeper assessment of the rotating-star eigenmodes and more physically realistic simulations of critically rotating stars, will be the subject of future investigations.

\section*{Acknowledgements}
We thank Chris Nixon for valuable conversations that added to the quality of this paper. AI was not used in any way to produce the results in this manuscript, nor was it used to produce the words describing those results. E.R.C.~acknowledges support from NASA through the Astrophysics Theory Program, grant 80NSSC24K0897. A.B.~acknowledges support from NASA through the FINESST program, grant 80NSSC24K1548, and from Syracuse University through the Syracuse University Research Excellence (SURE) Dissertation Grant. 

\bibliographystyle{aasjournal}
\bibliography{references}

\appendix
\section{Determination of the eigenvalues and coefficients}
\label{sec:appendix}
Here we describe the method used to determine the eigenmodes of the {\sc mesa} progenitors and the coefficients $C_{\rm n}$ in the eigenmode expansion of the equilibrium Lagrangian displacement, where the eigenmodes satisfy 
\begin{multline}
    \sigma_{\rm n}^2\left({f}_{\rm r, n}-\frac{\partial}{\partial\xi_0}\left[\xi_0^2 {f}_{\perp, \rm n}\right]\right) \\ 
    +\frac{h_0}{g_0}\left(\frac{1}{\xi_0^2}\frac{\partial}{\partial \xi_0}\left[\xi_0^2 {f}_{\rm r, n}\right]-6 {f}_{\perp, \rm n}\right)\frac{\partial}{\partial \xi_0}\ln\left(\frac{h_0}{g_0^{\Gamma}}\right) = 0, \label{eigen1}
\end{multline}
\begin{multline}
    \sigma_{\rm n}^2\xi_0^2 {f}_{\perp, \rm n}+\frac{\Gamma h_0}{g_0}\left(-\frac{1}{\xi_0^2}\frac{\partial}{\partial \xi_0}\left[\xi_0^2 {f}_{\rm r, n}\right]+6 {f}_{\perp, \rm n}\right) \\ 
    +\frac{dj_0}{d\xi_0}{f}_{\rm r, n}+\Delta {j}_{\rm n} = 0, \label{eigen2}
\end{multline}
\begin{equation}
\begin{split}
    &\frac{1}{\xi_0^2}\frac{\partial}{\partial \xi_0}\left[\xi_0^2\frac{\partial\Delta {j}_{\rm n}}{\partial \xi_0}\right]-\frac{6}{\xi_0^2}\Delta {j}_{\rm n} \\
    &\quad \quad =\left(-\frac{1}{\xi_0^2}\frac{\partial}{\partial \xi_0}\left[\xi_0^2 g_0 {f}_{\rm r, n}\right]+6 g_0 {f}_{\perp, \rm n}\right), \label{eigen3}
\end{split}
\end{equation}
and the surface boundary conditions
\begin{equation}
\begin{split}
   & {f}_{\rm r, n}(1) = 1, \\
   &\Delta{j}_{\rm n}(1) = J_{\rm n}, \\
   &\frac{d\Delta{j}_{\rm n}}{d\xi_0}\bigg{|}_{\xi_0 = 1} = -3J_{\rm n}, \\
   & {f}_{\perp, \rm n}(1) = -\frac{1}{\sigma_{\rm n}^2}\left(J_{\rm n}+\frac{dj_0}{d\xi_0}\bigg{|}_{\xi_0 = 1}\right), \label{surfbcs}
\end{split}
\end{equation}
It is well known that the eigenvalues (strictly speaking $\sigma_{\rm n}^2$) appropriate to stellar oscillations are purely real (e.g., \citealt{hansen04}), and the eigenfunctions satisfy the additional boundary conditions 
\begin{equation}
    f_{\rm r, n}(\xi_0 = 0) = 0, \quad \Delta j_{\rm n}(\xi_0 = 0) = 0. \label{eigenbcs}
\end{equation} 
These additional constraints are only upheld for certain values of $\sigma_{\rm n}$ and $J_{\rm n}$, i.e., it is these two extra boundary conditions that establish the eigenvalues. To numerically determine the $\sigma_{\rm n}$ and $J_{\rm n}$, we follow the method outlined in \citet{coughlin20} and calculate the curves $J_{\rm n}(\sigma)$ that satisfy one or the other boundary condition given in Equation \eqref{eigenbcs} over a range of $\sigma_{\rm n}$ via a single-shooting method: given an arbitrarily chosen $\sigma_{\rm n}$, we use the surface boundary conditions to integrate the equations inward, and determine the $J_{\rm n}$ for which one or the other boundary condition is satisfied. The $\sigma_{\rm n}$ are the intersection points of the curves, which we first evaluate with a brute-force bisection method over a fairly coarse range of $\sigma$. We subsequently use a sequence of Newton-Raphson iterations to determine the eigenvalues to high accuracy.

The coefficients $C_{\rm n}$ are not derived from the eigenmodes, but from the equations for the ``hatted'' functions, being \eqref{pert1} -- \eqref{pert3} multiplied through by $\sigma$, as they depend on the functional form of the centrifugal potential (i.e., the term $\propto \xi_0^2$ on the right-hand side of Equation \ref{pert2}). They can also be recovered from an overlap integral and the orthogonality of the modes \citep{press77}. However, we find that more accurate values (we clarify the meaning of accurate below) are recovered with a variation of the procedure described in \citet{coughlin20}, and note that Equation \eqref{fhateq} implies
\begin{equation}
    C_{\rm n} = \left(\frac{\partial}{\partial \sigma}\left[\frac{1}{\hat{f}_{1}}\right]\bigg{|}_{\sigma = \sigma_{\rm n}}\right)^{-1}. \label{Cderiv}
\end{equation}
Since the eigenvalues are purely real, $\hat{f}_1$ is purely real, and $C_{\rm n}$ is purely imaginary (i.e., the derivative in Equation \ref{Cderiv} can be evaluated along the imaginary axis). \citet{coughlin20} calculated the derivative appearing in this expression numerically by solving Equations \eqref{pert1} -- \eqref{pert3} in the vicinity of the eigenvalues, iterating on $\hat{f}_1$ until the functions satisfy the boundary condition at the origin, and using a finite difference approximation for the derivative. Here we use the following, slightly modified approach: we divide the equations for the hatted functions -- which we reiterate are identical to Equations \eqref{pert1}, \eqref{pert2}, and \eqref{pert3}, but absent the factor of $1/\sigma$ on the right-hand side of Equation \eqref{pert2} -- by $\hat{f}_{1}$, let $\hat{f}_{\rm r}/\hat{f}_1 \rightarrow \hat{f}_{\rm r}$ and similarly for $\hat{f}_{\perp}$ and $\Delta\hat{j}_1$, and subsequently take their derivative with respect to $\sigma$; we also perform the same sequence of operations on the boundary conditions. Upon setting $\sigma = \sigma_{\rm n}$, the right-hand side of Equation \eqref{pert2} is then proportional to $1/C_{\rm n}$ according to Equation \eqref{Cderiv}, but at the expense of introducing the new functions $\partial \hat{f}_{\rm r}/\partial \sigma$, $\partial\hat{f}_{\perp}/\partial\sigma$, and $\partial\Delta\hat{j}_1/\partial\sigma$ (at $\sigma_{\rm n}$). We can thus integrate the differential equations to solve for these functions, and vary $C_{\rm n}$ and $\partial\Delta \hat{j}_1/\partial\sigma (\xi_0 = 1)$ until $\partial \Delta \hat{f}_{\rm r}/\partial \sigma \simeq 0$ and $\partial\Delta j_1/\partial \sigma \simeq 0$ at $\xi_0 \simeq 0$. These values are then determined numerically and analogously to $\sigma_{\rm n}$ and $J_{\rm n}$. 

Given that the eigenvalues are purely real, the $C_{\rm n}$ are purely imaginary, and the eigenvalue equations depend only on $\sigma_{\rm n}^2$, the time-dependent response of the radial displacement is
\begin{equation}
    f_{\rm r, eq}(\xi_0) = \sum_{n} \frac{2 C_{\rm n}}{i |\sigma_{\rm n}|}\left(1-\cos\left(|\sigma_{\rm n}|\tau\right)\right) f_{\rm r, n}(\xi_0), \label{eigensum}
\end{equation}
with equivalent expressions for $f_{\perp}$ and $\Delta j$ but with $f_{\rm r, n} \rightarrow f_{\rm \perp, n}$ and $f_{\rm r, n} \rightarrow \Delta j_{\rm n}$. The $\sigma_{\rm n}$ come in complex-conjugate pairs, and the sum is only over the $\sigma_{\rm n}$ with $\textrm{Im}(\sigma_{\rm n})>0$. This expression is consistent with the initial conditions that there is neither an aspherical displacement nor velocity at $\tau = 0$. The time-averaged, equilibrium displacement is thus
\begin{equation}
    f_{\rm r}(\xi_0,\tau) = \sum_{n} \frac{2 C_{\rm n}}{i |\sigma_{\rm n}|} f_{\rm r, n}(\xi_0), \label{freq}
\end{equation}

The accuracy of the eigenvalues and the coefficients can be assessed by noting that the equations for $\hat{f}_{\rm r}$ etc.~are equivalent to those describing a star to which we impart an initial radial velocity $\partial r_1/\partial \tau = r_0/6\times \left(1-3\cos^2\theta_0\right)$ and angular velocity $\partial\theta_1/\partial\tau = 1/12\times \partial/\partial\theta\left(1-3\cos^2\theta_0\right)$, and hence the eigenfunctions and coefficients must satisfy the identities
\begin{equation}
\begin{split}
    &S_{\rm r}(\xi_0) = \sum \frac{1}{i}|\sigma_{\rm n}|C_{\rm n}f_{\rm r, n}(\xi_0) = \frac{\xi_0}{6}, \\
    &S_{\perp}(\xi_0) = \sum \frac{1}{i}|\sigma_{\rm n}|C_{\rm n}f_{\rm \perp, n} = \frac{1}{12}.
\end{split} \label{identities}
\end{equation}
The degree to which the numerically determined eigenfunctions and coefficients satisfy these identities is a measure of their combined accuracy (but, since the preceding sums contain $|\sigma_{\rm n}|$ as opposed to $1/|\sigma_{\rm n}|$, the number of p-modes required to reconstruct these functions is significantly larger than that required for the equilibrium state). 

\begin{figure*}
    \includegraphics[width=0.495\textwidth]{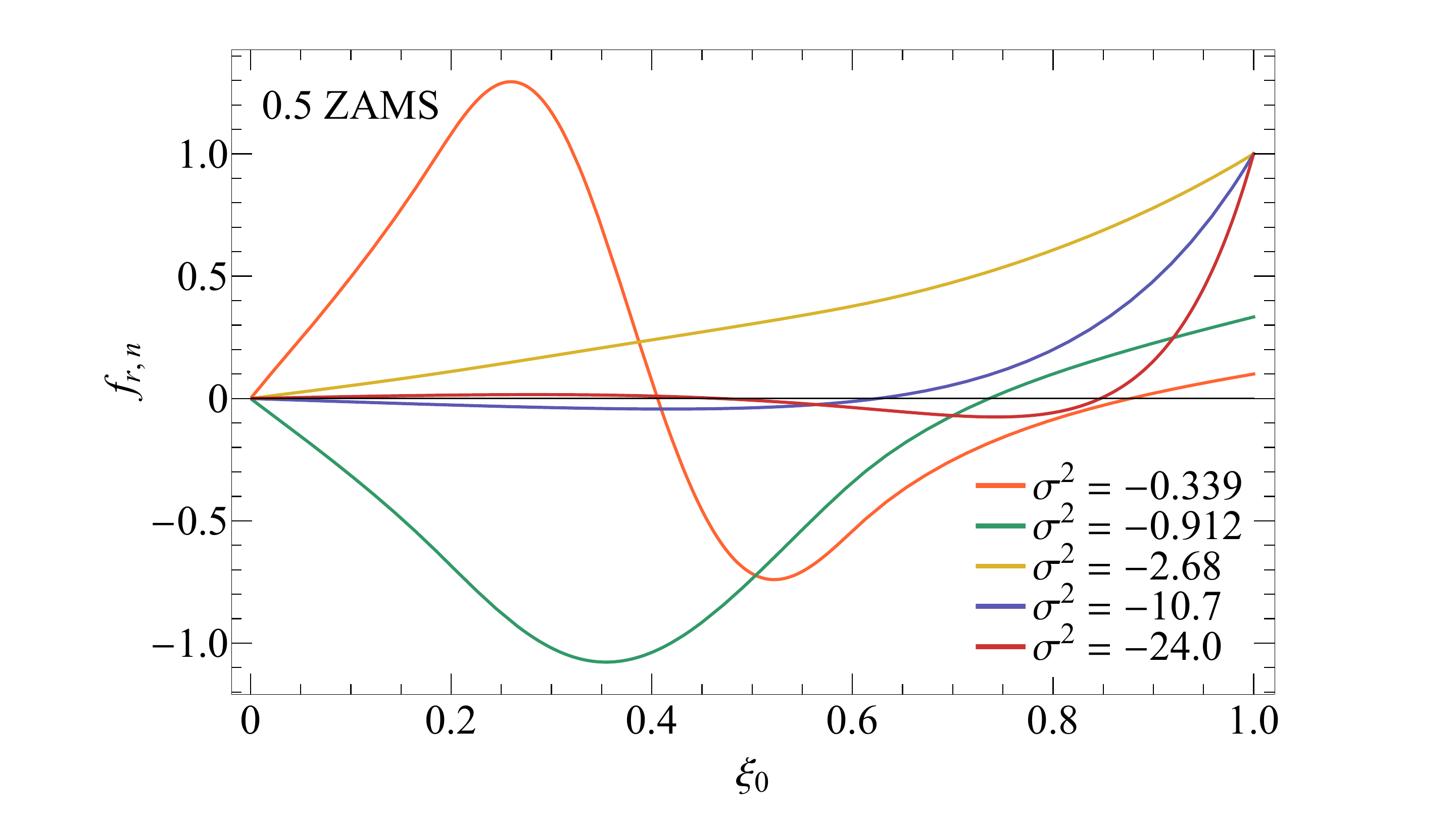}
     \includegraphics[width=0.495\textwidth]{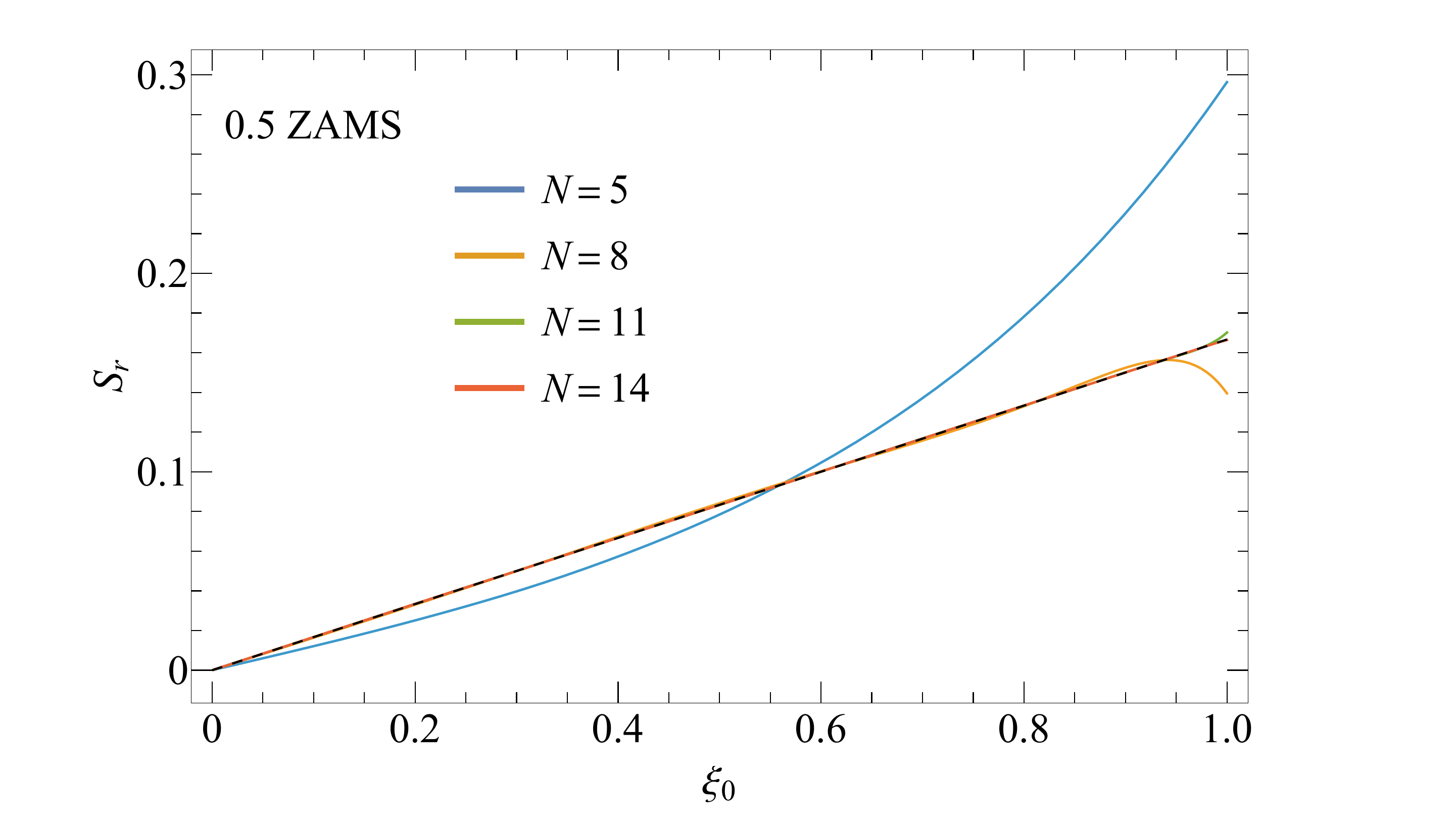}
       \includegraphics[width=0.495\textwidth]{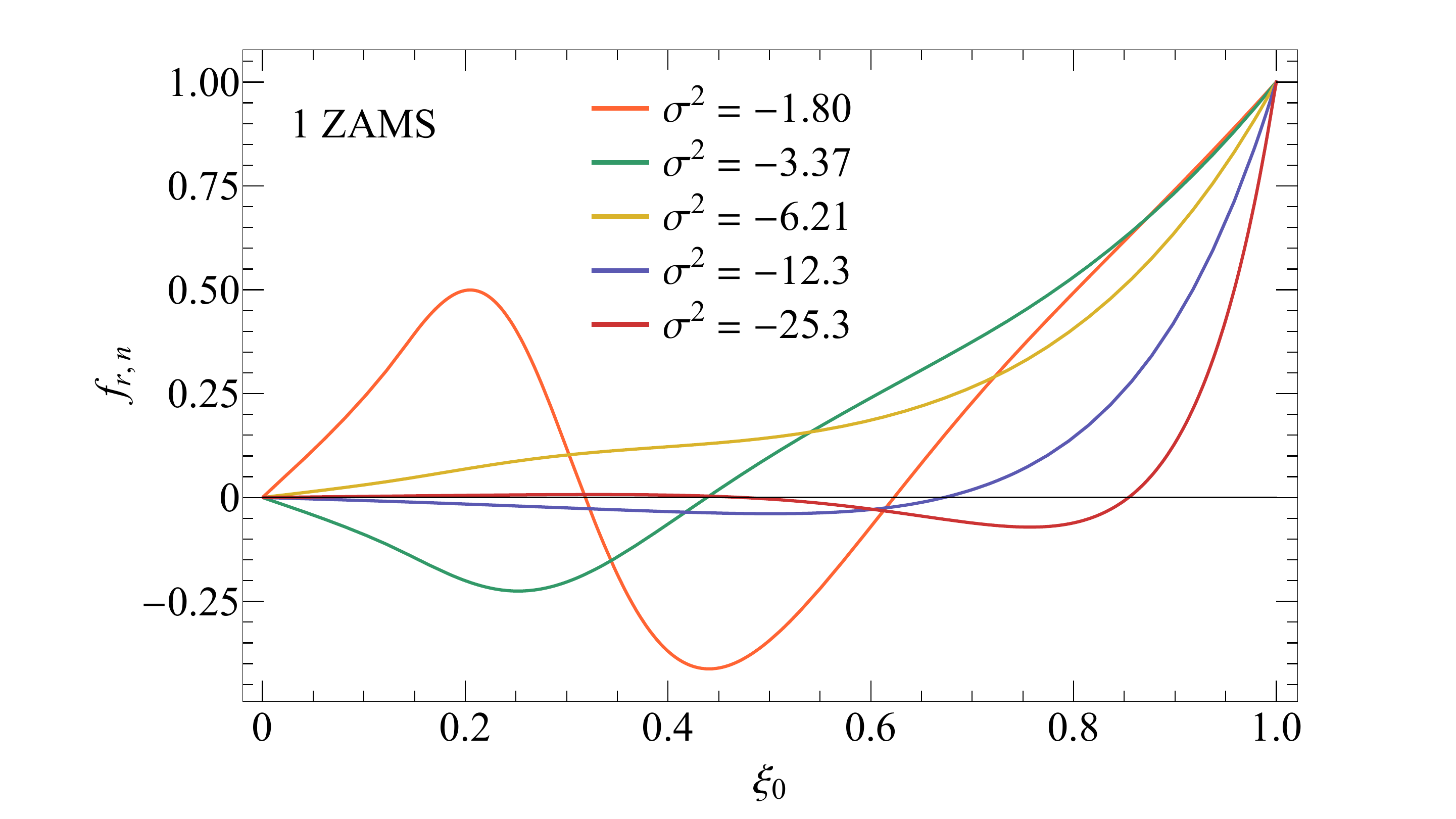}
     \includegraphics[width=0.495\textwidth]{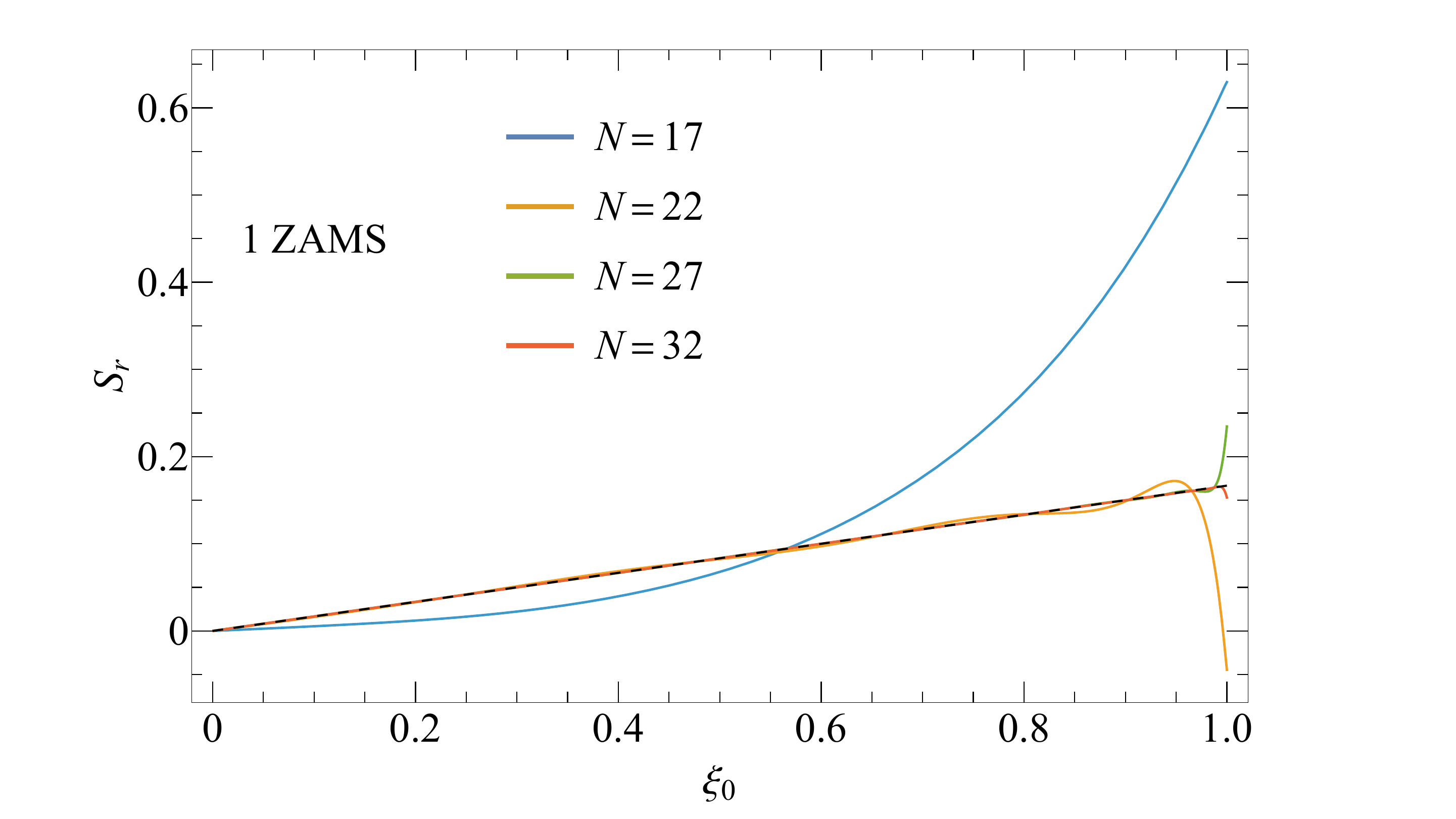}
     \includegraphics[width=0.495\textwidth]{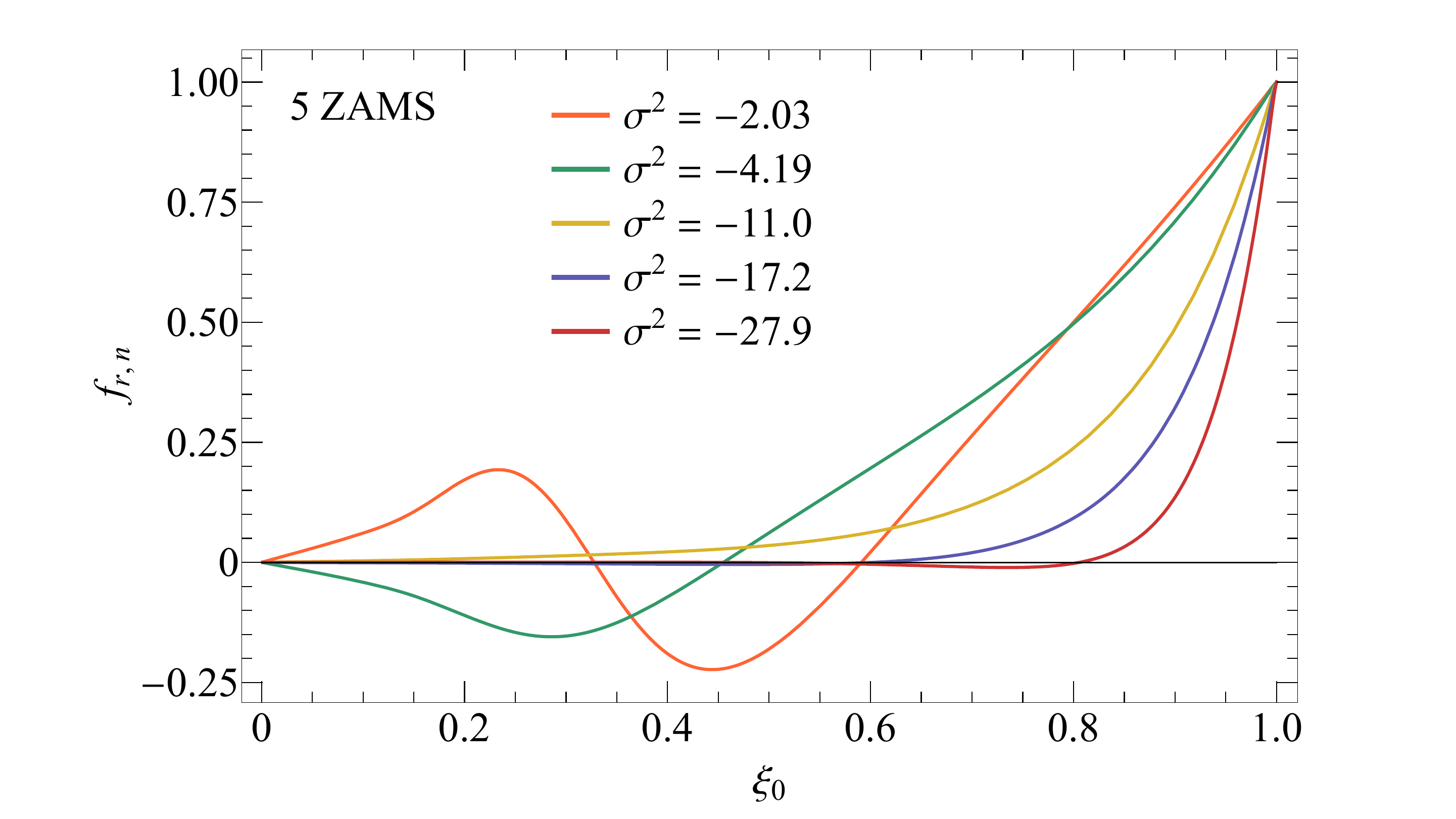}
         \includegraphics[width=0.495\textwidth]{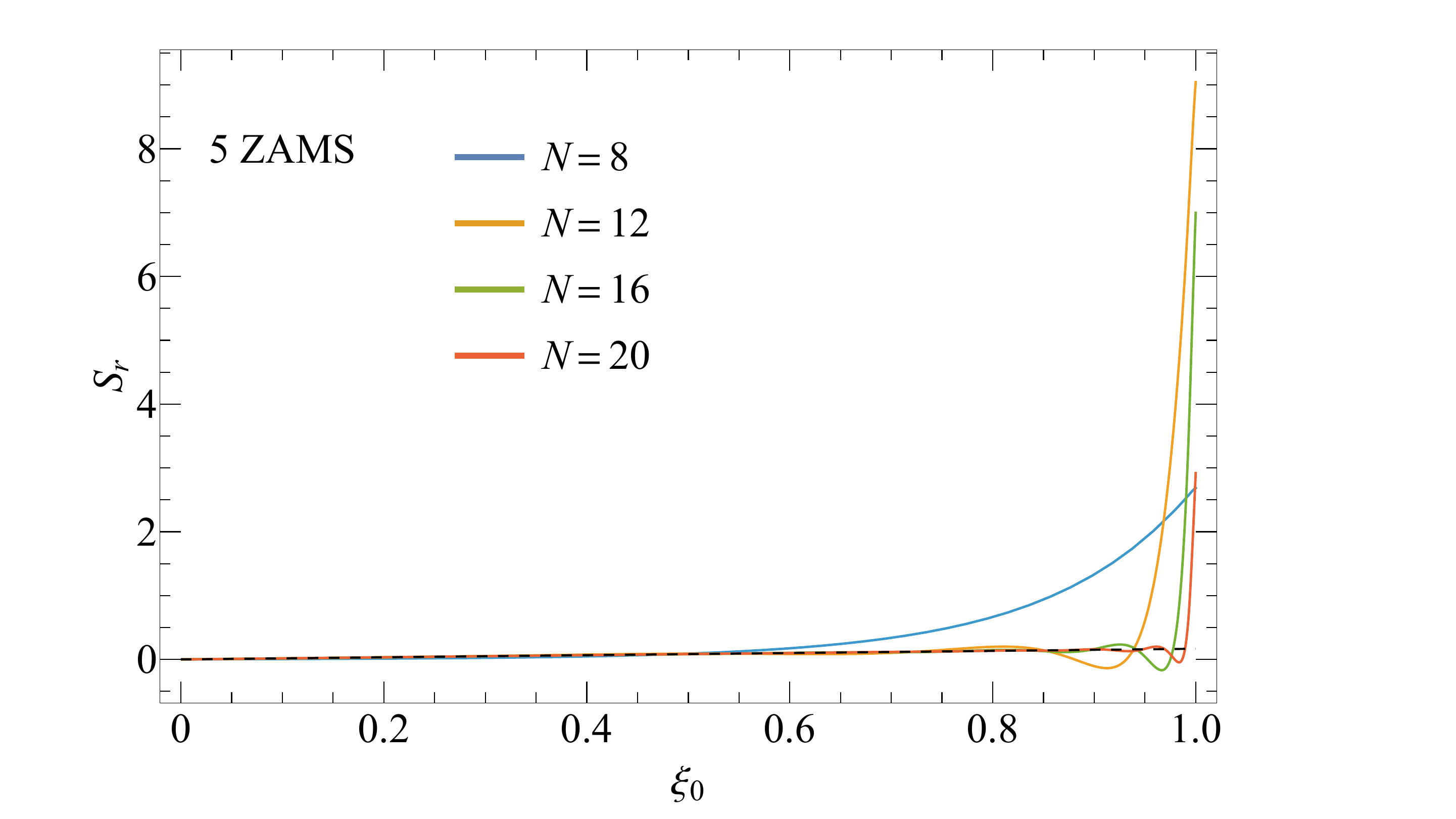}
     \caption{The first two g-modes, the f-mode, and the first two p-modes (left panels, with the square of the eigenvalues given in the legend) and the reconstruction of $\xi_0/6$ (shown by the black-dashed lines in each of the right panels) from the sum over the radial eigenmodes (right panels, Equation \ref{identities}) for the stars indicated in the top-left of each panel. The smallest number in the right panel is composed of the first $N-1$ g-modes and the f-mode, e.g., $N = 17$ in the middle-right panel means that the first 16 g-modes and the f-mode were used. For higher-mass stars, the coefficients in the eigenmode expansion are large in absolute value and oscillate in sign, and the p-modes themselves are fairly nonlinear, meaning that many modes with accurately determined coefficients are required to recover a linear function.}
     \label{fig:frn}
\end{figure*}

The left-hand panels in Figure \ref{fig:frn} show the first two g-modes, the f-mode, and the first two p-modes for the $0.5 M_{\odot}$ (top), $1 M_{\odot}$, and $5 M_{\odot}$ stars, while the right-hand panels give the reconstruction of $\xi_0/6$ as the number of eigenmodes is varied; the first $N$ in each legend on the right contains $N-1$ g-modes and the f-mode, e.g., $N = 5$ in the top-right panel uses 4 g-modes and the f-mode. For lower-mass stars, the number of modes needed to accurately reconstruct $\xi_0/6$ is relatively few, which reflects the fact that the coefficients $C_{\rm n}$ decline rapidly away from the f-mode and the f-mode itself is approximately linear, while higher-mass stars require more modes owing to the more nonlinear behavior of the f-mode. Indeed, for high-mass stars the p-mode coefficients are larger than 1 in absolute magnitude but alternate in sign, resulting in the cancellation of the oscillations near the stellar surface. 

\begin{figure}
   \hspace{-.4in} \includegraphics[width=0.55\textwidth]{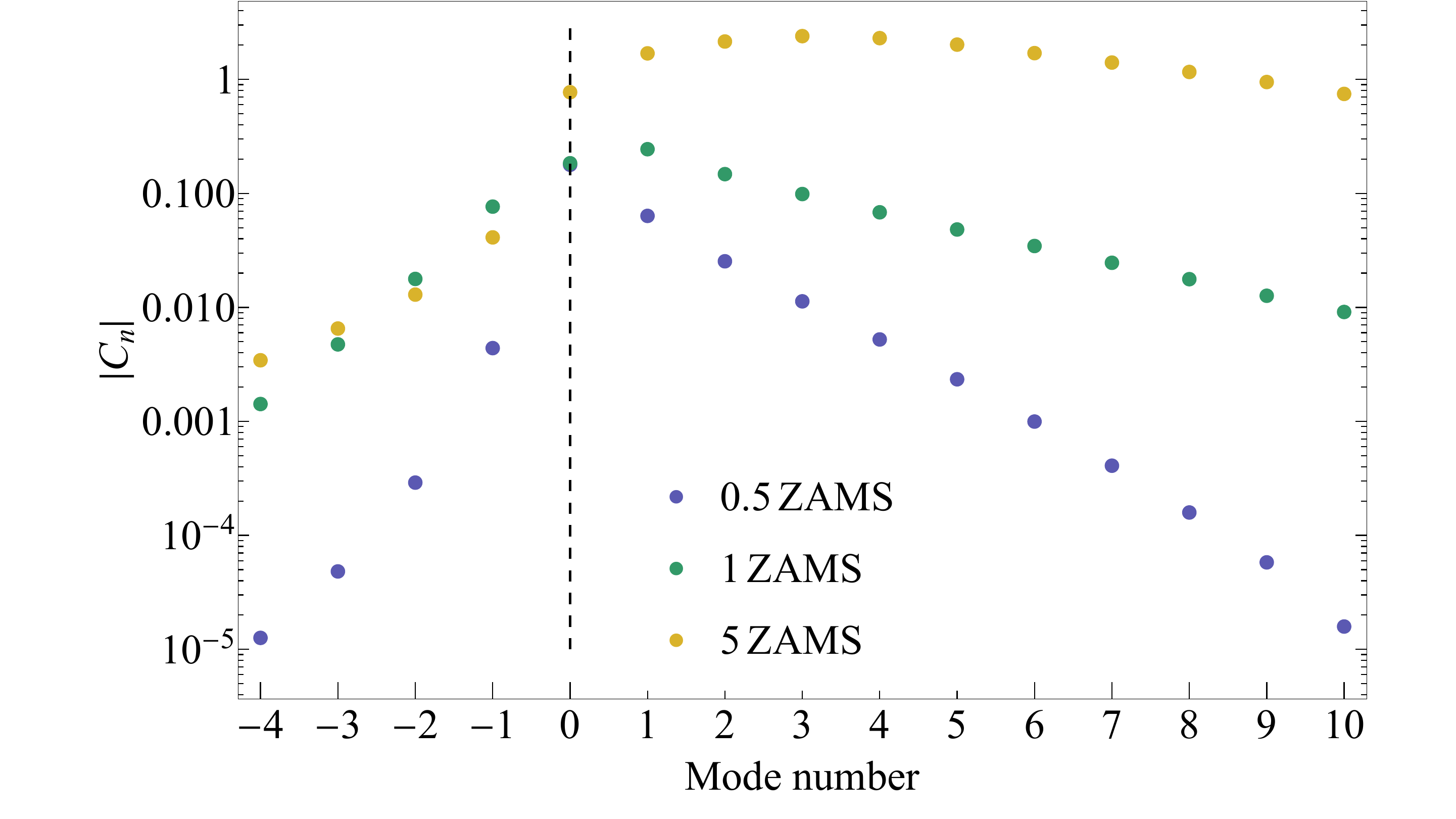}
     \caption{The absolute value of the eigenmode coefficients, $|C_{\rm n}|$, for the stars in the legend and as a function of mode number. Here negative values correspond to g-modes, 0 to the f-mode, and positive to the p-modes; note that the coefficients for the f-mode for the $0.5$ ZAMS and $1$ ZAMS are nearly identical, and the sign of the $C_{\rm n}$ is negative for odd-numbered p-modes.}
     \label{fig:Cnstars}
\end{figure}

To demonstrate this directly, Figure \ref{fig:Cnstars} shows $|C_{\rm n}|$ for a low-mass, solar, and high-mass star. The horizontal axis indicates the mode number, where 0 coincides with the f-mode, negative numbers indicate g-modes, and positive numbers are p-modes. Note that the sign of the $C_{\rm n}$ for odd-numbered p-modes is negative and all the g-modes are positive (also note that $|C_{0}|$ is almost the same for the $0.5 M_{\odot}$ and $1 M_{\odot}$ stars, i.e., the blue and green points at 0 are nearly exactly overlapping). Because the coefficients for the high-mass stars decay slowly and have $|C_{\rm n}| > 1$, the number of modes required to reproduce the linear function $\xi_0/6$ is very large. Note, however, that the equilibrium state is weighted by $1/|\sigma_{\rm n}|$, which is significantly easier to construct because of the reduced importance of the p-modes. 

\end{document}